\documentclass{article} 
\usepackage[preprint]{diga}
\usepackage[T1]{fontenc}

\usepackage{microtype}
\usepackage{hyperref}
\usepackage{url}
\usepackage{booktabs}
\usepackage{amsmath,amssymb,amsthm}
\usepackage{tabularx}
\usepackage{xltabular}
\usepackage{graphicx}
\usepackage{tikz}
\usepackage{enumitem}
\usetikzlibrary{arrows.meta,positioning,fit}

\hypersetup{colorlinks=true, citecolor=SMUGold, linkcolor=SMUBlue, urlcolor=SMUBlue, pdftitle={AFTD: An Open Programme for Auto-Formalizing Theoretical Domains}}
\colorlet{AFBlue}{SMUBlue}
\colorlet{AFGold}{SMUGold}

\newcolumntype{Y}{>{\raggedright\arraybackslash}X}
\newcommand{\shot}[2][\linewidth]{{\setlength{\fboxsep}{0pt}\setlength{\fboxrule}{0.4pt}\color{black!25}\fbox{\includegraphics[width=\dimexpr#1-0.8pt\relax]{#2}}}}

\makeatletter
\providecommand{\doi}{}\renewcommand{\doi}[1]{\href{https://doi.org/#1}{doi:\nolinkurl{#1}}}

\newcommand{\fulllastline}{\setlength{\parfillskip}{0pt plus 0.72\hsize}}
\AtBeginDocument{\fulllastline\raggedbottom}
\long\def\@makecaption#1#2{%
  \vskip\abovecaptionskip
  \sbox\@tempboxa{#1: #2}%
  \ifdim\wd\@tempboxa>\hsize {\fulllastline #1: #2\par}%
  \else \global\@minipagefalse \hb@xt@\hsize{\hfil\box\@tempboxa\hfil}\fi
  \vskip\belowcaptionskip}
\makeatother

\title{AFTD: An Open Programme for Auto-Formalizing Theoretical Domains}

\author{Xinrun Wang\textsuperscript{1}\thanks{xrwang@smu.edu.sg}, Chang Yang\textsuperscript{2}, Shiji Xing\textsuperscript{2}, Runsheng Yu\textsuperscript{3}, Bo Li\textsuperscript{2}\\
\textsuperscript{1}Singapore Management University,
\textsuperscript{2}The Hong Kong Polytechnic University\\
\textsuperscript{3}The Hong Kong University of Science and Technology
\\
\\
Code: \url{https://github.com/rainwangphy/aftd}\\
Website: \url{https://rainwangphy.github.io/aftd-platform/}
}

\begin{document}

\maketitle

\begin{abstract}\fulllastline
AFTD (Auto-Formalizing Theoretical Domains) is an autonomous agent that does mathematics continuously and in public. Each day it reads new papers, mainly in theoretical computer science and economics, lists the open problems they pose, raises questions of its own, states them in Lean~4, proves what it can, and publishes everything Lean accepts. It is built around one rule: \emph{no model's report decides what a proof assistant can decide}. Lean rules on whether a statement is proved or false, on whether a long proof campaign is advancing, and on whether a change that the system makes to its own prover is kept. Cheap models work around the clock, two frontier coding agents take what needs judgement, and deterministic code stands between them. From 4 October to 15 December 2026, Lean accepted 10{,}754 theorems that AFTD had stated. The library settles 69 open problems posed in papers and 48 that AFTD posed itself, and refutes claims printed in seven papers. Approved short papers present 215 results: 81 rated low, 129 medium and five top, the first of which settles Shukla's conjecture on the collapsibility of Vietoris--Rips complexes of hypercubes. While the agent judged its own progress, none of its first fifteen campaigns reached its goal; once Lean judged it, and goals had to be general statements, fourteen of the next twenty-five were settled. Lean settles correctness only. Whether a statement says what its source means is checked, not proved; significance is rated by the agents and audited by one of us, and no researcher in the fields has yet judged the results blind. Every result can be rebuilt from source and contested.
\end{abstract}

\section{Introduction}

A language model can write a convincing proof of a false statement. A proof assistant removes that obstacle: if Lean~4 accepts a proof, the statement follows from the axioms, whoever, or whatever, wrote it \citep{moura2021lean4,mathlib2020}. Machine provers built on this guarantee now solve olympiad problems \citep{hubert2025alphaproof,trinh2024alphageometry,achim2025aristotle,chen2025seedprover} and reach high scores on benchmarks of formal mathematics \citep{zheng2022minif2f,tsoukalas2024putnambench,ren2025deepseekproverv2,lin2025goedelv2,wang2025kimina}; search systems find constructions that improve known bounds \citep{romera2024funsearch,novikov2025alphaevolve,georgiev2025exploration}; and agents formalize long known proofs \citep{mathinc2025gauss}.

These systems differ from a working researcher in four ways. Their questions are mostly given to them, by a benchmark or by a person. They usually run once: a problem is attempted, and the attempt ends. They report what they solved, and what they failed at is seldom kept. And apart from the final proof, what they say about their own work---that a statement means what its source meant, that a plan is advancing, that a result matters---has to be taken on trust. A researcher chooses questions, returns to them for months, learns from what failed, and publishes in a form that others can check.

Closing this gap is not a matter of running a prover for longer. Lean settles correctness, and only correctness. An agent left alone for weeks must also decide what to ask, whether a formal statement is faithful to the informal one, when to give up, whether a long effort is getting anywhere, and what deserves to be announced. Each of these decisions can be handed to a language model, and in our experience each then fails in a specific, repeatable way: a cheap model asked for research questions restates textbook facts; an agent asked whether its plan is advancing says yes; a system asked which of its theorems are new announces a known identity as research.

AFTD (Auto-Formalizing Theoretical Domains) is built around one rule: \emph{no model's report decides anything that a proof assistant can decide}. Lean is the only arbiter of truth, and we extend its authority from proofs to process. A claim that a statement is false counts only when Lean proves the negation. A campaign on a hard problem continues only while Lean proves the statement it has named as its bottleneck. A change that the system makes to its own prover is kept only if a frozen benchmark, judged by Lean, says that it proves more. Text is published only if every theorem it names is verified. What Lean cannot decide---faithfulness, interest, significance---is decided by code and by blind double checks where possible, is labelled as a judgement where not, and is left open for anyone to contest against a library they can rebuild. The project's motto is \emph{open proof to the community, open verdict by the community}.

\paragraph{What ``Proved'' Means.}\label{sec:brief} Throughout this report, a declaration is \emph{proved} only when Lean elaborates it against Mathlib \citep{mathlib2020}, its module also builds offline in a clean process, and it uses no axiom beyond the three standard ones (\texttt{propext}, \texttt{Classical.choice}, \texttt{Quot.sound}). Everything rebuilds from source, so verification depends neither on our database nor on our word. Whether the statement means what its English says is a separate question, which Lean does not answer (\S\ref{sec:gates}).

AFTD has run since 4 October 2026, around the clock since 17 October. The report makes four points, each with its evidence in the sections named.
\begin{enumerate}[leftmargin=*, topsep=2pt, partopsep=2pt, parsep=0pt, itemsep=2pt]
\item \emph{An agent can keep itself supplied with questions}, from the open problems that each day's papers pose and from its own library, provided that asking is treated as a task of its own with its own checks (\S\ref{sec:asking}).
\item \emph{A division of labour sustains a long run}: cheap models that run all day, frontier coding agents spent only where judgement decides the outcome, and code between them that alone decides what counts as proved. It produced 10{,}754 theorems in 73 days (\S\ref{sec:overview}, \S\ref{sec:run}).
\item \emph{Long campaigns delivered differently once Lean judged their progress} and the goals had to be general statements: of the first fifteen goals one was settled, and only after it was picked again under the new rules, against fourteen of the next twenty-five, among them a conjecture on the topology of hypercubes that had been proved only in special cases \citep{shukla2023vr,selvaraja2026collapsibility}. After the long sessions moved to a newer model on 12 December, results rated top came on each of the three following days, four in all, against one before (\S\ref{sec:campaigns}, \S\ref{sec:top}).
\item \emph{Every result can be rebuilt and checked without trusting us}: the library, the open-problem list and a short paper for each research-level result are released daily by code, and anyone can contest them (\S\ref{sec:publish}).
\end{enumerate}

\begin{figure}[t]
\centering
\resizebox{\linewidth}{!}{%
\begin{tikzpicture}[
  font=\scriptsize,
  box/.style={draw=AFBlue, rounded corners=2pt, align=center, minimum height=1.9cm, text width=3.25cm, inner sep=3pt, fill=AFBlue!5},
  lean/.style={draw=AFGold, thick, rounded corners=2pt, align=center, inner sep=3pt, fill=AFGold!12},
  rec/.style={draw=black!55, rounded corners=2pt, align=center, minimum height=1.25cm, text width=3.25cm, inner sep=3pt, fill=black!4},
  arr/.style={-{Stealth[length=1.8mm]}, thick, AFBlue!85},
  dsh/.style={-{Stealth[length=1.6mm]}, thick, dashed, black!50},
  lab/.style={font=\scriptsize, inner sep=1pt, align=center, text=black!75}
]
\node[box] (ask) at (0,0) {\textbf{Ask}\\ open problems quoted from the day's papers; questions of its own, computed on small cases};
\node[box] (state) at (4.0,0) {\textbf{State}\\ in Lean~4, through one write path; a blind two-way check of meaning};
\node[box] (prove) at (8.0,0) {\textbf{Prove}\\ cheap models all day; frontier agents for what is too hard; campaigns of many sessions};
\node[box] (rel) at (12.0,0) {\textbf{Release}\\ daily, by code: every declaration, and a short paper for each research-level result};
\draw[arr] (ask) -- (state); \draw[arr] (state) -- (prove); \draw[arr] (prove) -- (rel);
\node[lean, minimum width=15.5cm, minimum height=0.55cm] (leanbar) at (6.0,-1.75) {\textbf{Lean 4 and Mathlib decide}};
\node[lab, text width=3.4cm] (l1) at (0,-2.75) {a statement is false only when its negation is proved};
\node[lab, text width=3.4cm] (l2) at (4.0,-2.75) {whether two formalizations are equivalent, where a tactic can};
\node[lab, text width=3.4cm] (l3) at (8.0,-2.75) {truth, by a clean offline build; progress, by the campaign's named bottleneck};
\node[lab, text width=3.4cm] (l4) at (12.0,-2.75) {text may name only verified theorems; a self-edit is kept only if it proves more};
\foreach \n in {ask,state,prove,rel} \draw[AFGold, thick] (\n.south) -- (\n.south |- leanbar.north);
\node[rec] (kb) at (0,-4.35) {\textbf{Knowledge base}\\ what is true};
\node[rec] (mem) at (4.0,-4.35) {\textbf{Memory}\\ what was tried, and why it failed};
\node[rec] (inb) at (8.0,-4.35) {\textbf{Inbox}\\ what awaits a stronger agent};
\node[rec] (self) at (12.0,-4.35) {\textbf{Self-improvement}\\ methods, tools, the prover's policy};
\draw[dsh] (kb.west) -- ++(-0.45,0) |- node[lab, pos=0.25, rotate=90, anchor=south] {suggests the next questions} (ask.west);
\end{tikzpicture}}
\caption{\textbf{AFTD in one picture.} Each day the agent asks, states, proves and releases (top). At every stage the decisions that Lean can make are made by Lean and not by a model's report (middle). Three records keep apart what is true, what was tried and what awaits judgement, and three loops let the system change itself with its models fixed (bottom). The agent never finishes: what it cannot prove today it keeps, and returns to when the library has grown.}\label{fig:overview}
\end{figure}
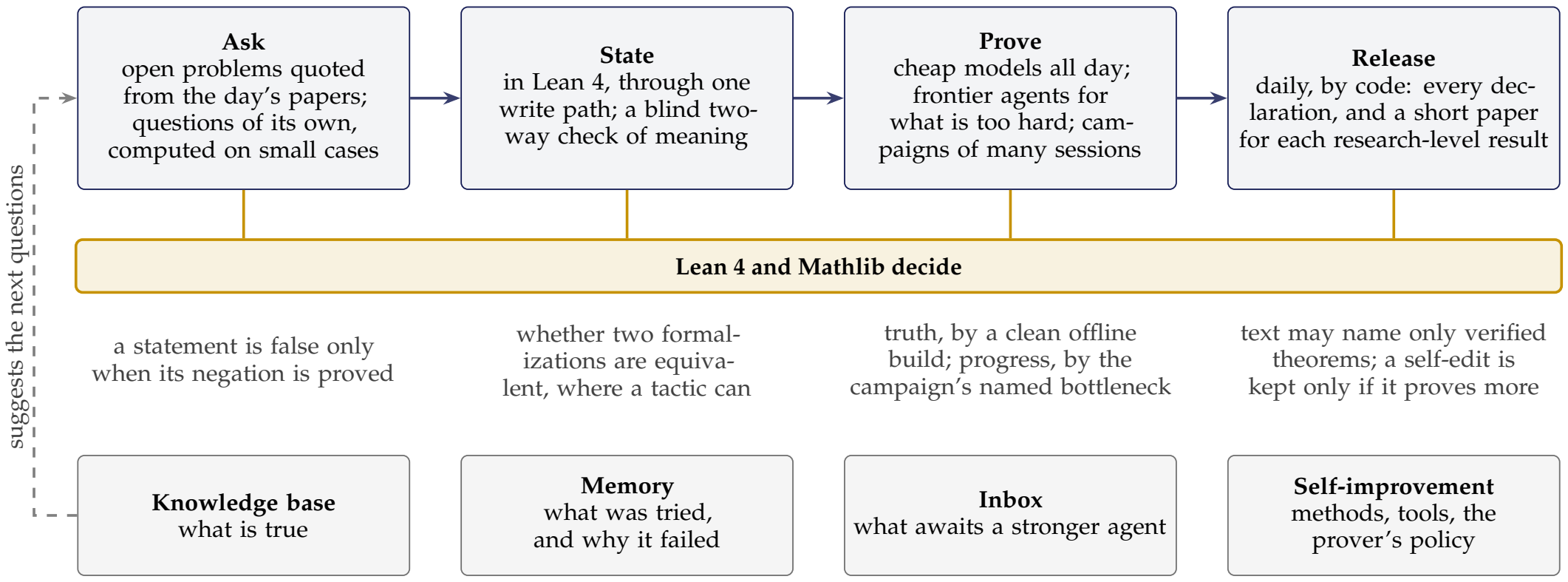

Figure~\ref{fig:overview} gives the whole system on one page. Section~\ref{sec:related} places AFTD among related work. Section~\ref{sec:overview} describes the agent: how it asks, states, proves and keeps running, and which decisions it hands to Lean. Section~\ref{sec:campaigns} describes the long campaigns on hard problems, Section~\ref{sec:rsi} the loops by which the system changes itself, and Section~\ref{sec:publish} the public release. Section~\ref{sec:res} gives the results of the run, and Section~\ref{sec:discussion} what they do and do not show. The appendices give the implementation in full, the complete list of top and medium results, the answers to questions from the literature, and the failures that produced each rule.

\section{Related Work}\label{sec:related}

\paragraph{Lean and Its Libraries.} AFTD builds on Lean \citep{de2015lean,moura2021lean4}, Mathlib \citep{mathlib2020} and the community REPL \citep{leanrepl}. Large collaborative formalizations---the Fermat's Last Theorem project \citep{flt}, the Equational Theories Project \citep{equational}, and blueprint-driven projects generally \citep{leanblueprint}---show how a library grows when many contributors work against one checker; AFTD adds a machine contributor that works every day, and a public channel for judging what it contributes. Formal Conjectures \citep{formalconjectures} and the Erd\H{o}s problems site \citep{erdosproblems} collect open problems for formal attack; our list is read daily from new papers instead, with every entry quoting its source. We import TCSlib \citep{tcslib}, EconCSLib \citep{econcslib}, CSLib \citep{cslib} and PhysLib \citep{physlib} rather than restate them.

\paragraph{Neural Theorem Proving.} Language-model provers learn from proof search in a formal system \citep{polu2020gptf,polu2023curriculum,lample2022htps,yang2023leandojo}, and trained provers now reach high scores on competition benchmarks \citep{zheng2022minif2f,azerbayev2023proofnet,tsoukalas2024putnambench} through large-scale synthetic data and reinforcement learning \citep{xin2024deepseekprover,xin2024deepseekproverv15,ren2025deepseekproverv2,lin2025goedel,lin2025goedelv2,wang2025kimina,chen2025seedprover}; AlphaProof and AlphaGeometry solved olympiad problems \citep{alphaproof2024,hubert2025alphaproof,trinh2024alphageometry}, and agents that combine informal reasoning with Lean search reach the same level \citep{achim2025aristotle,varambally2025hilbert}. These systems answer fixed questions. AFTD's questions are not given: it chooses them, from the literature and from what it has proved, and runs indefinitely. Its provers are general models in a tool loop, and its contribution is the system around them. Agentic and in-context provers \citep{thakur2024copra,first2023baldur,song2024leancopilot} are closest to our proving loop, and LEGO-Prover's growing library of lemmas \citep{wang2024legoprover} is closest to our knowledge base, which persists across days and is published. LeanAgent \citep{kumarappan2025leanagent} learns over a growing sequence of Lean repositories and closed open \texttt{sorry}s in them; it improves a prover over time, where AFTD keeps its models fixed and improves what surrounds them: the library, the memory, the question list, its tools and the prover's policy (\S\ref{sec:rsi}).

\paragraph{Autoformalization and Faithfulness.} Translating informal mathematics into formal statements \citep{wu2022autoformalization,jiang2023dsp,azerbayev2023proofnet,ying2024leanworkbook} raises the question of whether the translation is faithful. It is usually judged by a model or by agreement with references \citep{lu2025formalalign}; closer to our check, BEq decides the equivalence of two Lean statements with Lean tactics in both directions \citep{liu2025beq}, symbolic equivalence picks among candidate formalizations \citep{li2024symbolic}, an SMT-backed prover checks Euclidean statements \citep{murphy2024euclid}, and Herald pairs Mathlib statements with English to train both directions \citep{gao2025herald}. Our round trip combines a blind back-translation with a blind second formalization of the English, and lets Lean decide the equivalence of the two Lean versions where it can, as BEq does; where no tactic decides, a model does, and on our data that is most of the time (Appendix~\ref{sec:faith}). Large autoformalization efforts by agents, such as the strong prime number theorem \citep{mathinc2025gauss}, formalize a known proof; AFTD formalizes each day's new papers, mostly in short pieces.

\paragraph{Discovery and Research Agents.} Search systems such as FunSearch \citep{romera2024funsearch} and AlphaEvolve \citep{novikov2025alphaevolve,georgiev2025exploration} find constructions scored by an evaluator; many of our counterexamples were found by search, but they enter the library only as Lean theorems. Machines have long proposed conjectures, from numerical identities \citep{raayoni2021ramanujan} to graph invariants \citep{davila2026txgraffiti}, and recent provers learn to conjecture and prove in a loop, with the prover's success as the signal \citep{poesia2024minimo,dong2025stp,onda2025leanconjecturer}. Our questions are scored instead for whether a researcher would want the answer, and most come from the literature; multi-agent systems that generate and rank research hypotheses \citep{gottweis2026coscientist} are the closest analogue outside formal mathematics. Systems that write research papers end to end \citep{lu2024aiscientist} do not verify their claims formally; our short papers are written from verified material and checked against it. Automated conjecture resolution with formal verification \citep{ju2026automated} is closest in aim, and our memory borrows from it.

\paragraph{Lifelong Agents and Memory.} Open-ended agents that keep a growing skill library \citep{wang2023voyager}, reflect on their failures \citep{shinn2023reflexion} or manage long-term memory \citep{packer2023memgpt} motivate our design; recall over memory follows Recursive Language Models \citep{zhang2025recursive}. What is specific to AFTD is that every memory, verdict and result is anchored in Lean: a failure is remembered against the statement's meaning, and a claim of falsity counts only when Lean proves the negation.

\paragraph{Self-Improving Systems.} A system that improves the procedure by which it improves goes back to the G\"odel machine \citep{schmidhuber2007godel}. Recent agents rewrite their own scaffolding and keep a change when it scores better: STOP improves the program that improves programs \citep{zelikman2024stop}, ADAS searches over agent designs \citep{hu2025adas}, and the Darwin G\"odel Machine keeps an archive of self-modified coding agents, each scored on a benchmark \citep{zhang2025dgm}. Library learning grows a reusable vocabulary from solved problems \citep{ellis2021dreamcoder,grand2024lilo}, as Voyager's skill library \citep{wang2023voyager} and LEGO-Prover's lemmas \citep{wang2024legoprover} do for agents. AFTD's loops (\S\ref{sec:rsi}) take these ideas into a setting where Lean checks the score: every proof a benchmark counts is checked by Lean, the benchmark is replayed as the library stood before each item was solved, and a held-out split decides. AFTD does not train its models; the decision is the maintainer's, and it keeps the loops cheap and their changes readable.

\section{The AFTD Agent}\label{sec:overview}

AFTD's agent is a lifelong process, not a run. Each day it reads new papers, raises questions, states them in Lean and proves what it can; what it cannot prove today it keeps, and returns to when the library has grown. Two observations shape it.

First, cheap models are tireless but unreliable judges, while a frontier model judges well but cannot run all day. So cheap models do the volume of the work under daily cost caps, and two frontier coding agents, Claude Code and Codex, are spent only where judgement decides the outcome. Deterministic code stands between them: one knowledge base that is the only writer, its gates and its queues. Nothing that either tier writes is counted as proved on its word.

Second, a process that must run for weeks needs every kind of work to proceed on its own, so that no work waits on other work and a failure stays local.

\begin{figure}[t]
\begin{center}
\begin{tikzpicture}[
  font=\scriptsize,
  box/.style={draw=SMUBlue, rounded corners=2pt, align=center, minimum height=0.8cm, inner sep=2pt, fill=SMUBlue!4},
  cc/.style={draw=SMUGold, thick, rounded corners=2pt, align=center, minimum height=0.8cm, inner sep=2pt, fill=SMUGold!12},
  arr/.style={-{Stealth[length=1.6mm]}, thick, SMUBlue!80},
  dsh/.style={-{Stealth[length=1.6mm]}, thick, dashed, black!50},
  lab/.style={font=\tiny, fill=white, inner sep=1pt}
]
\node[box, minimum width=2.6cm] (arx) at (-5.2,0) {arXiv, daily};
\node[box, minimum width=3.0cm] (read) at (-5.2,-1.2) {\textbf{Scout} reads\\ (cheap, twice a day)};
\node[box, minimum width=2.4cm] (pr) at (-6.4,-2.5) {paper results\\ statement + sketch};
\node[box, minimum width=2.4cm] (op) at (-3.9,-2.5) {open problems\\ in the paper};
\node[box, minimum width=2.8cm] (kb0) at (2.2,0) {Knowledge base};
\node[cc, minimum width=5.0cm] (cand) at (2.2,-1.2) {\textbf{Proposing lane}: a frontier agent raises questions\\ from the library, memory, papers, the web};
\node[box, minimum width=3.6cm] (rev) at (2.2,-2.5) {\textbf{Referee} (cheap):\\ adopts or drops each};
\node[box, minimum width=13.6cm] (q) at (-1.1,-3.8) {\textbf{One stating queue}\quad new questions first, then papers' open problems and results in turn};
\node[box, minimum width=4.6cm] (st2) at (-4.2,-5.1) {\textbf{Formalize lane} (cheap, \$45)\\ every entry first};
\node[cc, minimum width=4.6cm] (st1) at (1.6,-5.1) {\textbf{Frontier agent's inbox}\\ what is too hard, posts, the day's research};
\node[box, minimum width=13.6cm] (gate) at (-1.1,-6.3) {\textbf{Gates}\quad faithfulness round trip $\cdot$ memory $\cdot$ provenance $\cdot$ Lean: REPL, axioms, offline build};
\node[box, minimum width=5.6cm] (pq) at (-4.6,-7.5) {\textbf{Prove queue}, ranked by goal value $\times$ closeness};
\node[box, minimum width=4.4cm] (lanes) at (-4.6,-8.7) {\textbf{Gemini lane} (cheap, all day, \$50)\\ \textbf{Off-peak lane} (cheaper, \$10)};
\node[box, minimum width=2.4cm] (mgr) at (0.2,-8.7) {\textbf{Manager}\\ splits a failure};
\node[cc, minimum width=2.4cm] (ccp) at (4.4,-8.7) {\textbf{Frontier agent}\\ works the inbox};
\node[box, minimum width=13.6cm] (pub) at (-1.1,-9.9) {\textbf{Release at 20:00}, its own process\quad News $\cdot$ site $\cdot$ explanations $\cdot$ posts approved from the inbox};
\draw[arr] (arx) -- (read);
\draw[arr] (read) -- (pr); \draw[arr] (read) -- (op);
\draw[arr] (kb0) -- (cand);
\draw[arr] (cand) -- (rev);
\draw[arr] (pr) -- (pr |- q.north); \draw[arr] (op) -- (op |- q.north);
\draw[arr] (rev) -- (rev |- q.north);
\draw[arr] (q.south -| st2) -- (st2);
\draw[arr] (st2) -- node[lab]{too hard} (st1);
\draw[arr] (st1) -- (st1 |- gate.north); \draw[arr] (st2) -- (st2 |- gate.north);
\draw[arr] (gate.south -| pq) -- (pq);
\draw[arr] (pq) -- (lanes);
\draw[arr] (lanes) -- node[lab]{fails} (mgr);
\draw[arr] (mgr.north) |- node[lab, pos=0.75]{lemmas} (pq.east);
\draw[arr] (mgr) -- node[lab]{handed up} (ccp);
\draw[arr] (lanes) -- (lanes |- pub.north);
\draw[arr] (ccp) -- (ccp |- pub.north);
\end{tikzpicture}
\end{center}
\caption{The stating and proving core of the AFTD agent, as it has run since 26 October 2026; the campaigns and the self-improvement loops built on it are in \S\ref{sec:campaigns} and Figure~\ref{fig:rsi}. Gold boxes are frontier coding agents, blue boxes cheap models or code. The library grows three ways---papers' results, papers' open problems, and questions of its own---through one stating queue; statements pass the gates into a prove queue worked in order of value. The cheap tier does every task first and hands up what is too hard to the frontier agent's inbox; switched off, nothing is handed up and the cheap tier does everything.}\label{fig:pipeline}
\end{figure}
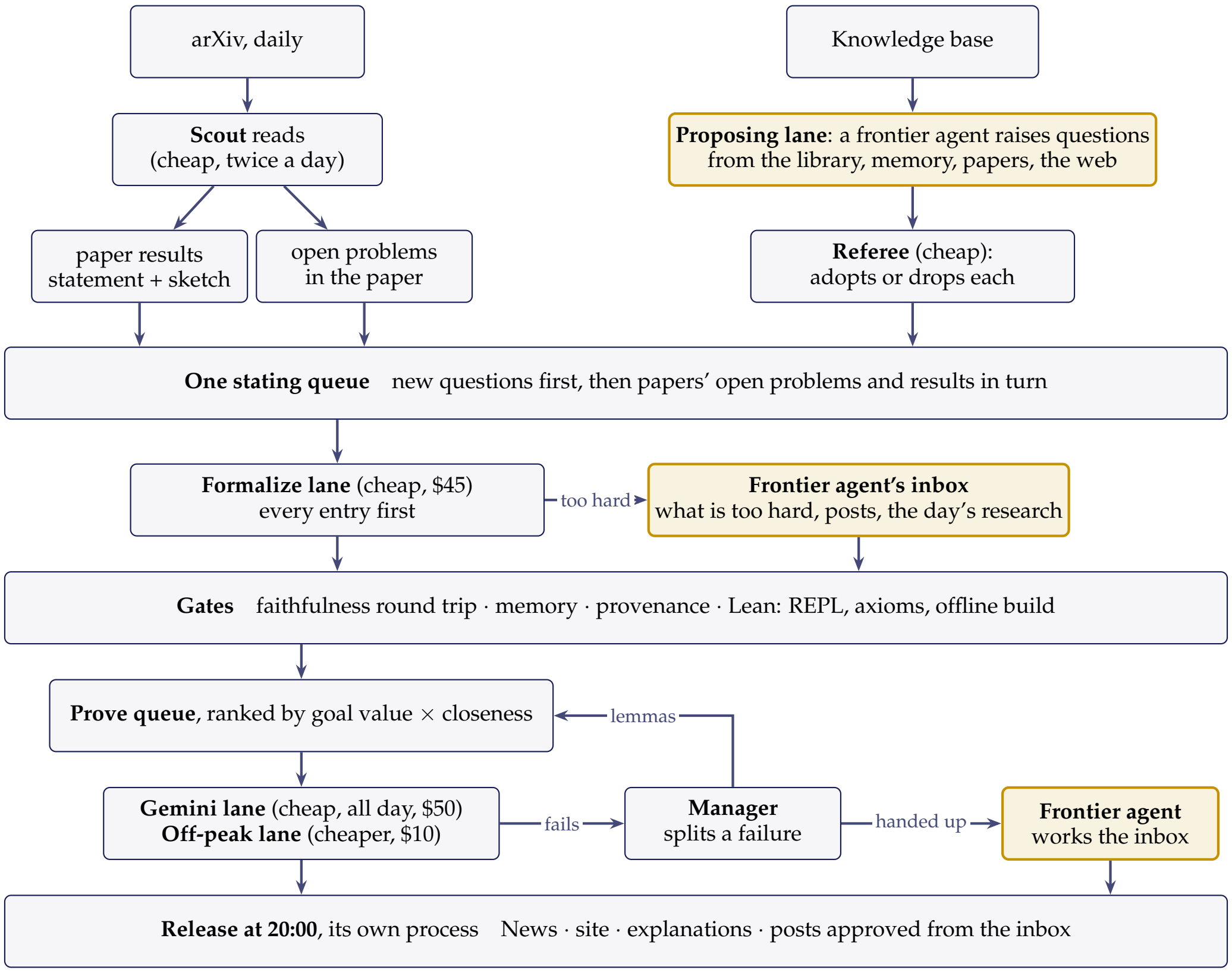

Table~\ref{tab:terms} defines the terms used below. Figure~\ref{fig:pipeline} shows the modules that do the work (\S\ref{sec:modules}), Figure~\ref{fig:day} the streams that keep them running (\S\ref{sec:lanes}), and Table~\ref{tab:decides} the decisions that Lean, not a model, makes (\S\ref{sec:decides}). Appendix~\ref{sec:agent} describes the implementation.

\begin{table}[t]
\begin{center}
\small
\begin{tabularx}{\textwidth}{@{}>{\raggedright\arraybackslash}p{2.7cm} Y@{}}
\toprule
\textbf{Term} & \textbf{Meaning in this report} \\
\midrule
Knowledge base & The database of Lean declarations from which the library is generated; only Lean, through one write path, marks anything in it proved. \\
\addlinespace[2pt]
Cheap tier & Inexpensive models (\texttt{gemini-3.8-flash}, \texttt{deepseek-flash}) in a tool loop; they state and prove around the clock under daily cost caps. \\
\addlinespace[2pt]
Frontier agents & Claude Code and Codex, run headless in bounded sessions; they take what is too hard for the cheap tier, raise questions and run campaigns. \\
\addlinespace[2pt]
Lane & One kind of work, such as proving, run as its own process with its own budget. \\
\addlinespace[2pt]
Inbox & The single queue of what the cheap tier hands up to the frontier agents. \\
\addlinespace[2pt]
Memory & Every attempt by every agent: its outcome and where it stuck. \\
\addlinespace[2pt]
Open-problem list & Open problems quoted from papers, and questions that AFTD posed itself, each with where it stands in Lean. \\
\addlinespace[2pt]
Campaign & A series of long frontier sessions on one hard goal, with a \emph{blueprint}: the route, its \emph{bottleneck} as a Lean statement, and the next step. \\
\addlinespace[2pt]
Research-level & A proved theorem whose short paper, written from the Lean and the source, was approved; rated \emph{low}, \emph{medium} or \emph{top}. \\
\addlinespace[2pt]
Reading day & 20:00 to 20:00 (UTC+8), named by the day it ends; the agent counts and releases its work by reading day. \\
\bottomrule
\end{tabularx}
\end{center}
\caption{Terms used in this report.}\label{tab:terms}
\end{table}

\subsection{Modules}\label{sec:modules}

The modules follow a question from where it comes from to a theorem in the library: asking, stating behind the gates, and proving.

\paragraph{Asking Questions.}\label{sec:select}\label{sec:asking} A library of verified facts is only as interesting as the questions behind it, and asking is the hardest part to hand to a model. The questions a field cares about are written down in its recent papers, so each day a scout reads the new papers in our areas and keeps two lists: the open problems they pose and the results they prove. An entry that a paper poses must quote it verbatim, so the list cannot put words in a paper's mouth; questions the system asks itself are marked as its own (Appendix~\ref{sec:reading}).

The library also suggests questions that no paper asks: two results from different papers about the same object, a hypothesis that may not be needed, an exact value where only a bound is known. These are the easiest to neglect. Asked to pose them, a cheap model restates textbook facts: of the 69 it pitched from 9 to 14 October, a blind review approved none on its score. Asking then fell to the frontier agent between its other tasks, and its questions became small variations of the day's papers. So asking is now a stream of its own: a frontier coding agent whose only task is to raise questions from the library, the memory of failed attempts, papers or the web. Each question says where it came from, and rests on computations on small cases or says why none bears on it (Appendix~\ref{sec:questions}).

A Referee, a cheap model, scores each question at once. It refuses textbook facts, known theorems and questions nobody would ask, but it does not refuse a question for being hard. What it passes joins the open-problem list directly and is stated before anything else. A bad question costs some stating and proving time, never correctness, since every statement still passes the gates. The hardest questions stay alive across days as \emph{research threads}, each with a journal and a ladder of lemmas, which pause themselves when they stall (Appendix~\ref{sec:threads}). Most of the research-level results so far came from papers' open problems and from questions computed on small cases.

\paragraph{Stating, Behind the Gates.}\label{sec:gates} A question becomes a Lean statement, and a model's output is a claim, not a fact. So every writer---a cheap agent, the frontier agent, the importer of other Lean libraries---goes through one write path, and its gates are code: a model may give a verdict, but code decides what the verdict means.
\begin{itemize}[leftmargin=*, topsep=2pt, partopsep=2pt, parsep=0pt, itemsep=2pt]
\item \emph{Lean.} Fast checks are for iterating; the verdict is a clean, offline build, taken before anything is marked proved, with its axioms inspected so that a proof resting on \texttt{sorry} or an added axiom does not pass; in the run, 128 proofs that the interactive check had accepted were refused by the offline build. The dependency graph is what Lean reports each proof uses, not what a model says it uses: when dependencies were read from the text of proofs instead, 1{,}170 edges in 795 modules were wrong (Appendix~\ref{sec:agent}).
\item \emph{Faithfulness.} Because Lean checks the proof and not the meaning, a statement the cheap agents write is translated in both directions by readers who see only one side, and Lean decides whether the two versions are equivalent wherever it can; it enters only if both directions agree (Appendix~\ref{sec:faith}). This check sent 1{,}762 statements back as mismatched and 50 as vacuous. The frontier agents write through the command line, which ran the round trip only on request until 27 October and has since run it by default on every new literature, original or erratum statement. Every research-level result has passed it; some of the frontier agents' earlier statements are still unchecked (\S\ref{sec:limitsmain}).
\item \emph{Memory.} Because long runs repeat themselves, every attempt and verdict is remembered against the statement's meaning, not its name: a known failure is refused before any model spends money on it, while a statement that was only out of reach may return once the library has grown (Appendix~\ref{sec:memory}).
\item \emph{Provenance.} Because the library mixes its own results with published ones, every result says whose it is: a published result formalized, an original result, a refutation of a published claim, or a lemma (Appendix~\ref{sec:provenance}).
\end{itemize}

\paragraph{Proving.}\label{sec:priority} Not every statement will be proved, and that is by design; what matters is the order. A hard statement is split into lemmas, and it counts only once its last lemma is proved. Taken in the order they arrived, the lemmas of dozens of goals each advanced a little and few goals were finished. So the provers take the statement that brings the most valuable goal closest to done: a goal one lemma away is finished before one ten lemmas away is started, an open problem is worth more than a side result, and a lemma that keeps failing sinks (Appendix~\ref{sec:scheduling}). What still fails after splitting goes up to the frontier agent once (\S\ref{sec:stating}); if it too gives up, memory records the statement as out of reach until the library has changed. An open problem is never given up, only parked.

\subsection{Lifelong Streams}\label{sec:lanes}

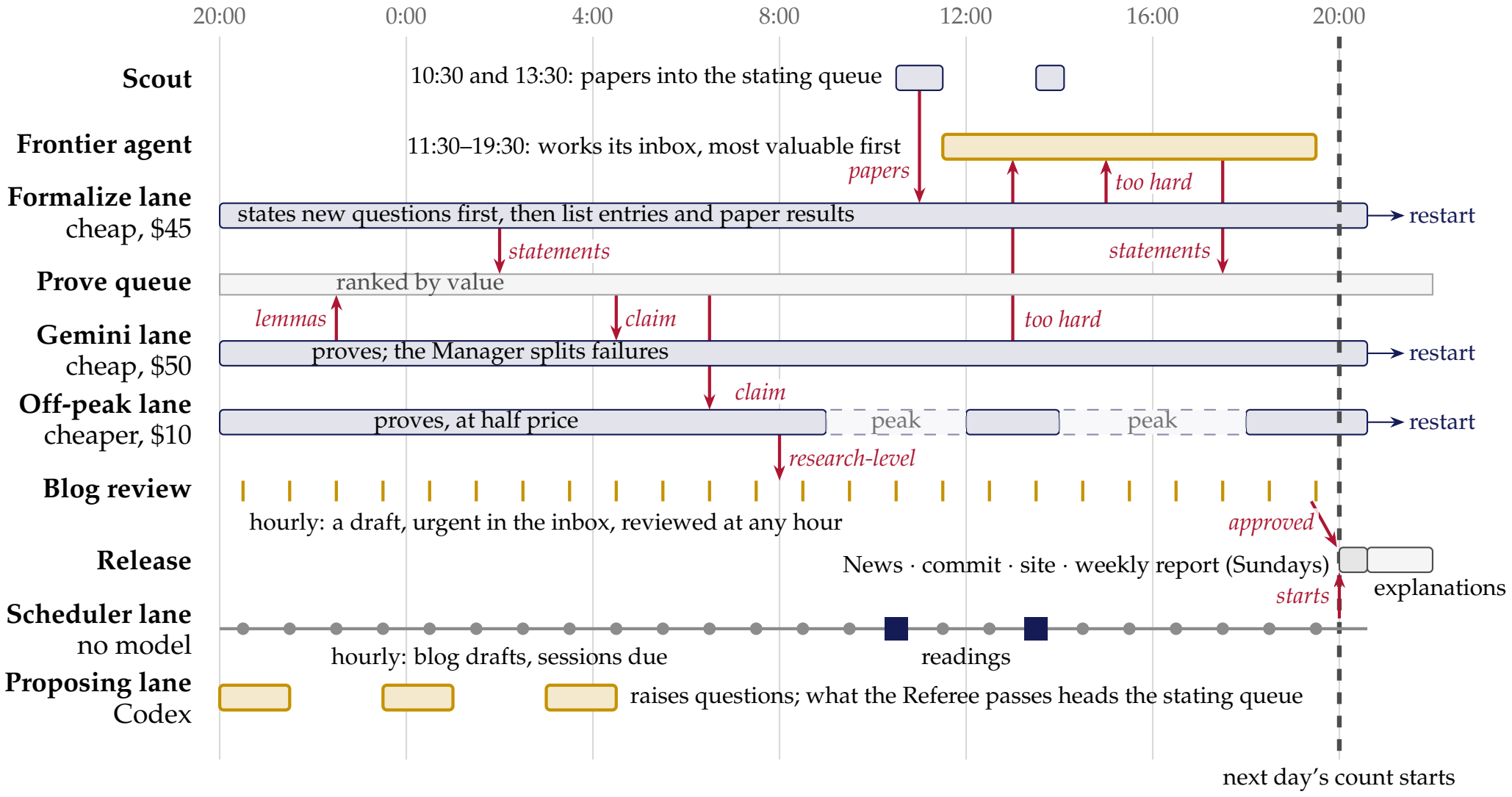
\begin{figure}[t]
\begin{center}
\begin{tikzpicture}[x=0.42cm, y=0.62cm, font=\scriptsize,
  lane/.style={draw=SMUBlue, fill=SMUBlue!12, rounded corners=1pt},
  wait/.style={draw=SMUBlue!50, fill=SMUBlue!3, dashed, rounded corners=1pt},
  ccbar/.style={draw=SMUGold, thick, fill=SMUGold!20, rounded corners=1pt},
  pubbar/.style={draw=black!70, fill=black!10, rounded corners=1pt},
  queue/.style={draw=black!35, fill=black!4},
  lab/.style={font=\tiny, inner sep=1pt},
  int/.style={-{Stealth[length=1.4mm]}, thick, SMURed!80!black},
  il/.style={font=\tiny\itshape, text=SMURed!80!black, inner sep=1pt, fill=white, fill opacity=0.85, text opacity=1}]
\foreach \x/\h in {0/20,4/0,8/4,12/8,16/12,20/16,24/20} {
  \draw[black!15] (\x,0.6) -- (\x,-9.9);
  \node[font=\tiny, black!60] at (\x,0.9) {\h:00};
}
\def\row#1#2{\node[anchor=east, align=right] at (-0.3,#1) {#2};}
\row{0}{\textbf{Scout}}
\row{-1}{\textbf{Frontier agent}}
\row{-2}{\textbf{Formalize lane}\\ cheap, \$45}
\row{-3}{\textbf{Prove queue}}
\row{-4}{\textbf{Gemini lane}\\ cheap, \$50}
\row{-5}{\textbf{Off-peak lane}\\ cheaper, \$10}
\row{-6}{\textbf{Blog review}}
\row{-7}{\textbf{Release}}
\row{-8}{\textbf{Scheduler lane}\\ no model}
\row{-9}{\textbf{Proposing lane}\\ Codex}
\draw[int] (15,-0.18) -- node[il, left=1pt, pos=0.75] {papers} (15,-1.82);
\draw[int] (19,-1.82) -- node[il, right=1pt, pos=0.5] {too hard} (19,-1.18);
\draw[int] (6,-2.18) -- node[il, right=1pt] {statements} (6,-2.85);
\draw[int] (21.5,-1.18) -- (21.5,-2.85);
\node[il, anchor=east] at (21.35,-2.5) {statements};
\draw[int] (8.5,-3.15) -- node[il, right=1pt] {claim} (8.5,-3.82);
\draw[int] (10.5,-3.15) -- (10.5,-4.82);
\node[il] at (11.6,-4.55) {claim};
\draw[int] (2.5,-3.82) -- node[il, left=1pt] {lemmas} (2.5,-3.15);
\draw[int] (17,-3.82) -- (17,-1.18);
\node[il, anchor=west] at (17.15,-3.5) {too hard};
\draw[int] (12,-5.18) -- node[il, right=1pt] {research-level} (12,-5.85);
\draw[int] (23.4,-6.15) -- node[il, left=1pt] {approved} (23.95,-6.82);
\filldraw[lane] (14.5,-0.18) rectangle (15.5,0.18);
\filldraw[lane] (17.5,-0.18) rectangle (18.1,0.18);
\node[lab, anchor=east] at (14.3,0) {10:30 and 13:30: papers into the stating queue};
\filldraw[ccbar] (15.5,-1.18) rectangle (23.5,-0.82);
\node[lab, anchor=east] at (14.7,-1) {11:30--19:30: works its inbox, most valuable first};
\filldraw[lane] (0,-2.18) rectangle (24.6,-1.82);
\node[lab] at (7,-2) {states new questions first, then list entries and paper results};
\filldraw[queue] (0,-3.15) rectangle (26,-2.85);
\node[lab, black!70] at (4.3,-3) {ranked by value};
\filldraw[lane] (0,-4.18) rectangle (24.6,-3.82);
\node[lab] at (5.8,-4) {proves; the Manager splits failures};
\filldraw[lane] (0,-5.18) rectangle (13,-4.82);
\filldraw[lane] (16,-5.18) rectangle (18,-4.82);
\filldraw[lane] (22,-5.18) rectangle (24.6,-4.82);
\draw[wait] (13,-5.18) rectangle (16,-4.82); \draw[wait] (18,-5.18) rectangle (22,-4.82);
\node[lab] at (5.5,-5) {proves, at half price};
\node[lab, black!55] at (14.5,-5) {peak}; \node[lab, black!55] at (20,-5) {peak};
\foreach \x in {0.5,1.5,...,23.5} \draw[SMUGold, thick] (\x,-6.15) -- (\x,-5.85);
\node[lab, anchor=north] at (7,-6.25) {hourly: a draft, urgent in the inbox, reviewed at any hour};
\draw[black!70, very thick, dashed] (24,0.6) -- (24,-9.9);
\draw[black!45, thick] (0,-8) -- (24.6,-8);
\foreach \x in {0.5,1.5,...,23.5} \fill[black!45] (\x,-8) circle (1.6pt);
\foreach \x in {14.5,17.5} \fill[SMUBlue] (\x,-8) +(-3pt,-3pt) rectangle +(3pt,3pt);
\node[lab, anchor=north] at (6,-8.2) {hourly: blog drafts, sessions due};
\node[lab, anchor=north] at (16,-8.2) {readings};
\draw[int] (24,-7.85) -- node[il, left=1pt] {starts} (24,-7.18);
\filldraw[pubbar] (24,-7.18) rectangle (24.6,-6.82);
\filldraw[pubbar, fill=black!4] (24.6,-7.18) rectangle (26,-6.82);
\node[lab, anchor=east] at (23.9,-7.1) {News $\cdot$ commit $\cdot$ site $\cdot$ weekly report (Sundays)};
\node[lab, anchor=north west] at (24.65,-7.2) {explanations};
\foreach \a/\b in {0/1.5,3.5/5,7/8.5} \filldraw[ccbar] (\a,-9.18) rectangle (\b,-8.82);
\node[lab, anchor=west] at (8.7,-9) {raises questions; what the Referee passes heads the stating queue};
\node[lab, anchor=north] at (24,-9.95) {next day's count starts};
\foreach \y in {-2,-4,-5} \draw[-{Stealth[length=1.3mm]}, SMUBlue] (24.6,\y) -- (25.4,\y) node[lab, right] {restart};
\end{tikzpicture}
\end{center}
\caption{A day of the agent as a pipeline in time (UTC+8, since 21 October 2026); the day runs from 20:00 to 20:00. Bars are processes and red arrows hand-offs, all through the one knowledge base. The cheap lanes state and prove around the clock and hand up what is too hard; the frontier agent works that inbox in daytime sessions; the scheduler lane, with no model, keeps the clock and starts the release, which waits for no lane; the proposing lane's sessions raise the day's new questions.}\label{fig:day}
\end{figure}

The modules run as streams, around the clock. The work is split by one question: does this part need an idea, or only patience? Table~\ref{tab:lanes} gives the split, and Figure~\ref{fig:day} shows a day. The cheap tier runs \texttt{gemini-3.8-flash} and \texttt{deepseek-flash}; the frontier agents are Claude, run headless from Claude Code, and GPT, run from Codex, which raises the questions and takes the longest problems (Appendix~\ref{sec:models}).

\begin{table}[t]
\begin{center}
\small
\begin{tabularx}{\textwidth}{@{}l l Y r@{}}
\toprule
\textbf{Who} & \textbf{When} & \textbf{What} & \textbf{Cap / day} \\
\midrule
Gemini lane & all day & proves the ready queue & \$50 \\
\addlinespace[2pt]
Formalize lane & all day & states new questions first, then papers' open problems and results in turn & \$45 \\
\addlinespace[2pt]
Off-peak lane & off-peak & proves, at half the price & \$10 \\
\addlinespace[2pt]
Scout & 10:30, 13:30 & reads the day's papers into two lists & --- \\
\addlinespace[2pt]
Blog writer & hourly & drafts a short paper for each new result & --- \\
\addlinespace[2pt]
Screen & hourly & computes small cases of open problems & --- \\
\addlinespace[2pt]
Scheduler lane & all day & starts readings, sessions and the release; no model & --- \\
\midrule
Claude Code & daytime & works the inbox, most valuable item first & quota \\
\addlinespace[2pt]
Codex, two slots & any hour & works campaigns, the deep queue, then the inbox & quota \\
\addlinespace[2pt]
Proposing lane & thrice daily & Codex raises questions; the Referee decides & sessions \\
\addlinespace[2pt]
Campaign pick & on a free slot & Codex ranks the next goals and states them & sessions \\
\addlinespace[2pt]
Follow-up & daily & Codex writes a result's method down and states the questions it opens & sessions \\
\addlinespace[2pt]
Improver & weekly & Codex edits the prover's policy; the bench decides & bench runs \\
\bottomrule
\end{tabularx}
\end{center}
\caption{Who does what, and under what cap: cheap models and code above the line, frontier agents below it. The lanes' caps are kept on disk, so a restart does not reset them; a lane at its cap idles until the release. The frontier agent need not empty its inbox; what waits there is open in memory.}\label{tab:lanes}
\end{table}

\paragraph{Lanes That Wait for Nothing.} Each kind of work runs in a lane of its own, under its own budget. When one process both wrote statements and proved them, it spent its mornings writing and proved nothing until the afternoon; when the same process also kept the clock, a single slow proof delayed the day's release; and while asking from the library was what the formalize lane did when it had nothing to state, it never did it, since there was always something to state. Now proving does not wait for stating, a cheaper provider is used whenever its price is low, and the clock is a lane of its own that runs no model, so nothing a prover does can hold it up (Appendix~\ref{sec:daily}). The day is only a unit of reporting: work goes on across it, and each lane restarts with the day's code without losing what it was doing.

\paragraph{Three Records.}\label{sec:records} A lifelong process needs to remember more than what it has proved, and to keep what it knows apart from what it has only tried. AFTD keeps three records, each answering one question. The \emph{knowledge base} says what is true: only Lean puts a statement there, through one write path. The \emph{memory} says what was tried: every attempt by every writer, with its approach and where it stuck, every verdict on a statement, and every task handed up to the frontier agent, which stays open in memory until it is resolved (Appendix~\ref{sec:memory}). The \emph{inbox} says what is waiting for judgement. The agents never read one another's conversations; they read the memory, so a lemma the frontier agent found missing, or a counterexample a cheap prover hit, reaches whoever tries the statement next. Keeping the three apart is what lets each be simple: the library holds only what Lean accepted, the memory keeps every failure, and the inbox can grow without losing what is in it.

\paragraph{One Inbox for What Is Too Hard.}\label{sec:stating} Every task of stating and proving is the cheap tier's first. What is too hard for it---an entry it cannot state faithfully, a statement it cannot prove even after splitting it---it hands up, with what it tried, to one inbox, which two frontier agents work. Some work goes up by design, because it needs the stronger model's judgement: the review of every blog post and the day's research threads. Their inbox sessions work nothing else. Each takes the item worth most, on the provers' scale, whatever its kind, in bounded sessions, and a second session only for a backlog; the cheap tier leaves alone what it handed up, so the same item is not worked twice. Before, the frontier agent's day was a fixed sequence of passes, each with its own route from the cheap tier and its own timing rule; now there is one route, and its work is whatever the cheap tier could not do, in order of value (Appendix~\ref{sec:inbox}). Two frontier agents work it, Claude Code and Codex, so that one agent's quota running out does not stop the day's hard work: each has its own hours and its own quota, and an agent at its limit sits out an hour without holding up the other.

\paragraph{Hours for the Hardest.}\label{sec:deep} The statements most worth proving were the least tried. A paper's own open conjecture, or the case it leaves open, is out of the cheap tier's reach, so it was parked as soon as it was stated, and an inbox session gives up an item it cannot settle in minutes, by design. Of the open problems listed from 17 to 24 October whose main statement no prover had yet tried, a third had been parked in this way. So the parked main statements wait in a queue of their own, the most valuable and tractable first, and only Codex takes from it, before its other items. A deep session gives one statement hours: it starts from what is known and what was tried, computes small cases and looks for counterexamples, splits a route into lemmas (those a prover can finish go to the lanes, which prove them meanwhile), and states as a result of its own any new case it settles. What it cannot finish it returns with the route and where it stops; the statement stays parked, and the next deep session on it, days later, starts from that note (Appendix~\ref{sec:inbox}).

\begin{figure}[t]
\begin{center}
\begin{tikzpicture}[
  font=\scriptsize,
  box/.style={draw=SMUBlue, rounded corners=2pt, align=center, minimum height=0.9cm, inner sep=3pt, fill=SMUBlue!4},
  cc/.style={draw=SMUGold, thick, rounded corners=2pt, align=center, minimum height=0.9cm, inner sep=3pt, fill=SMUGold!12},
  rec/.style={draw=black!60, rounded corners=2pt, align=center, minimum height=0.9cm, inner sep=3pt, fill=black!4},
  arr/.style={-{Stealth[length=1.6mm]}, thick, SMUBlue!80},
  dsh/.style={-{Stealth[length=1.6mm]}, thick, dashed, black!50},
  lab/.style={font=\tiny, fill=white, inner sep=1pt, align=center}
]
\node[box, minimum width=3.2cm] (cheap) at (0,0) {\textbf{Cheap tier}\\ states and proves, all day};
\node[cc, minimum width=3.2cm] (inbox) at (5.2,0) {\textbf{Inbox}\\ the frontier agent, by value};
\node[rec, minimum width=3.2cm] (kb) at (10.4,0) {\textbf{Knowledge base}\\ what is true (Lean)};
\node[rec, minimum width=3.2cm] (mem) at (5.2,-2.2) {\textbf{Memory}\\ every attempt; hand-ups open\\ until resolved};
\node[box, minimum width=3.2cm] (rel) at (10.4,-2.2) {\textbf{Release, 20:00}\\ lists what was returned};
\node[box, minimum width=3.2cm] (retry) at (0,-2.2) {\textbf{Retry}\\ after two weeks,\\ a few a day, by value};
\draw[arr] (cheap) -- node[lab, above=1pt]{too hard, with} node[lab, below=1pt]{what was tried} (inbox);
\draw[arr] (inbox) -- node[lab, above=1pt]{done} (kb);
\draw[arr] (cheap.north) to[bend left=18] node[lab]{proved} (kb.north);
\draw[arr] (inbox) -- node[lab]{returned,\\ with reasons} (mem);
\draw[arr] (mem) -- (rel);
\draw[arr] (mem) -- node[lab, below=1pt]{given up on} (retry);
\draw[arr] (retry) -- node[lab]{reasons in\\ the prompt} (cheap);
\draw[dsh] (cheap.east |- 0,-0.3) to[out=-20, in=180] node[lab, pos=0.55]{every attempt} (mem.west |- 0,-1.95);
\end{tikzpicture}
\end{center}
\caption{What happens to a task that is too hard. The cheap tier hands it up to the frontier agent's inbox; done, it reaches the knowledge base through Lean; returned, it stays open in memory with the frontier agent's reasons and is listed at the day's release. Everything given up on goes back to the cheap tier after two weeks, with those reasons, and a retry that fails again waits for the next round rather than going up a second time.}\label{fig:retry}
\end{figure}
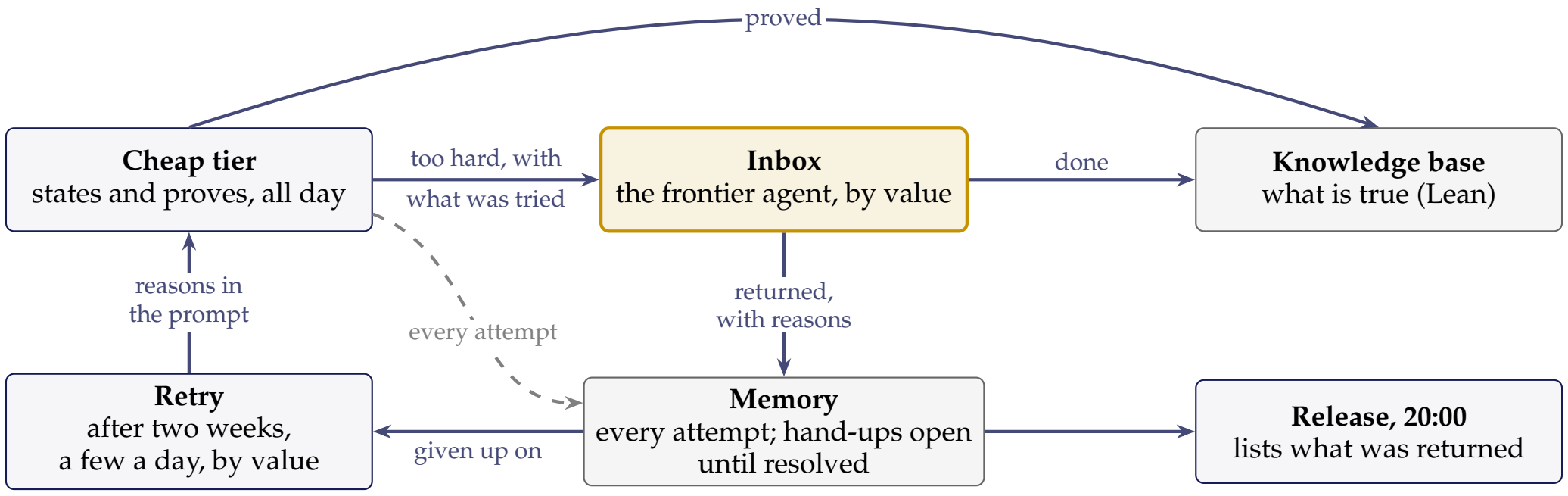

\paragraph{Nothing Is Given Up for Good.}\label{sec:retry} Giving up is a statement about today. A problem out of reach now may not be once the library holds more lemmas, or the models are better; but trying everything again every day would spend the budget on what failed yesterday. So giving up is recorded, reported and revisited, in a loop (Figure~\ref{fig:retry}). What the frontier agent cannot do either, it returns with its reasons; memory keeps the item open with them, and the day's release lists what was returned, for a person to see. After two weeks, everything the agents gave up on---a parked open problem, an entry no statement survived for, whatever the frontier agent returned---goes back to the cheap tier, a few items a day, most valuable first, with the earlier reasons in the prompt. A retry that fails again waits for the next round, and is not handed up a second time, so the frontier agent's quota is spent on new problems rather than on old ones. Nothing in the loop needs a decision from anyone: the record of each failure carries what the next attempt needs.

\paragraph{Cooperation Without a Coordinator.} No process schedules the others; they meet only in the knowledge base, where taking a piece of work is atomic, so two processes do not take the same work. This keeps most failures local: a lane that dies is restarted without the others being affected, and the frontier agent can be absent for a day without the cheap lanes stopping (Appendix~\ref{sec:scheduling}). The exception on the record, a hung step that held off every frontier session for two days, is in \S\ref{sec:run}.

\paragraph{Running Without the Frontier Agents.}\label{sec:switch} The frontier agents' work on the inbox and on questions has a cheap fallback, chosen by two settings; the campaigns have none. With the inbox off, nothing is handed up and the cheap tier's own verdict stands: an entry it cannot state is set aside and a statement it cannot prove is retired or parked, both until the next retry, and a blog post that passes its checks is published. With the proposing lane off, the cheap Proposer raises questions from the library when the stating queue runs dry. We run with both on, since the frontier agents state, prove and judge better; but the daily cycle does not stop when their quotas do.

\subsection{What Lean Decides}\label{sec:decides}

An unattended agent makes thousands of small decisions a day. Table~\ref{tab:decides} lists those that we moved from a model's report to a mechanical check, with what the record of the run shows about each. Most rows are described above; the campaigns, the research-level label and the self-edits of the prover are described in the next three sections.

\begin{table}[t]
\begin{center}
\small
\begin{tabularx}{\textwidth}{@{}>{\raggedright\arraybackslash}p{3.5cm} >{\raggedright\arraybackslash}p{4.3cm} Y@{}}
\toprule
\textbf{Decision} & \textbf{Decided by} & \textbf{What the record shows} \\
\midrule
Is the statement proved? & A clean offline Lean build, standard axioms only & 128 proofs accepted by the fast interactive check were refused \\
\addlinespace[2pt]
What does it use? & The dependencies Lean reports & Read from the proof text instead, 1{,}170 edges in 795 modules were wrong \\
\addlinespace[2pt]
Is the statement false? & Lean proves its negation & 71 statements refuted in Lean; 72 more only claimed false by a model, and kept as claims \\
\addlinespace[2pt]
Does it say what it should? & A blind two-way round trip; Lean decides equivalence where it can & 1{,}762 statements sent back as mismatched, 50 as vacuous \\
\addlinespace[2pt]
Is a question worth asking? & A stated source, computation on small cases, and a Referee & None of 69 questions from a cheap model was approved on its score; with the checks, 48 self-posed problems are settled \\
\addlinespace[2pt]
Is a campaign moving? & Lean proves the bottleneck statement the campaign named (\S\ref{sec:campaigns}) & The agents' notes said ``moved'' in 43 of 113 sessions, with no goal reached; under Lean's mark, 14 of 25 goals were settled \\
\addlinespace[2pt]
Is it research-level? & A stated rule, and an approved short paper (\S\ref{sec:publish}) & 180 of 395 drafts were dropped; before the rule, a restated known identity was announced \\
\addlinespace[2pt]
Is a self-edit kept? & A frozen benchmark, replayed in time and judged by Lean, with a held-out half (\S\ref{sec:rsi}) & The first candidate proved 41 of 70 items against 44, and was rejected \\
\bottomrule
\end{tabularx}
\end{center}
\caption{Decisions taken away from a model's report. Each row is a decision that an unattended agent must make. The middle column gives the mechanical check that now makes it; the right column gives what the record of the run shows about it. Events are counted to 15 December 2026; states of the library and the memory are those of 16 December.}\label{tab:decides}
\end{table}

\section{Campaigns: Lean Judges Progress}\label{sec:campaigns}

\begin{figure}[t]
\centering
\includegraphics[width=\linewidth]{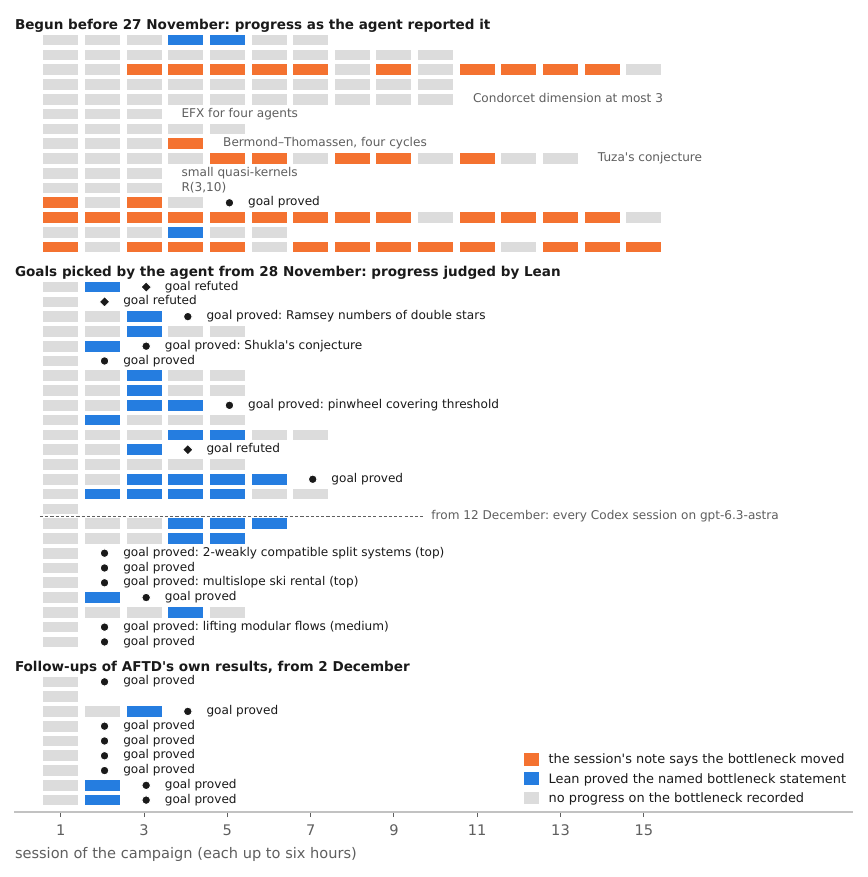}
\caption{\textbf{Campaigns, before and after Lean judged their progress.} Each row is one campaign and each rectangle one session of a frontier agent, in order. Top, campaigns begun before 27 November 2026, when a session counted as progress if its own note said that the bottleneck had moved (orange). Middle, goals picked by the agent from 28 November, when a session counts only if Lean proved the bottleneck statement that the blueprint named (blue). Bottom, follow-up questions drawn from AFTD's own results. A circle marks a goal proved and a diamond a goal refuted, both in Lean. The dashed line in the middle group marks 12 December, from which every Codex session ran on \texttt{gpt-6.3-astra}. A campaign here is any statement that was ever a campaign goal and had at least one long session by 15 December (49 statements, 221 sessions, 768 hours); for sessions before 27 November the mark is read from the session's own note. Some campaigns were still running.}\label{fig:campaigns}
\end{figure}

Three weeks of the streams above produced a library growing by a hundred and fifty theorems a day and no result that would lead a paper. The hardest statements need more than a session: one agent's attention over many, a plan that survives between sessions, and a way to tell when the plan has failed. A \emph{campaign} gives them that, and a funnel decides which statements get one (Appendix~\ref{sec:campdetail}). Figure~\ref{fig:campaigns} shows every campaign of the run, session by session.

\paragraph{From Breadth to Depth.} A cheap session first screens each interesting open problem: it computes the smallest cases and says what they show---a pattern, a counterexample, a proof idea, or nothing. A Codex session then picks the next goals, with the screen, the post-mortems of earlier campaigns and the web in front of it; it states each goal in Lean, through the same gates as everything else, and ranks them, and the best start by themselves when a campaign slot is free. Nobody chooses after it. A campaign keeps a \emph{blueprint}: the goal, the literature checked, the route as a list of lemmas, the \emph{bottleneck}---the one step the route stands on---and what the next session does first. Each session works for hours, hands the routine lemmas to the cheap lanes, which prove them meanwhile, and rewrites the blueprint for the next.

\paragraph{When the Agent Judged Its Own Progress.} The first campaigns, from 29 October, went to long-standing problems, among them the Condorcet dimension, the existence of EFX allocations for four agents and Tuza's conjecture; until 18 November the maintainer chose their goals. Each proved dozens of lemmas around its problem and stalled where its literature stalls. A campaign continued while its agent's notes said that the bottleneck had moved, and the notes said so in 43 of the 113 sessions held under that rule, 41 of them in campaigns that never reached their goal (Figure~\ref{fig:campaigns}, top). On one campaign four consecutive notes reported movement while all seven lemmas of its route stayed unproved. Fifteen campaigns begun before 27 November took 123 sessions and 413 hours; one reached its goal, in December, after it had been picked again under the rules that follow.

\paragraph{Lean Judges Progress.} Since 27 November the bottleneck must be a Lean statement named in the blueprint, and a session counts as progress only if Lean proves that statement before the next session starts. Past its first five sessions, a campaign that makes no such progress in two sessions running gets one last session to write up what it has, and ends.

\paragraph{The Goal Must Itself Be Top.} The choice of goals had passed to the agent on 18 November, and from 28 November the picking session ran on Codex's strongest model. A campaign's budget is about ten sessions, so its picks were asked for footholds: small cases that can be computed. Given that, Codex picked finite instances---a grid's extremal number at one size, one dimension of a cube---and settled two of them within two sessions, by refuting the conjectured values. Both are real answers, to small questions, and both are rated low or medium by our own rule, since an instance is not the general question. So, from the same day, the goal must be the general statement, and the pick must ask how a proof of exactly that statement would be rated; instances are lemmas on its route.

\paragraph{What Changed.} Of the twenty-five goals picked from 28 November to 15 December, fourteen were settled within a median of two sessions: eleven proved and three refuted (85 sessions, 327 hours in all; Figure~\ref{fig:campaigns}, middle). One of the first four proved goals turned out to be known already. Lean marked progress in 27 of the 79 sessions that began with a named bottleneck statement. Among the goals picked on 1 December was Shukla's conjecture on the collapsibility of Vietoris--Rips complexes of hypercubes, which a campaign settled in two sessions (\S\ref{sec:top}). This is a comparison within one run, in which the mark, the model and the rule on goals changed within two days; it shows what the combination delivered, not the effect of each part.

\paragraph{Follow-Ups Are Not Campaigns.} From 2 December the campaigns also took the follow-up questions of AFTD's own results (\S\ref{sec:rsi}), and took them first. In five days nine of the slots went to them; eight were proved, in one to six hours each and 28 hours in all, and every one was rated medium, for the reason follow-ups exist: each carries a result's method one step further, and the reviews say so (``extending the earlier general transition theorem'', ``a follow-up question of that paper rather than its central topic''). Time was not what the campaigns lacked: in the week to 8 December they had 241 of Codex's 273 hours of long sessions. So since 8 December a campaign slot takes only a goal picked as top, and the follow-ups go to Codex's ordinary queue of long sessions, where they still give medium results without holding a slot (Figure~\ref{fig:campaigns}, bottom).

\paragraph{A Newer Model.} The campaigns ran on \texttt{gpt-6.2-astra} from 28 November, and Codex's other long sessions on \texttt{gpt-6.1-terra}. When Codex resumed on 12 December, after three days without quota, every one of its sessions ran on \texttt{gpt-6.3-astra}. Of the nine goals picked from that day to 15 December, six were proved, five of them in a single session of one to three hours, and three are still open; two of the six are rated top. Of the sixteen picked from 28 November to 11 December, eight were settled, five proved and three refuted, one of them top. Over the same days one more top result came from a long session outside the campaigns (\S\ref{sec:top}). This too is a comparison within one run, over four days, on goals that differ; it records a change in what the campaigns delivered, not its cause.

\section{Improving Itself}\label{sec:rsi}

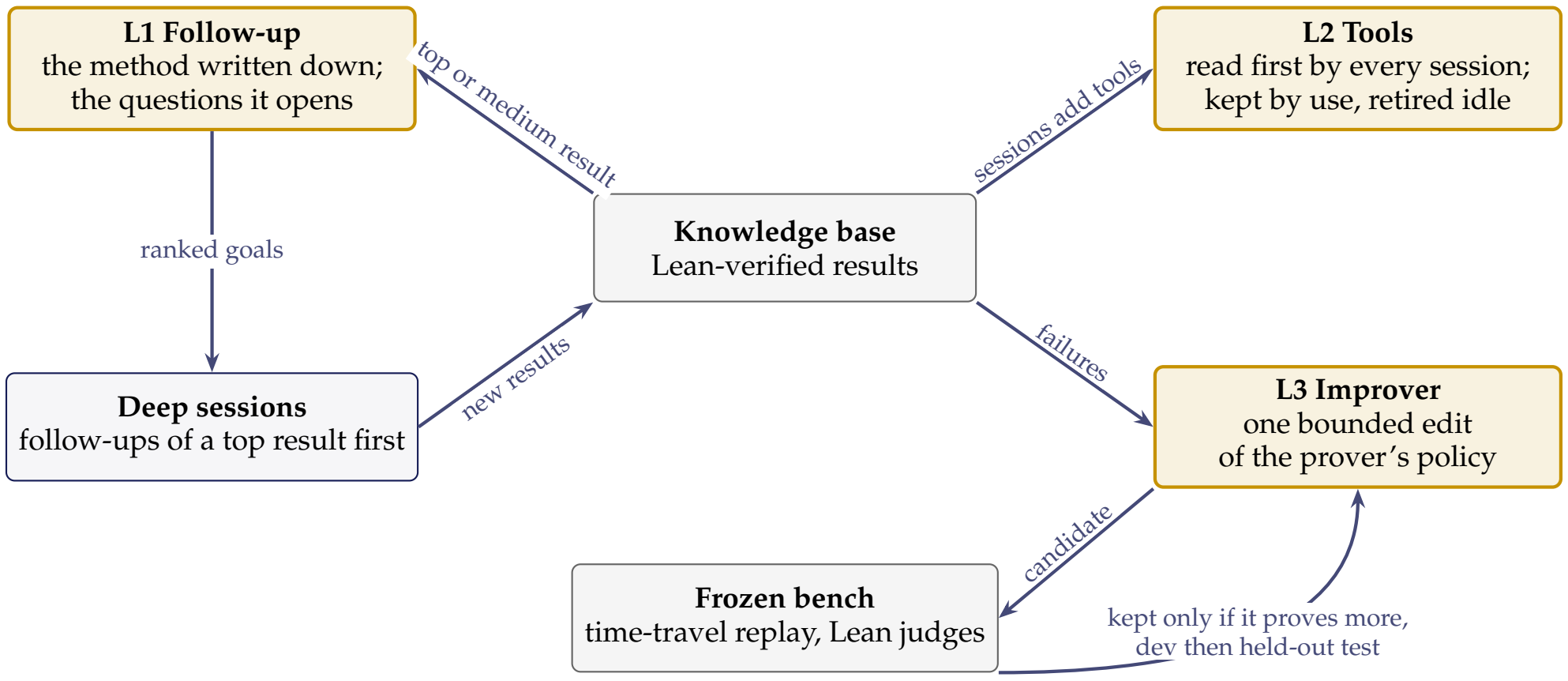
\begin{figure}[t]
\begin{center}
\begin{tikzpicture}[
  font=\scriptsize,
  box/.style={draw=SMUBlue, rounded corners=2pt, align=center, minimum height=0.9cm, inner sep=3pt, fill=SMUBlue!4},
  cc/.style={draw=SMUGold, thick, rounded corners=2pt, align=center, minimum height=0.9cm, inner sep=3pt, fill=SMUGold!12},
  rec/.style={draw=black!60, rounded corners=2pt, align=center, minimum height=0.9cm, inner sep=3pt, fill=black!4},
  arr/.style={-{Stealth[length=1.6mm]}, thick, SMUBlue!80},
  lab/.style={font=\tiny, fill=white, inner sep=1pt, align=center}
]
\node[rec, minimum width=3.2cm] (kb) at (0,0) {\textbf{Knowledge base}\\ Lean-verified results};
\node[cc, minimum width=3.4cm] (fu) at (-4.8,1.5) {\textbf{L1 Follow-up}\\ the method written down;\\ the questions it opens};
\node[box, minimum width=3.4cm] (camp) at (-4.8,-1.5) {\textbf{Deep sessions}\\ follow-ups of a top result first};
\node[cc, minimum width=3.4cm] (tools) at (4.8,1.5) {\textbf{L2 Tools}\\ read first by every session;\\ kept by use, retired idle};
\node[cc, minimum width=3.4cm] (imp) at (4.8,-1.5) {\textbf{L3 Improver}\\ one bounded edit\\ of the prover's policy};
\node[rec, minimum width=3.4cm] (bench) at (0,-3.1) {\textbf{Frozen bench}\\ time-travel replay, Lean judges};
\draw[arr] (kb.north west) -- node[lab, sloped, above]{top or medium result} (fu.east);
\draw[arr] (fu) -- node[lab]{ranked goals} (camp);
\draw[arr] (camp.east) -- node[lab, sloped, below]{new results} (kb.south west);
\draw[arr] (kb.north east) -- node[lab, sloped, above]{sessions add tools} (tools.west);
\draw[arr] (kb.south east) -- node[lab, sloped, above]{failures} (imp.west);
\draw[arr] (imp.south west) -- node[lab, sloped, above]{candidate} (bench.east);
\draw[arr] (bench.south east) to[out=0, in=-90] node[lab, pos=0.55]{kept only if it proves more,\\ dev then held-out test} (imp.south);
\end{tikzpicture}
\end{center}
\caption{The three self-improvement loops. L1 turns each result's method into the next goals, which go to Codex's long sessions (until 8 December, to the campaigns); L2 keeps the computations the agents write as tools that every session reads first; L3 edits the prover's policy and keeps an edit only if the frozen bench, judged by Lean, says it proves more. The models are never trained.}\label{fig:rsi}
\end{figure}

Every change described so far was made from outside: the maintainer, with an operator agent, read the logs, found a failure and changed a rule, a prompt or a model; the agents' prompts alone were changed in 71 commits since October, every one by hand. The system itself grew only its library, its memory and its question list. That loop compounds only modestly so far: the share of each week's new theorems whose proof uses one of AFTD's own theorems proved at least three days earlier has stayed at 7--10\% since mid-October, apart from two weeks at 20\% (23--29 November) and 15\% (7--13 December), and about three in ten of the theorems behind research-level results rest, directly or through other results, on such older results. But nothing in it makes the agents better at their work. Since 2 December three loops are meant to, each closed by Lean and none by a model's opinion (Figure~\ref{fig:rsi}). The models stay fixed: AFTD does not train them.

\paragraph{L1: Results Compound.} The people who find a technique are the ones who apply it next. So each result rated top, and a few medium ones a day, gets a session of the strongest frontier agent that writes the method down---the idea that carried the proof, the Lean declarations that hold it, where else it should work, what it does not do---and states the questions it opens: the conjecture's stronger form, the next regime, the same method on neighbouring problems, each computed on small cases and stated through the gates. These goals go to Codex's long sessions, a top result's first; until 8 December they went to the campaigns before the week's picks (\S\ref{sec:campaigns}). The notes are read first by every later session, so a route that reuses a method found here is preferred and says which.

\paragraph{L2: Tools Are Kept.} A campaign writes a SAT encoding, an enumerator of small graphs, a search over Hamming space, and the next campaign writes it again. Now a computation others would write again is kept as a tool: a module with its purpose, its use and a self-test that must pass before it is kept. Every session sees the list first and loads a tool by name; each use is recorded, so that a tool nobody uses can be retired; none has been yet.

\paragraph{L3: The Policy Is Edited, the Bench Decides.} Once a week a Codex session reads the prover's failures---in the bench run of the current policy and in the live record---finds one pattern that costs many items, and writes one bounded edit of the prover's base prompt, with its hypothesis. The edit is run on a frozen benchmark of 150 statements the library has settled, replayed as the library stood before each was first tried, with no memory of how it was solved, on a copy of the database; Lean judges every proof, and a proof that uses a lemma proved later is rejected (Appendix~\ref{sec:campdetail}). The edit is kept only if it proves clearly more of the same development items, and no fewer of the held-out ones; it then becomes the policy the lanes run, and the policy it replaces is archived with the reason. An edit may not name a benchmark item. So the system can change how it proves, and a change is kept only when Lean's count on the benchmark says that it proves more.

\paragraph{What Has Run.} In the loops' first week, to 8 December, L1 ran one session a day: seven technique notes, and 17 follow-up goals stated in Lean, of which nine became campaigns and eight were proved, all medium (\S\ref{sec:campaigns}); by 16 December it had written fourteen notes. L2 kept 577 tools by 16 December; 329 were used by at least one session and 127 by two or more.

L3 has judged one edit, on 3 December. The current policy proved 44 of the 70 development items (all 21 easy, 6 of 30 hard, 17 of 19 from the frontier agents). The candidate, which told the prover to split a finite verification that times out into smaller cases checked in Lean, proved 41: it won one item and lost four, so it was rejected, and the policy is unchanged. On 8 December the current policy was also run once on the held-out half, to measure the prover alone: it proved 49 of 80 (all 19 easy, 4 of 30 hard, 26 of 31 from the frontier agents), 93 of the 150 in all. In each run the replay rejected 9 to 11 proofs that used a declaration proved later. The second candidate, on 9 December, was not judged: every item of its run timed out in Lean before the prover could answer, and the improver recorded the void run as a rejection, which it should not have. Two weeks are too short to say whether the loops make the agent better; what they show is that the bench refused a plausible edit, and that the follow-ups so far were quick to settle and rated medium.

\section{Public Release}\label{sec:publish}

A public record of machine-checked mathematics is only useful if it never claims more than was checked. So the day is published by code, once, at a fixed time and waiting for no lane, from the private repository to the public one, which is never edited by hand. Two rules hold for everything published: the site does not build if any text names a declaration that is not a verified theorem, and every prose text a model writes is checked against the material it came from---no number or citation it lacks, no named researcher, no claim of priority.

\paragraph{The AFTD Platform.} The site shows every declaration with its Lean source, provenance, axioms and dependencies, lets a reader step through a proof with Lean's goals, draws the dependency graph, and keeps the open-problem list with where each entry stands in Lean. Anyone can challenge a result, a definition or a claim of novelty through public forms (Appendix~\ref{sec:platform}).

\paragraph{Summary Reports.}\label{sec:researchlevel} A reader cannot follow thousands of declarations, so the news, the weekly reports and the monthly reports summarize them, and lead with the research-level results. That label must be both checkable and conservative: checkable, so that anyone can see why a result has it, and conservative, so that nothing announced is ever taken back. A proved theorem is a candidate when it settles an entry of the open-problem list, refutes a published claim, answers a question that grows out of a recent paper, or is recorded as going beyond the literature in a stated way. It becomes research-level only when a short paper about it is approved for the blog. Earlier, every original theorem counted, and a determinant identity restated for the permanent was announced as research; the exact rules and their history are in Appendix~\ref{sec:platform}.

\paragraph{Research Blogs.} A one-line announcement does not tell a reader what was asked, what was known and how the proof goes; a short paper does. So each research-level result gets one: a cheap model drafts it from material assembled by code---the Lean statements and proofs, the definitions, the paper's own words---mechanical checks and a second reading refuse anything the material does not support, and the frontier agent reviews it as soon as it is drafted. Its approval is what makes the result research-level, and a result is announced only once its post is approved. This is meant to keep announcements from being taken back; tiers and a label have nevertheless been corrected afterwards (\S\ref{sec:top}, Appendix~\ref{sec:limits}). Approved posts are published in English and in a checked Chinese translation.

\section{Results}\label{sec:res}

Two kinds of number are reported. States of the library, the open-problem list and the memory's verdicts are those of the knowledge base on the morning of 16 December 2026. Time series and counts of events---theorems accepted per day, attempts, refusals at the gates, campaign sessions, approved short papers---run to a cut-off at 20:00 (UTC+8) on 15 December: a theorem is assigned to the reading day on which Lean first accepted it and to the tier that stated it, and only theorems and lemmas stated by AFTD and still proved at the cut-off are counted. Both are computed by scripts from the same database, kept with the agent's code. No statistical test is used; every count is a complete enumeration of the record.

\subsection{The Library and the Open-Problem List}\label{sec:library}

The library holds 24{,}113 proved declarations with 136{,}975 dependency edges (Table~\ref{tab:kbnow}). Of these, 17{,}052 were stated here, among them 11{,}142 theorems: 9{,}160 lemmas toward other nodes, 1{,}257 formalizations of published results, 714 original results and 11 errata, which refute claims printed in seven papers. Of the 1{,}257, 59 settle an entry of the open-problem list: there the label records that the statement comes from a paper, not that a proof was known. The other 7{,}061 were imported from TCSlib, EconCSLib, CSLib, PhysLib and its QuantumInfo part, each compiled here against our Lean and Mathlib (Appendix~\ref{sec:provenance}). A further 10{,}062 statements are unproved, most of them pieces of open problems; 68 are stuck and 798 were rejected.

\begin{figure}[t]
\centering
\includegraphics[width=\linewidth]{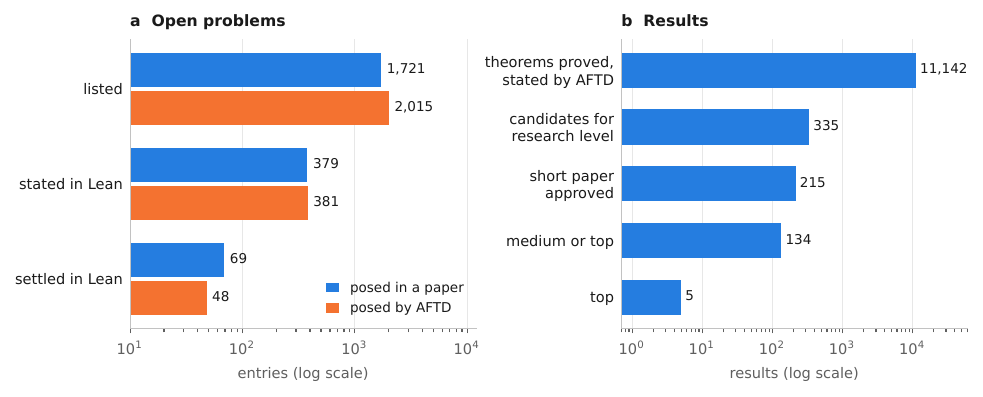}
\caption{\textbf{From the literature to results.} \textbf{a}, Open problems on AFTD's list on 16 December 2026, by who posed them, at three stages: listed, stated in Lean~4, and settled by a Lean proof of the problem or of its negation. \textbf{b}, What becomes of a proved theorem. Of 11{,}142 theorems that AFTD stated and proved, 335 are candidates for the research-level label by a stated rule; 215 results have an approved short paper by 15 December, 134 of them rated medium or top, and five top. Horizontal axes are logarithmic.}\label{fig:funnel}
\end{figure}

The scout has screened 14{,}614 papers and read 1{,}389 in full. Table~\ref{tab:openlist} and Figure~\ref{fig:funnel}a show where the 3{,}736 entries of the open-problem list stand. The scout also listed 2{,}806 results that papers prove, of which 753 have been stated so far and 305 proved.

\begin{table}[t]
\begin{center}
\small
\begin{tabular}{lrrrrrr}
\toprule
\textbf{Posed} & \textbf{Settled} & \textbf{Stated} & \textbf{Not yet stated} & \textbf{Solved elsewhere} & \textbf{Dropped} & \textbf{Total} \\
\midrule
in a paper & 69 & 310 & 1{,}317 & 25 & 0 & 1{,}721 \\
by AFTD & 48 & 333 & 695 & 8 & 931 & 2{,}015 \\
\midrule
Total & 117 & 643 & 2{,}012 & 33 & 931 & 3{,}736 \\
\bottomrule
\end{tabular}
\end{center}
\caption{The open-problem list on 16 December 2026. ``Settled'' means that Lean proved the problem or its negation; ``Stated'' that it is stated in Lean but not settled; ``Solved elsewhere'' that a solution was reported in the literature.}\label{tab:openlist}
\end{table}

\begin{table}[t]
\begin{center}
\small
\begin{tabular}{lrrrr}
\toprule
\textbf{Domain} & \textbf{Proved} & \textbf{Theorems} & \textbf{Stated here} & \textbf{Imported} \\
\midrule
Theoretical computer science & 15{,}287 & 10{,}138 & 12{,}844 & 2{,}443 \\
Game theory and economics & 4{,}332 & 2{,}382 & 2{,}585 & 1{,}747 \\
Physics & 3{,}395 & 2{,}013 & 761 & 2{,}634 \\
Number theory & 573 & 447 & 573 & 0 \\
Optimization & 339 & 184 & 226 & 113 \\
Logic and foundations & 104 & 28 & 15 & 89 \\
Probability and statistics & 52 & 39 & 17 & 35 \\
Not yet assigned & 31 & 28 & 31 & 0 \\
\midrule
Total & 24{,}113 & 15{,}259 & 17{,}052 & 7{,}061 \\
\bottomrule
\end{tabular}
\end{center}
\caption{Proved declarations by domain on 16 December 2026. ``Theorems'' counts theorems and lemmas; the rest are definitions, structures and inductive types. ``Stated here'' counts declarations written by AFTD's agents, ``Imported'' those that were compiled here from other Lean libraries.}\label{tab:kbnow}
\end{table}

\subsection{A Run of 73 Days}\label{sec:run}

\begin{figure}[t]
\centering
\includegraphics[width=\linewidth]{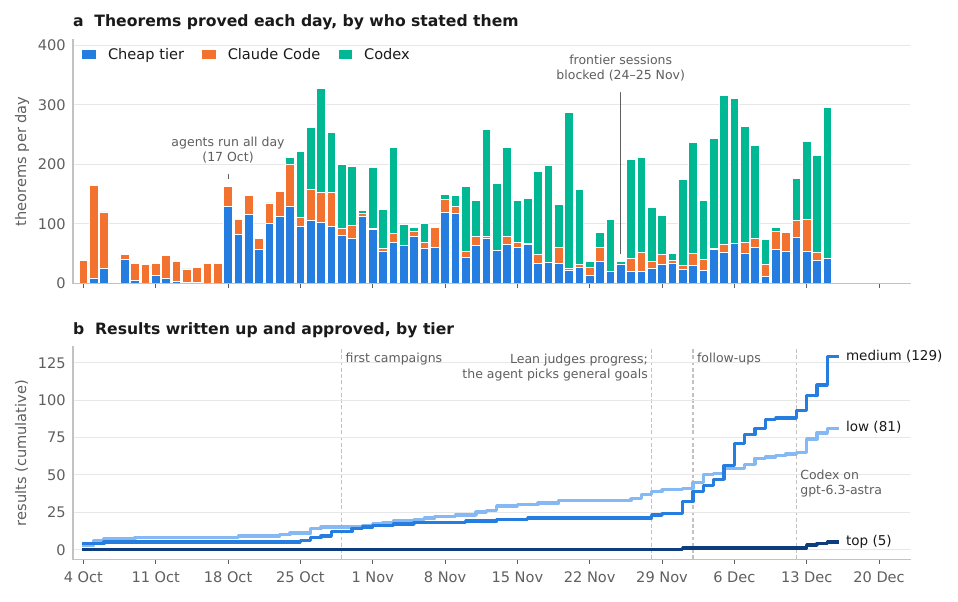}
\caption{\textbf{The 73-day run.} \textbf{a}, Theorems accepted by Lean on each reading day (20:00 to 20:00, UTC+8), by which tier stated them. Only theorems that AFTD stated are counted; imported libraries are excluded. The agents have run around the clock since 17 October. On 24 and 25 November a hung step blocked every frontier session and the cheap tier ran alone; from 9 to 11 December Codex's quota had run out. \textbf{b}, Cumulative research-level results, by the date of the approved short paper and by rating (low, medium, top). Dashed lines mark the first campaigns (29 October), the change to progress judged by Lean and to general goals picked by the agent's strongest model (27--28 November), the first follow-up questions drawn from AFTD's own results (2 December), and the day from which every Codex session ran on \texttt{gpt-6.3-astra} (12 December).}\label{fig:run}
\end{figure}

In the 73 reading days from 4 October to 15 December 2026, Lean accepted 10{,}754 theorems that AFTD had stated (Figure~\ref{fig:run}a): 5{,}399 stated by Codex, 3{,}719 by the cheap tier and 1{,}636 by Claude Code. The rest of the 11{,}142 above were accepted before 4 October or in the night after the cut-off. The rate in the last week was 168 a day, against 241 in the week before, because Codex's quota ran out on 9 December and its sessions resumed only on 12 December. The cheap lanes cost US\$3{,}358 over the whole run. The frontier agents run on subscription quotas that we do not meter, so the full cost of a result is not known.

\paragraph{Lanes Keep the Run Alive.} The run is sustained by keeping each kind of work in a lane of its own (\S\ref{sec:lanes}). The record contains one failure that spread: on 24 and 25 November a hung step kept every frontier session from starting, and the cheap tier went on alone, at 107 and then 37 theorems a day, until the sessions returned (Figure~\ref{fig:run}a). Six times Codex's quota ran out, the last time from 9 to 12 December, and its hourly limit still holds its sessions off for hours on some days (Appendix~\ref{sec:lessons}); the other lanes went on each time. The frontier agents state most of the theorems and produce most of the research-level results; the cheap tier proves the lemmas beneath them and keeps the system alive without them. Of the statements handed up to it, Claude Code proved 193 and returned 408 with its reasons, and it approved or dropped 214 short papers; Codex took 340 items of the deep queue and the campaigns, closed 39 and returned 299 with a route, and reviewed 128 short papers.

\paragraph{The Cheap Prover Alone.} The frozen benchmark of \S\ref{sec:rsi} gives a controlled view of this division. On 150 theorems that the library has settled, each replayed as the library stood before it was first tried, the cheap prover working alone---one attempt, no memory, no frontier agent---proved all 40 that it had proved at its first try in the run, but only 10 of the 60 on which it had failed in the run and a frontier agent later succeeded; on 47 of those it asked for a split into lemmas. It also proved 43 of the 50 that only a frontier agent had ever tried. The held-out half of the benchmark, run once, agrees with the development half (49 of 80 against 44 of 70). The two tiers thus contribute differently: on the hard statements the rest of the system---the split, the memory, the frontier agent---is what finishes five in six, whereas much of what the frontier agents state for themselves the cheap prover can prove alone, so that there the frontier agents' contribution is the statement. The hard stratum is selected by the cheap prover's failure in the run, so its low score is partly by construction.

\paragraph{Failure Is Recorded.} The memory holds 62{,}976 attempts, 38{,}368 of them computational experiments. Of the proving attempts, 10{,}575 ended in a proof, 1{,}758 in a split into lemmas, 1{,}049 in failure and 248 in a report that the statement itself was wrong. A statement known to fail is refused when it is proposed again, before any model spends money on it, which happened 103 times; 544 statements are recorded as out of reach for now. Everything the agents gave up on returns to the cheap tier after two weeks, with the earlier reasons in the prompt (\S\ref{sec:retry}); those reasons are what the next attempt starts from.

\subsection{Research-Level Results}\label{sec:rl}

Volume is not significance. There are 335 proved theorems that are candidates for the research-level label by the rules of \S\ref{sec:researchlevel}; 51 of them settle an entry that a paper posed. A candidate becomes research-level only when a short paper about it is approved: of 395 drafts to 15 December, 180 were dropped and 215 approved, covering 310 theorems. Each approved result carries a tier, judged by what changes once it is known, not by who posed the question or when: \emph{low} when it goes beyond the literature only on one instance, one parameter value or one case of a family; \emph{medium} for a general statement answering a question a recent paper leaves open, or a counterexample with a structural reason, which a specialist would cite; \emph{top} for a result that settles a well-known problem or the central question of a paper or a line of work, the kind of result that leads a paper at a leading venue of its field. Of the 215, 81 are low, 129 medium and five top (Table~\ref{tab:tiers}, Figure~\ref{fig:funnel}b, Figure~\ref{fig:run}b; Appendix~\ref{sec:toplist} lists the top and medium ones).

The middle tier has been steady since late November: 47 medium results were approved in the seven days from 2 December, eight of them the follow-ups of \S\ref{sec:campaigns}, against 21 from October to 27 November, before the campaign rules of 27--28 November. The top tier followed only later: one result was rated top on 1 December, none from 2 to 12 December, and four from 13 to 15 December, once every Codex session ran on \texttt{gpt-6.3-astra}.

\begin{table}[t]
\begin{center}
\small
\begin{tabular}{lrrrr}
\toprule
\textbf{Reading day} & \textbf{Low} & \textbf{Medium} & \textbf{Top} & \textbf{Total} \\
\midrule
1--31 October & 16 & 15 & 0 & 31 \\
1--27 November & 21 & 6 & 0 & 27 \\
28 November -- 1 December & 4 & 11 & 1 & 16 \\
2--11 December & 23 & 56 & 0 & 79 \\
12--15 December & 17 & 41 & 4 & 62 \\
\midrule
Total & 81 & 129 & 5 & 215 \\
\bottomrule
\end{tabular}
\end{center}
\caption{Research-level results with an approved short paper, by tier and by the reading day the paper is dated, to 15 December 2026. The papers began on 20 October; those on earlier results carry the day of the result. From 28 November the campaigns' goals were picked by Codex's strongest model and had to be the general statement; from 2 December the campaigns also took the follow-ups of AFTD's own results; from 12 December every Codex session ran on \texttt{gpt-6.3-astra}. The top and medium results are listed in Appendix~\ref{sec:toplist}.}\label{tab:tiers}
\end{table}

\subsection{The Five Top Results}\label{sec:top}

\paragraph{The First.} \citet{shukla2023vr} conjectured that the collapsibility number of the Vietoris--Rips complex of the $n$-dimensional hypercube at scale $r$ is $2^r$ for every $n>r\ge1$, and proved it for $r\le3$. In November 2026 \citet{selvaraja2026collapsibility} proved it for $n=r+2$ and every $r$, conditionally improved the general upper bound, named $(n,r)=(7,4)$ as the smallest open case, and stated a conjecture on skew set-pair systems that would imply Shukla's. A campaign picked Shukla's conjecture on 1 December and settled it in two sessions, about five hours: it proved the conjectured set-pair bound---a skew system whose first endpoints are pairwise close has at most $2^r$ pairs, because appending the pairs in reverse order with their endpoints exchanged gives an ordinary skew system of twice the length---together with the exterior-algebra theorem behind the ordinary bound, which the paper had assumed, and lifted the bound to a collapse of every induced subcomplex. Every step is in Lean.

\paragraph{Four More in Three Days.} No result was rated top in the next eleven reading days. In the three that followed, 13 to 15 December, four were, at least one each day, all proved in Codex sessions on \texttt{gpt-6.3-astra}. The first two below were each settled in the first session of a campaign. The third came in the sixth session of a campaign begun in October, whose goal, the value for every $m$, remains open. The fourth came in a long session on a problem that the hourly screen had flagged.
\begin{itemize}[leftmargin=*, topsep=2pt, partopsep=2pt, parsep=0pt, itemsep=2pt]
\item \emph{Split systems.} A 2-weakly compatible split system on $n$ elements has at most $Cn^2$ splits for an absolute constant $C$, so the maximum is $\Theta(n^2)$, where \citet{wu2026splits} had $n^2\exp(B(\log\log n)^2)$.
\item \emph{Multislope ski rental.} With $n+1$ options, the optimal deterministic ratio falls short of four by a deficit of order $n^{-2/3}$, as \citet{meng2026skirental} conjectured.
\item \emph{Davenport constant.} For all sufficiently large $m$, the Davenport constant of the box $[-m,m]^2$ is $4m^2-q(m)$, with $q(m)$ the least prime not dividing $m$, the value \citet{plagne2026davenport} conjecture for every $m\ge2$; the threshold is not explicit and small $m$ remain open.
\item \emph{Powered distances in the plane.} For every integer $p\ge2$, a sum of $2p$-th powers of distances that is constant on a circle needs at least $p+1$ points off its centre, and $p+1$ such points have the moments of a regular polygon centred there; the last step, from these moments to the polygon, is elementary and not in Lean. This is the planar case of a conjecture of \citet{khandhawit2026potentials}, and it contains the conjecture of \citet{nikolov2011powered}, which \citet{khandhawit2026circle} had proved for up to 606 points.
\end{itemize}
Each answers a question its source states as open. Four days on one model do not show a rate, and the goals, the questions and the model all changed at once.

\paragraph{The Audits.} We audited all five in the same way. Each was rebuilt from source in a fresh Lean process, where it uses only Lean's three standard axioms; its statement and definitions were compared with the source by hand; and a search for an earlier proof found none. No one in their fields has judged them.

The same audits rated three other results, first rated top, down to medium. The Ramsey numbers of all even-linked double stars \citep{karamchedu2026doublestars} settle the main conjecture of a paper, but its authors had already proved most of its cases, and knowing the rest changes little; that is why the tier rule now asks what changes once a result is known. The other two answer questions that AFTD posed itself. One is the exact leading constant of the deficit in multislope ski rental and in online bidding, which sharpens the result above but answers no question the paper asks. The other is the least bound for lifting prescribed residues modulo $q\ge3$ to an integer flow on a bidirected graph at every edge connectivity, which extends a lifting lemma of \citet{echeverria2026flows} by the same method, and whose extremal examples use parallel edges and loops.

\subsection{Errata and Other Examples}\label{sec:examples}

Table~\ref{tab:results} gives examples across the tiers; Appendix~\ref{sec:toplist} lists every top and medium result, and Appendix~\ref{sec:answers} the answers to questions from the literature.

Eleven theorems are \emph{errata}: Lean proofs that a claim printed as a theorem, or used inside a published proof, is false. They concern seven papers. Each is a small explicit instance checked by Lean's kernel. Such claims are easy to doubt and tedious to check by hand, and a proof assistant settles them outright. Four of the seven were found between 1 and 6 October, when the maintainer still chose the source papers; three were found by the daily run, one of which turns on a definition that omits a connectedness condition. The agent does not set out to find errors: stating a published result faithfully and failing to prove it leads to the instance on which it fails.

\begin{table}[t]
\begin{center}
\small
\begin{tabularx}{\textwidth}{@{}>{\raggedright\arraybackslash}p{3.5cm} Y >{\raggedright\arraybackslash}p{2.6cm}@{}}
\toprule
\textbf{Source} & \textbf{What Lean proves} & \textbf{Kind} \\
\midrule
Shukla's conjecture \citep{shukla2023vr,selvaraja2026collapsibility} & The collapsibility number of the Vietoris--Rips complex of the $n$-cube at scale $r$ is $2^r$ for all $n>r\ge1$ & conjecture proved (top) \\
\addlinespace[2pt]
Split systems \citep{wu2026splits} & A 2-weakly compatible split system on $n$ elements has $O(n^2)$ splits, so the maximum is $\Theta(n^2)$ & open question settled (top) \\
\addlinespace[2pt]
Multislope ski rental \citep{meng2026skirental} & The optimal deterministic ratio with $n+1$ options is $4-\Theta(n^{-2/3})$ & conjecture proved (top) \\
\addlinespace[2pt]
Davenport constant \citep{plagne2026davenport} & $\mathsf{D}([-m,m]^2)=4m^2-q(m)$, with $q(m)$ the least prime not dividing $m$, for all large $m$ & conjecture proved for large $m$ (top) \\
\addlinespace[2pt]
Powered distances \citep{khandhawit2026potentials} & If a sum of $2p$-th powers of distances is constant on a circle, then at least $p+1$ of its points lie off the centre, for every $p\ge2$ & planar case of a conjecture (top) \\
\addlinespace[2pt]
Double stars \citep{karamchedu2026doublestars} & The two-colour Ramsey number of every even-linked double star, in closed form & conjecture proved \\
\addlinespace[2pt]
Pinwheel covering \citep{jalan2026pinwheel} & The sharp density threshold, which the source treats for three distinct periods, for any number & general theorem \\
\addlinespace[2pt]
Matroid queries \citep{aprile2026matroid} & Deciding connectedness in two deterministic batches takes $\Omega(n\log n)$ independence queries & lower bound \\
\addlinespace[2pt]
Max-$k$-Cut games \citep{gogoi2026maxkcut} & Unweighted Max-$k$-Cut games do not always admit an optimal strong equilibrium: a 182-vertex counterexample for three colours & counterexample \\
\addlinespace[2pt]
Price of fairness \citep{bei2021price}$^\dagger$ & The two-agent price of maximum Nash welfare, known to lie in $[27/23,\,5/4]$, is $27/23$ & gap closed \\
\addlinespace[2pt]
Voting games \citep{fried2026semivalues}$^\dagger$ & A weighted voting game is determined by its swing table among all simple games & conjecture proved \\
\addlinespace[2pt]
Publication games \citep{wang2025publication}$^\dagger$ & A theorem on uniqueness of equilibrium is false: three equilibria exist & erratum \\
\addlinespace[2pt]
Principal--agent problems \citep{gan2024generalized}$^\dagger$ & An identity that a hardness proof uses is false, already on the path with three vertices & erratum \\
\addlinespace[2pt]
Cost of fairness \citep{li2024fair}$^\dagger$ & A stated lower bound on the cost of EF1 is false for two agents & erratum \\
\bottomrule
\end{tabularx}
\end{center}
\caption{Examples of results. Each row is a Lean theorem in the public library, with a short paper on the project's site. An erratum is a proof that a claim printed as a theorem, or used inside a published proof, is false. $^\dagger$Answered between 1 and 6 October 2026, in operator mode (Appendix~\ref{sec:modes}), when the maintainer chose the source papers; the other rows are from the daily run, in which the agent chose what to read and what to attempt. The last row concerns a paper co-authored by two of us (B.~Li and S.~Xing).}\label{tab:results}
\end{table}

\section{Discussion}\label{sec:discussion}

A proof assistant is usually seen as the last step of machine mathematics: the place where a proof is checked. Our experience is that it is more useful as the first principle of the whole system. An unattended agent makes thousands of small decisions a day, and each one made on a model's word is a place where a long run can drift without any error being raised. Where we replaced the word with a check (a negation proved, a named bottleneck proved, a benchmark replayed), the failures that the word had let through were caught (Table~\ref{tab:decides}). The same design may apply wherever a field has a reliable verifier: a type checker, a simulator, an exact solver, an experiment. Several limits should be stated plainly; Appendix~\ref{sec:limits} discusses them, and the platform's own, in full.\label{sec:limitsmain}

\paragraph{Faithfulness.} Faithfulness is checked, not proved, and not yet everywhere. The round trip covers 940 of the 973 proved literature theorems the cheap tier stated and 134 of its 190 original ones; of the frontier agents', it covers all 11 errata, 410 of 524 original results and 99 of 284 formalizations of published results, since until 27 October their command line ran it only on request. Every research-level result has had it, and for deep statements a model, not a tactic, usually decides the equivalence. A round trip compares the Lean with the agent's own English, not with the source; the five top results were also compared with their sources by hand (\S\ref{sec:top}), and a reader can contest any definition through the challenge form.

\paragraph{Significance.} The tiers are rated by the frontier agents. The maintainer audited those of the results to 8 December, and every top result: each rebuilt in a fresh Lean process, its statement compared with its source by hand, and the literature searched for an earlier proof; the audits rated three results first rated top down to medium. No researcher in the fields has judged the results blind, which is the only trustworthy measure of their weight, and five top results in 215 were checked only against their sources and the literature we could search.

\paragraph{What Has Not Been Measured.} Apart from the benchmark of the cheap prover alone, there is no ablation of the two tiers, of memory, of the proving priority or of the campaigns, no baseline of a frontier agent working alone on the same problems with the same budget, no cost per research-level result, and no audit of a random sample of the library by people in the fields. The self-improvement loops have run two weeks, and the improver has judged and rejected one edit.

\paragraph{Where the Results Came From.} The research-level results came mostly from the frontier agents, and the recent ones from Codex's campaigns, with the cheap lanes proving the lemmas beneath them; the cheap models alone still pose mainly textbook questions, and the questions AFTD posed itself have settled 48 entries, none of them with a result rated top. The medium tier comes steadily; the top tier came once in the 70 reading days to 12 December and four times in the three days after Codex's change of model, which is too short a stretch to call a rate. The campaigns depend on one provider's quota, which ran out six times. Coverage is uneven: of the 1{,}389 papers read in full, 44 come from the three physics categories screened since 30 October, and the rest from theoretical computer science, combinatorics, and game theory and economics. 
The whole library no longer loads in one Lean process on our machine: past about 12{,}800 modules the operating system's limit on memory maps is reached, so since 3 November each module is built and checked on its own and the root module is not built here (Appendix~\ref{sec:lessons}). And the system was developed while it ran: its rules were changed by people, many times, in response to its failures.

\paragraph{The Open Verdict.} What the open verdict now invites is the part that we have not automated: researchers judging the questions and the results. Because every statement, proof and label is public and rebuildable, that judgement does not have to begin with trust.

\section*{Human Involvement and Competing Interests}

One of us (X.~Wang) maintained the system with an interactive coding agent, Claude Code, as operator. The maintainer chose the areas, the arXiv categories the scout reads and the libraries imported; chose the targets of operator mode (Appendix~\ref{sec:modes}) and the goals of the campaigns before 18 November, after which the agent picked them; decided the rules described here and in Appendix~\ref{sec:lessons}, the tier rule among them, usually after diagnosing a failure in the logs with the operator agent; chose the frontier agents' models, among them the change of Codex's model on 12 December, and that AFTD does not train its own; dropped at least one short paper as not research-level; on 8 December, judging that the medium tier now comes steadily, asked for the campaigns to aim only at the top tier; and audited the top results with the operator agent, rating three of them down to medium. Thirty-four questions were answered in operator mode between 1 and 6 October, before the daily cycle; five of the medium results date from it. No person wrote or edited a Lean proof in the library. Four of the results in the library, one of them an erratum (Table~\ref{tab:results}), answer questions from papers co-authored by B.~Li or S.~Xing, who are authors of this report \citep{li2024fair,li2025subsidy,sun2026connected,sun2026orientations}. The authors declare no other competing interests.

\section*{Availability}

The verified knowledge base, with every statement, proof, provenance label and dependency, is public at \url{https://github.com/rainwangphy/aftd-platform}. The site, with the open-problem list, the summary reports and the short papers, is at \url{https://rainwangphy.github.io/aftd-platform/}. The library builds with Lean \texttt{v4.33.1} and Mathlib \texttt{v4.33.1} (commit \texttt{0df444a3}), pinned in the public repository's manifest. The agent's code, the scripts that draw the figures and compute the reported numbers, and the memory of attempts, including the failed ones, will be released at \url{https://github.com/rainwangphy/aftd}.

\bibliography{paper}
\bibliographystyle{plainnat}

\clearpage
\appendix

\section{Design Principles of the Agent}\label{sec:principles}

\paragraph{Only Lean Says ``Proved''.} Every route into the \texttt{proved} state goes through one function of the knowledge base. That function elaborates the declaration, checks its axioms and builds its module offline, and it writes the status only after all three pass. Agents can propose, argue and request decompositions, but they cannot write a status. The rule bars \texttt{sorry} (it appears as \texttt{sorryAx}), \texttt{native\_decide} (it appears as \texttt{Lean.ofReduceBool}) and any axiom an agent declares.

\paragraph{Judgement from Models, Control from Code.} Language models are good at proposing statements, writing tactic proofs and seeing how a hard lemma might split. They are poor at budgeting, at noticing that they are going in circles, and at grading their own ideas. AFTD gives each agent a narrow job and a terminal tool, such as \texttt{submit\_proof} or \texttt{request\_decomposition}. Every decision about scheduling, retries, budgets and termination stays in ordinary code that reads the DAG and the memory.

\paragraph{A Process, Not a Run.} Research does not fit in a run. A question worth asking takes days, a proof can need a lemma that is proved next week, and the agents should be proving whenever there is something to prove. AFTD's agent is a lifelong process. It proves around the clock, it carries hard questions across days, and the only fixed point of a day is its release at 20:00 (\S\ref{sec:daily}).

\paragraph{Strength Decides the Work.} The agent has two tiers. A frontier coding agent does what needs judgement: stating a paper's problems faithfully, posing questions, pushing a hard question forward, proving what the cheaper models cannot. Cheap models do what needs persistence: reading, formalizing routine statements, proving lemmas, decomposing, explaining. The frontier tier is two agents, each with a session quota shared with interactive work, so they work only what the cheap tier hands up, in bounded sessions, and each in its own hours. The cheap tier runs all the time, and where a provider's price changes by the hour, it runs when the price is low.

\paragraph{Every Queue Has a Way Out.} Work waits in queues: list entries without a Lean statement, the frontier agent's inbox, the provers' ready queue, parked open problems. A queue that something fills and nothing empties raises no error; the work just stops. So every queue has a rule that empties it, or, for the inbox, a record in memory that keeps each item open until it is resolved; and what is given up on is not dropped but retried later (\S\ref{sec:retry}). Sizes, ages and growth are reported every day (\S\ref{sec:scheduling}).

\paragraph{Small Units of Work.} Each node of the DAG is one Lean declaration with its own module. The prover sees the target statement, the \emph{signatures} of its direct dependencies (not their proofs) and retrieved Mathlib lemmas. As a result the prompt hardly grows as the library goes from ten nodes to thousands.

\paragraph{Reuse Before Invention.} A private restatement of a concept that Mathlib or the library already has cuts every later theorem off from the existing lemmas about that concept, and everything built on it inherits the problem silently. New definitions are therefore allowed only with a literature source, or with evidence that the proposer searched both Mathlib and the library in the same call.

\paragraph{Memory Is First-Hand, and Code Enforces It.} The published library shows only what succeeded. The memory holds more: every attempt with its approach and the point where it stuck, the last candidate proof, every experiment with its code and output, and a verdict with evidence on every refused statement. A rule such as ``do not retry a disproved statement'' is not a sentence in a prompt; it is a check in the write path.

\paragraph{Say Whose Result It Is.} A formalization of a published theorem is valuable, but it is not a discovery, and a reader must be able to tell the two apart at a glance. Every result carries one of four labels (\S\ref{sec:provenance}), and every public text is checked against those labels.

\section{The Agent in Detail}\label{sec:agent}

This appendix describes the agent of Figure~\ref{fig:pipeline} in detail. The implementation is about 40{,}000 lines of Python with one third-party dependency (the Anthropic SDK); other model providers are reached over plain HTTP. The sandbox for computations (Appendix~\ref{sec:questions}) has an environment of its own, with SymPy, NumPy, SciPy, NetworkX, PySAT, Z3, OR-Tools, PARI, nauty and SageMath, under bubblewrap. A command-line tool, \texttt{aftd}, covers the system:
\begin{itemize}[leftmargin=*, topsep=2pt, partopsep=2pt, parsep=0pt, itemsep=2pt]
\item \emph{running it:} \texttt{daemon}, \texttt{daily}, \texttt{run};
\item \emph{inspecting it:} \texttt{status}, \texttt{nodes}, \texttt{show}, \texttt{events}, \texttt{memory}, \texttt{thread};
\item \emph{maintaining it:} \texttt{audit}, \texttt{rename}, \texttt{retire}, \texttt{verify}, \texttt{interpret}, \texttt{trace};
\item \emph{writing to it from outside:} \texttt{add}, \texttt{import}, \texttt{compute};
\item \emph{reading:} \texttt{papers}, \texttt{scout}, \texttt{problems};
\item \emph{exporting:} \texttt{export}, \texttt{graph}.
\end{itemize}

\subsection{Knowledge Base and DAG}

The store is a SQLite database. A node records a Lean name, a kind (\texttt{theorem}, \texttt{def}, \texttt{structure}, \ldots), a topic, the Lean statement and proof, an English statement, a status (\texttt{stated}, \texttt{proving}, \texttt{proved}, \texttt{stuck}, \texttt{rejected}), a depth, an attempt count and free-form metadata, such as provenance, source, round-trip verdicts, proof plans, the prover it is assigned to, its research thread and the statement's fingerprint. Edges are dependencies. A single class, \texttt{KnowledgeBase}, is the only writer and keeps these invariants:
\begin{itemize}[leftmargin=*, topsep=2pt, partopsep=2pt, parsep=0pt, itemsep=2pt]
\item names are unique, including the names of rejected nodes;
\item adding an edge that would close a cycle is refused, so the graph stays a DAG;
\item a node becomes \texttt{proved} only through \texttt{accept\_proof}, which runs the Lean gate;
\item a new statement whose fingerprint matches a known failure is refused unless its retry condition holds (\S\ref{sec:memory});
\item a new result without a valid provenance label is refused (\S\ref{sec:provenance});
\item dependency edges are what Lean reports the accepted declaration uses---the constants in its type and value and in what it generated---because a module's imports are generated from its edges. Theorems and instances the text names, and names in the commands in front of the declaration, are added, since a \texttt{simp} lemma closed by \texttt{rfl}, a coercion or an unused \texttt{variable} leaves no trace in the term. Auxiliary constants that Lean makes once per session and then reuses (\texttt{foo.\_simp\_1}, \texttt{foo.proof\_1}, \texttt{foo.match\_1}) are not uses of their owner and give no edge, unless the proof names them.
\end{itemize}
Every agent action, verdict and token count is logged as an event, which makes runs auditable. All the writers go through the same class: the cheap agents in both lanes, the command-line insertion path (\texttt{aftd add}), the Lean importer (\texttt{aftd import}) and the frontier coding agents. So the Lean gate, memory and provenance apply to every writer. The round trip was the exception: until 27 October the command line ran it only with \texttt{-{}-roundtrip}, which the frontier agents' instructions had not asked for, so their statements had it only through a later audit, which covers the research-level results (Appendix~\ref{sec:limits}). Since then it runs by default on every new literature, original or erratum statement; lemmas are checked through the statements they serve. Since the frontier agents may also change the code, only the Lean check is beyond their reach; a change to a gate is an ordinary commit in the history.

\subsection{The Lean Gate}

\paragraph{A Persistent REPL.} Starting \texttt{lake env lean} and importing Mathlib takes 57--90 seconds. A prover loop of 60 tool calls would then take an hour. AFTD instead keeps \texttt{leanprover-community/repl} processes alive and chains environments:
\begin{itemize}[leftmargin=*, topsep=2pt, partopsep=2pt, parsep=0pt, itemsep=2pt]
\item $\mathit{base}$ is the environment after \texttt{import Mathlib};
\item $\mathit{kb}$ is $\mathit{base}$ plus every proved node;
\item a candidate proof is elaborated on $\mathit{kb}$ and the resulting environment is discarded;
\item an accepted proof is committed, and $\mathit{kb}$ moves forward.
\end{itemize}
After the first import, a check takes 5--60\,ms. A fresh session does not replay the library. It imports, with Mathlib, the modules \texttt{lake} compiled from the knowledge base---the longest prefix of the replay log whose modules on disk are exactly what would be written now---and replays only what comes after. Replaying every node took most of an hour once the library passed two thousand declarations; importing the compiled modules takes three to seven minutes on our server, depending on its load. Each lane of the daemon pays this once a day, not once per phase. The prelude of every session also loads AFTD's own tactics, such as the numeric certificates of \S\ref{sec:questions}.

\paragraph{Axiom Check.} After elaboration the gate runs \texttt{\#print axioms} on every declared name and rejects anything outside \texttt{propext}, \texttt{Classical.choice} and \texttt{Quot.sound}.

\paragraph{Offline Build, Before the Status.} The REPL is a session, and a session can be more permissive than a clean build. We met a concrete case: a proof that restated a \texttt{match} from a definition and rewrote with it passed in the REPL, where both used the same matcher, but failed in a fresh build, which generates a new matcher. So \texttt{accept\_proof} also writes the node's module and runs \texttt{lake build} on it. The module is built first, and the node is marked proved only on a pass; a build that raises counts as a failure. (The first version marked the node first and retracted it on failure, and a crash in the cleanup once left an unchecked proof standing; \S\ref{sec:lessons}.) Builds from different processes take one file lock, and the root module that imports every proved module is written atomically. A build costs minutes, almost all of it a fresh \texttt{lean} loading Mathlib, and with every lane's gate behind the one lock a successful attempt spent about four of its nine minutes there. Since 24 October the modules waiting for the lock are built together: whoever takes it builds the whole queue in one \texttt{lake build}, which compiles them side by side (one module took 243\,s, three together 205\,s), and a failed batch is built again module by module, so that each verdict is the module's own. Definitions inserted from the command line and renamed nodes go through the same gate. The REPL applies exactly the options in \texttt{lakefile.toml} (heartbeats, recursion depth, \texttt{autoImplicit=false}); a test enforces this, so the two checks agree. The command \texttt{aftd verify} rebuilds the whole library from the modules on disk, independently of the REPL.

\subsection{The Agent Loop}

All the cheap agents share one loop, a manual tool-calling loop with hard budgets. An agent never finishes by writing prose that we then parse. It finishes by calling a \emph{terminal tool}, and the terminal tool does the real work: it elaborates the proof, or inserts the statements, or records the decision. A terminal tool can refuse. A refusal comes back to the agent as a tool result with the reason (a Lean error, a round-trip report, a rejected name, a memory verdict), and the agent keeps working within its budget. This is what turns ``the model claims it proved it'' into ``Lean accepted it''. When an agent runs out of turns without calling a terminal tool, the loop forces one final call to record what it tried, so no attempt ends without a debrief. The frontier agent is not inside this loop. It works through the command line, whose write paths are the same functions of the knowledge base, so it has no route around a gate either. Table~\ref{tab:agents} lists the agents, their terminal tools and their budgets.

\begin{table}[t]
\begin{center}
\small
\begin{tabularx}{\textwidth}{@{}l Y >{\raggedright\arraybackslash}p{3.0cm}@{}}
\toprule
\textbf{Agent} & \textbf{Terminal and agent-specific tools} & \textbf{Budget} \\
\midrule
Proposer & \texttt{pitch\_questions}, then \texttt{submit\_statements}; \texttt{experiment}, \texttt{compute}, \texttt{record\_counterexample}; \texttt{report\_unformalizable} when it is asked to state an open problem & 55 turns per call, 12 computations \\
Referee & \texttt{submit\_reviews} & one call per pitch \\
Prover & \texttt{submit\_proof}, \texttt{request\_decomposition}, \texttt{report\_problem}; \texttt{compute}; \texttt{record\_attempt} when the turns run out & 60 turns per attempt, 3 attempts a day, 4 computations \\
Manager & \texttt{add\_lemma}, \texttt{rename\_node}, \texttt{link\_dependency}, \texttt{set\_node\_status}, \texttt{submit\_decision} & 40 turns per call \\
Interpreter & \texttt{submit\_interpretation} & 8 turns, 2 feedback rounds \\
Scout & \texttt{submit\_screening}, \texttt{problems\_search}, \texttt{submit\_open\_problems} & 24 turns per paper \\
Recaller & \texttt{submit\_recall} & 20 turns per question \\
\midrule
Frontier agent & the command line: \texttt{aftd add}, \texttt{compute}, \texttt{thread}, \texttt{retire}, \texttt{memory}; a Lean scratch file; \texttt{inbox}; \texttt{candidates pitch} & a session of at most three hours (Claude Code) or ten (Codex) \\
\midrule
Shared & \multicolumn{2}{>{\raggedright\arraybackslash}p{10cm}}{\texttt{kb\_search}, \texttt{kb\_show}; \texttt{mathlib\_find\_decl}, \texttt{mathlib\_grep}, \texttt{mathlib\_ls}, \texttt{mathlib\_file}; \texttt{paper\_index}, \texttt{paper\_search}, \texttt{paper\_read}, \texttt{paper\_fetch}; \texttt{lean\_check}, \texttt{check\_statement}; \texttt{memory\_search}, \texttt{memory\_ask}} \\
\bottomrule
\end{tabularx}
\end{center}
\caption{Agents, their tools and their budgets. Mathlib search is plain regular-expression search over the Mathlib sources (a full scan takes about 0.3\,s). The paper tools read a local corpus and fetch arXiv papers on demand. The memory tools are described in \S\ref{sec:memory}; \texttt{memory\_ask} calls the Recaller and is limited to three uses per run. \texttt{experiment} evaluates in Lean and \texttt{compute} runs Python or SageMath in a sandbox (\S\ref{sec:questions}).}\label{tab:agents}
\end{table}

\subsection{Two Tiers}\label{sec:roles}

Table~\ref{tab:work} shows who does which part of the work. The split follows one question: does this part need an idea, or only patience?

\begin{table}[t]
\begin{center}
\small
\begin{tabularx}{\textwidth}{@{}>{\raggedright\arraybackslash}p{6.4cm} >{\raggedright\arraybackslash}p{3.2cm} Y@{}}
\toprule
\textbf{Work} & \textbf{Who} & \textbf{When} \\
\midrule
Read the day's papers into the open-problem list and the paper results & Scout & 10:30 and 13:30 \\
State the list entries and paper results; hand up what it cannot & Proposer, formalize lane & all day \\
Raise questions; the Referee decides & Codex (proposing lane) and Referee & a few sessions a day \\
Review statements; decompose failed nodes & Manager & as they come \\
Prove the ready queue, most valuable first; hand up what still fails & Prover, gemini and off-peak lanes & always (off-peak lane: off-peak hours) \\
Put the day's thread sessions in the inbox & scheduler lane & start of each day \\
Draft blog posts, urgent in the inbox & Interpreter's model & every hour \\
Work the inbox, most valuable first: review posts, state and prove what was handed up, work threads & frontier agents & in sessions: Claude Code 11:30--19:30, Codex at any hour; urgent items at any hour \\
Work an open problem's main statement for hours (the deep queue) & Codex & before its other items \\
Explain proofs; summarize the week & Interpreter's model & after the release \\
Publish, in a process of its own & scheduler lane & 20:00 \\
\bottomrule
\end{tabularx}
\end{center}
\caption{The work of a day and who does it. The frontier agent does only what is in its inbox, and need not empty it.}\label{tab:work}
\end{table}

\paragraph{The Frontier Agents.} Two frontier coding agents do the work that needs judgement: Claude, run headless from Claude Code, and GPT, run from Codex (since 23 October). They share one inbox (\S\ref{sec:stating}), and each item is one of a few kinds. A frontier agent states an entry the agents could not, with the definitions it rests on, and decides who should prove each theorem: a routine one goes to the agents, one that needs an idea it keeps, as an item of its own inbox. It proves what the agents handed up, with the memory of every attempt. It reviews blog posts and works the research threads (\S\ref{sec:threads}); until 26 October it also posed the day's research questions and reviewed those the Referee approved, which the proposing lane now does (\S\ref{sec:questions}). A statement it finds false gets a separate refutation, never an edit. It may also fix the code: when a step breaks, it finds the cause, runs the tests, commits the fix and runs the step again. There is no nested coding agent. Codex runs in its own sandbox with the network open; a command that would leave it is put to Codex's automatic reviewer, and a rule file refuses outright what no session may run, such as rewriting history, deleting recursively, killing processes or publishing. What each agent adds is recorded as its own, so the two can be told apart. Codex alone also works the deep queue (\S\ref{sec:deep}).

\paragraph{Proposer.} The Proposer works on a topic chosen by the scheduler. Its prompt carries the topic's description, its canonical references, a hint about where Mathlib already covers the area, the open problems from the scout's list for that topic, the results recent papers prove in it, the current state of the topic in the library, and the topic's failures and recent experiments from memory. It submits statements, each with a declared provenance.
\begin{itemize}[leftmargin=*, topsep=2pt, partopsep=2pt, parsep=0pt, itemsep=2pt]
\item A \emph{literature} statement transcribes a known result or definition and must cite a real source, such as a textbook theorem number or a paper in the corpus.
\item A \emph{lemma} statement is a step toward a named target.
\item An \emph{original} statement is the agent's own: a generalization, a converse, a special case worth naming, a bridge between topics, and occasionally a new concept. An original theorem must name a baseline, an axis and a delta, and it is pitched and refereed before any Lean is written (\S\ref{sec:questions}). A new concept must also carry a record of the prior art it searched.
\end{itemize}
Each statement must type-check (\texttt{check\_statement}) and pass the round trip before it is queued. A new definition must come with sanity lemmas showing that some object satisfies it and some object does not. In the lifelong agent the Proposer's main job is to state, in the formalize lane, the list entries and paper results the frontier agent leaves (\S\ref{sec:stating}), two tries per entry. With the proposing lane off, it pitches questions when that queue is dry, and those the Referee approves wait for the frontier agent's review (\S\ref{sec:asking}); in the week of 9 October, when its approved questions went straight into the list, the Referee approved none of its 69 pitches on its score (\S\ref{sec:questions}).

\paragraph{Referee.} It scores pitched questions side by side, blind to the Proposer's own ratings (\S\ref{sec:questions}). It runs on \texttt{gemini-3.8-flash}, like the Proposer, and also scores the frontier agent's questions in the proposing lane.

\paragraph{Prover.} The Prover proves one node per attempt. Its context is bounded by construction. It contains the target statement, the signatures and English statements of the node's direct dependencies, the names of other proved results in the topic, the proof plan recorded when the node was created, and every earlier attempt on the node from memory, including the routes already ruled out and, before a retry, the Recaller's answer about them (\S\ref{sec:memory}). It never contains the proofs of dependencies, and it says where the statement comes from: a \emph{literature} statement is a published theorem, to be proved and not doubted. The Prover iterates with \texttt{lean\_check} and ends with \texttt{submit\_proof}, which runs the full gate. When a node is too hard, it does not hide the failure or prove something weaker. It calls \texttt{request\_decomposition} with the lemmas it needs, each already type-checked as a statement, and a plan for assembling them. When it believes a statement false, it calls \texttt{report\_problem} with a refutation, which is queued as a Lean statement of its own. It may compute, at most four times per attempt, when the answer changes what it does next. Every terminal action carries a debrief: the approach, where it stuck, and what is ruled out.

\paragraph{Manager.} The Manager owns the DAG and acts in three roles.
\begin{itemize}[leftmargin=*, topsep=2pt, partopsep=2pt, parsep=0pt, itemsep=2pt]
\item \emph{Triage.} It reviews new statements from the agents (not the frontier agent's: a weaker reader second-guessing a stronger formalization did harm). It rejects duplicates and trivial, vacuous or unfaithful statements, each with a verdict that goes into memory, and it judges each provenance on its own terms: a literature statement against its source, a lemma against its target, and an original statement against its rationale. Definitions get the closest review, since a wrong definition voids everything built on it.
\item \emph{Decomposition.} It reviews a Prover's decomposition request, sees the node's earlier splits and their fate, adds the lemmas with \texttt{add\_lemma}, links them, and returns the parent to the queue to wait for its children.
\item \emph{Direction.} In autonomous mode it writes guidance for the next round, such as which topic to focus on and which results would unlock others.
\end{itemize}

\paragraph{Scout, Interpreter and Recaller.} These three only read. The scout reads the day's papers into the open-problem list, the Interpreter explains proofs (\S\ref{sec:reading}), and the Recaller answers questions about memory by writing code against it (\S\ref{sec:memory}).

\subsection{A Day of the Lifelong Agent}\label{sec:daily}\label{sec:lifelong}

Until 17 October a day was a run. \texttt{aftd daily} started at 11:30, each phase ran as its own process with its own budget, and the day ended when the last phase did. Unattended, this showed three costs.
\begin{itemize}[leftmargin=*, topsep=2pt, partopsep=2pt, parsep=0pt, itemsep=2pt]
\item \emph{The agents idled.} The cheap agents proved only during their step, two to four hours a day.
\item \emph{Work fell between steps.} After the frontier agent took over stating, the agents' step that formalizes earlier days' list entries ran in no step for 13 days. By 17 October 202 of the 278 open entries had no Lean statement, and the frontier agent's own queue held 55 unproved statements, the oldest 12 days old, while the agents' queue was empty. No step failed, so nothing reported it.
\item \emph{The day hung on one quota.} On 17 October the frontier agent's session quota ran out in mid-afternoon, and nothing else would have published the day.
\end{itemize}
Since then the day has the shape of Figure~\ref{fig:day}.
\begin{enumerate}[leftmargin=*, topsep=2pt, partopsep=2pt, parsep=0pt, itemsep=2pt]
\item \emph{Always.} The daemon (\texttt{aftd daemon}) keeps the cheap agents working in three lanes (the gemini lane, called the main lane until 21 October, the formalize lane and the off-peak lane); a fourth, the scheduler lane, keeps the clock, and a fifth, the proposing lane, starts the sessions that raise new questions (Appendix~\ref{sec:questions}). The two proving lanes take the next ready statement as soon as the last is done, and sleep only when there is nothing to prove; the formalize lane states every entry first (\S\ref{sec:stating}). All three hand up what is too hard for them. At the start of each day the scheduler lane puts the day's thread sessions in the frontier agent's inbox (and, with the proposing lane off, the day's posing), and sends a few items given up on two weeks before back to the agents (\S\ref{sec:retry}).
\item \emph{10:30.} The scheduler lane starts the scout's reading as a process of its own: the day's papers become open problems and paper results in the stating queue. A second reading at 12:30, for arXiv's listing rebuilt at 12:00 Beijing time, was dropped on 24 October: through OAI-PMH the first has the day's papers, and the second had read no new one on the two days before. It was restored on 30 October, at 13:30, since the newest papers reach the listing only after 10:30.
\item \emph{Every hour, at half past.} The scheduler lane starts the drafting of a blog post for each new research-level result, an urgent item of the inbox, and starts a frontier-agent session when one is due (\S\ref{sec:stating}); an approved post goes on the site with the day's release (\S\ref{sec:publish}).
\item \emph{Sessions.} Claude Code works the inbox from 11:30 to 19:30 and Codex at any hour, each in sessions on its own quota, most valuable item first; Codex takes the deep queue first. A session that ends with work still waiting starts the next at once. Whatever it adds is in the provers' queue at once; nothing waits for a later step.
\item \emph{20:00.} The scheduler lane starts the release as a process of its own. It first records the next day's start, then publishes the day: a news entry, a commit of exactly the day's files (after catching up with the remote), and an update of the public site; a private list records what the frontier agent returned that day. On a Sunday the week's report follows, and on a month's last day the month's (\S\ref{sec:platform}); the explanations come last, in a separate update, so they do not hold back the results. The release waits for no lane. Until 20 October the main lane published only after its own statement in hand and the other lanes' were done, and one model call stuck in the formalize lane held the release for 45 minutes; on 21 October, with the other lanes no longer awaited, the main lane's own attempt and the split after it still held it past 20:10. So the clock is now a lane of its own, which runs no model and no Lean: nothing a prover does can hold it up.
\item \emph{After 20:00.} Each lane finishes the step in hand and starts again as a fresh process, with the code the frontier agent pulled or fixed that day, a fresh Lean, and the cores that are least busy at that moment. Work done after 20:00 counts for the next day, including a proof finished while the release runs.
\end{enumerate}
While the daemon runs, the daily cycle's own steps for proving and publishing say so and do nothing, so the frontier agent's script needs no change when the daemon is down. Without the daemon, \texttt{aftd daily} still runs the whole day as a sequence of steps. A day's start is recorded as an event, so the release counts the day's work and nobody else's; a statement posed on an earlier day counts on the day it is proved.

\paragraph{History.} The daily cycle ran from 4 October as a sequence of steps.
\begin{itemize}[leftmargin=*, topsep=2pt, partopsep=2pt, parsep=0pt, itemsep=2pt]
\item \emph{4 October.} The first run spent most of its budget round-tripping statements whose base definition had just been refused, which produced the batch-order rule of \S\ref{sec:faith}.
\item \emph{6 October.} The agents read 10 papers, listed 16 open problems, stated 7 of them and posed 4 more. 52 theorems were proved and 7 of the day's statements left open; the agents' part cost \$4.01.
\item \emph{7 and 8 October.} The runs read 15 papers, listed 26 open problems and stated 10 of them, and 49 theorems were proved, for \$2.22 and \$2.77. Among them were K\"onig's theorem, Valiant's observation that the permanent equals the determinant in characteristic two, the Schwartz--Zippel lemma, and a two-list-colouring theorem for pairs of strongly base-orderable matroids from a paper of that week.
\item \emph{9 October,} the last run with the earlier agents. It read 30 papers, listed 58 open problems and stated 4 of them; 38 theorems were proved and 8 left open, for \$6.08.
\end{itemize}
Over the first six days, 208 declarations stated by daily runs were proved, among them a formalization of a 23-product bilinear algorithm for $3\times3$ matrices over any commutative ring, and a lower bound of $2n+1$ on the T-count of the line cubic form, then met for $n=5$ and $6$ and, since 25 October, for every $n\ge5$ (Table~\ref{tab:blog}). On 17 October, the first day with a research thread, 36 statements were proved. Since 7 October the cycle has run on a Linux server, from \texttt{cron}, in a checkout of the main branch used for nothing else. The daemon started on 17 October at 23:09, after a 35-minute trial with an early release time. In the trial the two lanes claimed different statements, and the main lane decomposed its statement into three lemmas, stopped at the end of its window, recorded the day and restarted into the next one.

\paragraph{A Refutation by the Agents.} On 7--8 October the agents refuted a statement of their own without help.
\begin{enumerate}[leftmargin=*, topsep=2pt, partopsep=2pt, parsep=0pt, itemsep=2pt]
\item The Proposer pitched the PJR+ guarantee for the Droop Monroe rule without the divisibility condition $(k+1)\mid n$ that our earlier proof needed. The Referee kept it, noting that the exchange argument might break exactly there.
\item The Prover did not prove it. In 14 turns it built a counterexample with four voters and $k=2$, checked it in Lean and reported the statement false.
\item The Manager checked the counterexample again and retired the statement.
\item In the next day's take-back the frontier agent stated the refutation as a theorem (\texttt{droop\_monroe\_violates\_droop\_pjr\_plus\_of\_not\_dvd}).
\end{enumerate}
We first reported this as the agents' answer to a case the source leaves open. It is not one. The source's Proposition~4 already shows that without the divisibility condition Droop Monroe can violate Droop-PJR, and so Droop-PJR+. The case it leaves open is PJR+ with the condition, which our earlier proof answered. The refutation is correct and is kept, labelled as literature: it follows from that proposition, although the agents' four-voter instance is different and smaller, and violates only PJR+.

\subsection{Scheduling: Queues With a Way Out}\label{sec:scheduling}

\paragraph{Within a Lane.} A prover takes today's statements first, then the ready node with the highest priority (\S\ref{sec:priority}). Until 20 October the order was fixed: ordinary statements before open problems, then the fewest failed attempts and the most interesting. A node is tried at most three times a day. On 20 October 60 of the 68 ready statements were lemmas the Manager had split hard statements into, spread over 54 goals. The priority of \S\ref{sec:priority} is the score
\[
\mathrm{score}(s) \;=\; \frac{1}{1+a(s)}\;\max_{g\,\in\,\mathrm{goals}(s)} \frac{v(g)}{r(g)},
\]
where the \emph{goals} of $s$ are the unproved statements above it in the dependency graph that nothing unproved needs (itself, if none), $r(g)$ counts the unproved statements $g$ still needs, including itself, and $a(s)$ counts the failed attempts on $s$. The value $v(g)$ is $3$ for an open problem's statement or negation, $2$ for a partial result with an advance, $1.5$ for other partial results and for paper results, and $1$ otherwise, times the entry's interest over three. A goal one lemma from done is finished before a goal ten lemmas away is started, and a lemma that keeps failing sinks. Ranking 69 ready statements takes 30\,ms. The weights are a first cut, kept in one module so they can be tuned; whether the rule finishes more goals per dollar has not been measured.
\begin{itemize}[leftmargin=*, topsep=2pt, partopsep=2pt, parsep=0pt, itemsep=2pt]
\item \emph{Claims.} Claiming a node is one conditional database update. It succeeds for exactly one process and records that process's id. A process that starts takes back only claims whose process is dead, so two lanes do not prove the same node and one starting does not take over the other's.
\item \emph{Retirement.} A node that fails three attempts goes to the Manager for decomposition, up to depth 4 and two decompositions per node. After that it is handed up to the frontier agent once (\S\ref{sec:stating}) and, returned, retired rather than split forever, and the retirement is recorded in memory as \emph{out of reach}, a verdict that can be revisited.
\item \emph{Open problems.} A node that encodes an open problem is the exception. It gets six decompositions, and when its budget runs out it is parked, never retired, and goes back to the provers with a fresh budget every two weeks (Appendix~\ref{sec:inbox}). Only a statement that is wrong as stated (vacuous, disproved, ill-formed, trivial or a duplicate) is retired, with its verdict, so that it does not stand in for the problem.
\end{itemize}

\paragraph{The Queues.} Work waits in four queues:
\begin{itemize}[leftmargin=*, topsep=2pt, partopsep=2pt, parsep=0pt, itemsep=2pt]
\item the stating queue, with three ways in: adopted new questions, papers' open problems and papers' results, each without a Lean statement;
\item the frontier agent's inbox;
\item the provers' ready queue;
\item parked open problems.
\end{itemize}
Each has a way in---a paper read, a task handed up, a proof failed---and a rule that empties it or, for the inbox, keeps each item open in memory.
\begin{itemize}[leftmargin=*, topsep=2pt, partopsep=2pt, parsep=0pt, itemsep=2pt]
\item \emph{Formalizing.} The formalize lane states every entry first (\S\ref{sec:stating}). Since 26 October it takes the adopted new questions first, oldest first and whatever their tractability, since they were chosen to be asked; then a paper's open problem and two paper results in turn, each kind ranked by tractability times interest. Taken in one ranking, paper results, which score higher and arrive every weekday, had filled every place, and the lane stated no open problem from 20 to 23 October. A paper result that waits over 14 days leaves the queue; it stays listed and can be put back by hand. On 26 October 281 paper results and 137 open problems were waiting for a statement. It gets two tries per entry; what it cannot state goes to the inbox, and an entry the frontier agent returns, or the agents declare unformalizable, is tried again two weeks later (Appendix~\ref{sec:inbox}).
\item \emph{The inbox.} Nothing is handed back by the clock. An item waits until the frontier agent does it or returns it with why; one settled some other way is withdrawn; and memory keeps every item open until it is resolved, so a long inbox loses nothing. Until 21 October a statement the frontier agent kept went back to the agents after seven days, under a daily keep quota; the first hand-back moved 16 statements, and the inbox took the other 48.
\end{itemize}
Each day the gaps file has a health section. For every queue it gives the size, the oldest item and the change since the day before (the stating queue counted by its three ways in), how many questions were pitched and adopted in the last day, and for every phase when it last did anything. A queue grown three days running, or a phase idle for three days---the frontier agent closing no inbox item, say---raises an alert, also in the log; the provers' ready queue is exempt, since not every statement in it is meant to be proved. The first report flagged the formalizing step (idle for 13 days) and the recall before a retry (never run).

\paragraph{Topics.} New work starts from the curriculum, which has two levels, domain and topic. There are seven domains: theoretical computer science, optimization, probability and statistics, logic and foundations, game theory and economics, physics, and number theory. Together they have 56 topics. Each topic has a target number of results, a description, canonical references and a \emph{Mathlib hint} saying where Mathlib already covers the area. The hint decides whether the agents stand on Mathlib or build an inferior parallel theory, so it is part of the data, not decoration. In autonomous mode (\S\ref{sec:modes}) the orchestrator picks the topic that maximizes
\[ \frac{\mathit{deficit}}{1+\mathit{open}}\cdot\frac{1}{\mathit{penalty}}, \]
where \emph{deficit} is the gap to the target, \emph{open} counts unproved nodes and \emph{penalty} down-weights recently used topics. The Proposer runs when fewer than 12 provable open nodes remain, and the Manager triages every sixth iteration. A batch meant for new questions goes instead to the topic with the most research material---open problems a prover could attack and results of papers read in the last 30 days---divided down by the batches the topic was given in the past week (\S\ref{sec:questions}).

\paragraph{Budgets.} Each lane has a cap per day: \$50 for the gemini lane, \$45 for the formalize lane (\$30 until 3 November) and \$10 for the off-peak lane; the proposing lane runs no model of its own and is bounded by sessions (three a day, 90 minutes each, eight hours apart, so that they spread over the day). Spending is kept on disk, so a restart does not reset it. A lane that reaches its cap idles until the release. Claude Code's sessions last at most three hours, in one slot, and Codex's ten, in two.

\subsection{The Inbox and the Retry}\label{sec:inbox}

\paragraph{Items.} The inbox is one table in the knowledge base. An item has a kind, the thing it is about, why it came up, what the agents tried, and who handed it up. There are seven kinds: a blog post to review, an entry to state, a statement to prove, a question the Referee approved, a session on a research thread, the day's posing, and a deep item, an open problem's parked main statement, which only Codex takes. The cheap tier hands up an entry it declares unformalizable or fails to state twice, a statement still unproved after the Manager's splits, and a task its agent declares too hard through a \texttt{request\_escalation} tool; the Referee's approvals, the blog drafts and the day's research are handed up by code. Since 26 October, with the proposing lane on, the Referee's pass adopts a question and the day's posing is the proposing lane's, so neither of these two kinds is handed up. An item already waiting for the same thing is not added twice.

\paragraph{Order and Sessions.} A review of a post is urgent and comes first, since a result counts as research-level only once its post is approved. Every other item is ordered by what it is worth on the provers' scale (\S\ref{sec:priority}): a statement by its goal's value, an entry by its value times its interest and tractability, a thread by its goal's, an approved question by the Referee's score, and the day's posing at a fixed value of 1.5, so that a promising entry is done before the day's questions and a side lemma after them. Each hour the scheduler lane starts a session when one is due: in the frontier agent's hours (11:30 to 19:30) once three items are waiting, at any hour for an urgent one, and a second session alongside only for a backlog of ten items per running session. A session lasts at most three hours and stops after a usage limit for an hour. It takes items one at a time; an item taken and not closed in six hours is open again. Codex's sessions start at any hour and last up to ten hours (five until 11 November), and the slot of an agent at its limit is left to the other.

\paragraph{The Deep Queue.} Three deep items wait at a time (two until 11 November), ranked by the statement's value times its problem's tractability over three. Codex takes one before any item but an urgent one and gives it up to six hours. A session closes it as done only when Lean settled the statement; otherwise it returns it with the route, the lemmas it added and where it stops, the statement stays parked, and the queue offers it again three days later, five sessions at most. An item withdrawn before any session took it does not count. The first deep session, on 24 October, read the source's reduction of an MMS threshold to a hypergraph parameter and added two helper statements before its session ended.

\paragraph{Closing.} An item is closed as \emph{done} or \emph{returned}, always with a note. A review cannot be returned; it ends in a decision. A returned statement goes back to the agents' prove queue with the note; a returned entry is marked unformalizable with it. An item whose subject was settled some other way---a statement proved meanwhile, an entry stated, a question decided---is withdrawn when it comes up, as \emph{settled elsewhere}. Every closing is recorded in memory: done as resolved, returned as still open.

\paragraph{The Daily List.} At each release the agent writes the day's list of what is still unsolved: every item returned that day, with why it was handed up, what the agents tried and the frontier agent's note; what went back to the agents for a retry; and how many hand-ups memory still holds open.

\paragraph{The Retry.} Once a day the scheduler lane sends back to the agents what they gave up on at least 14 days before: an open problem's statement parked when its budget ran out, and an entry or paper result declared unformalizable or tried twice without a statement surviving, if its tractability is within what the formalize lane takes. At most three go back a day, most valuable first, on the inbox's scale. A statement comes back with its splitting budget renewed, an entry with its tries reset; both carry the count of retries and the time of the last, and the next retry waits 14 days from it. Their memory records, including the frontier agent's notes, are in the prompt of whoever tries next. A retry that fails is parked or set aside again, and is handed up only if it never was: an item the frontier agent returned does not come back to it. Both numbers are a first guess, to be set from the retries' success rate and cost.

\subsection{Research Threads}\label{sec:threads}

A question too hard for one day used to be stated, kept and then never looked at again, because the next day brought its own papers. A \emph{research thread} (RT-$n$) is a goal node in the knowledge base together with a journal. Each day the two threads worked least recently become items of the frontier agent's inbox, and at most three threads are active.
\begin{itemize}[leftmargin=*, topsep=2pt, partopsep=2pt, parsep=0pt, itemsep=2pt]
\item \emph{The journal.} Every session ends with an entry recording what was tried, what was found and the next step. The next step must be concrete: a lemma, a case, an idea, never ``keep trying''.
\item \emph{Progress comes from the knowledge base, not the journal.} A session counts as progress only if it proved a statement on the thread's \emph{ladder}. The ladder is the goal, the nodes added for the thread, and the unproved or newly stated dependencies beneath the goal.
\item \emph{Pausing and closing.} A thread with no progress in three sessions pauses itself, and its slot goes to another question. A thread closes itself when its goal is proved or refuted. The frontier agent may also close a thread, but only with a reason.
\item \emph{Who proves the steps.} Lemmas a prover can finish go to the agents, who prove them before the thread's next session.
\end{itemize}

The first thread opened on 17 October, on an open problem from arXiv:2610.15635 about the equivalence covering number of cycle powers. For $k+1=2^m$ and even $n$ not divisible by $k+1$, the paper shows only that, for large $n$, $\mathrm{eq}(C_n^k)$ is one of $m+1$ and $m+2$. The first session went as follows.
\begin{enumerate}[leftmargin=*, topsep=2pt, partopsep=2pt, parsep=0pt, itemsep=2pt]
\item The frontier agent proved a structural lemma: a tight cover by three classes forces $4\mid n$. It then stated the remaining steps of the lower bound for $k=3$ and gave them to the agents, who proved two of them that afternoon.
\item In its take-back the frontier agent put the steps together: for $n\ge 10$ with $4\nmid n$, $C_n^3$ has no cover by three equivalence subgraphs.
\item It then checked a periodic construction by computation for every such $n$ up to 402, and proved in Lean an explicit cover by four equivalence subgraphs for every $n\equiv 2 \pmod 4$ with $n\ge 10$.
\end{enumerate}
Together these give $\mathrm{eq}(C_n^3)=4$ for every such $n$. This settles the case $k=3$ of the problem, the larger of the two values, from $n=10$; for these $n$ the paper shows only that $\mathrm{eq}(C_n^3)$ is $3$ or $4$, and only for $n\ge164$ (its Theorem~1.4). The journal's next step is $k=7$: whether the same counting rules out a cover by four classes when $8\nmid n$, and a search for a cover by five.

\subsection{Models, Providers and the Machine}\label{sec:models}

\paragraph{Models.} The agent loop does not depend on the provider; the choice is made in one factory function. Back-ends exist for:
\begin{itemize}[leftmargin=*, topsep=2pt, partopsep=2pt, parsep=0pt, itemsep=2pt]
\item Anthropic models (streaming, adaptive thinking, prompt caching);
\item Gemini, whose raw response parts, including \texttt{thoughtSignature}, are stored verbatim, so multi-turn tool use keeps its reasoning;
\item DeepSeek, over plain HTTP like Gemini.
\end{itemize}
Each agent role has its own model and reasoning effort in the configuration. The Prover gets the highest effort, since long agentic proof search benefits most from it. The cheap tier ran on \texttt{gemini-3.8-flash}, which took 442{,}559 of the 534{,}007 model calls logged to 15 December, and on \texttt{deepseek-flash}, which took nearly all the rest. The frontier agents are Claude, run from Claude Code in one slot (Claude Fable, falling back to Claude Opus at its weekly limit), and GPT, run from Codex in two slots at extra-high reasoning effort; both run on subscription quotas. Until Codex's quota ran out on 9 December, \texttt{gpt-6.1-terra} ran its inbox and deep sessions and, from 28 November, \texttt{gpt-6.2-astra} ran the campaign picks, the campaign sessions and the follow-ups (\S\ref{sec:campaigns}). Since 12 December every Codex session runs on \texttt{gpt-6.3-astra}.

\paragraph{Three Lanes, One Priced by the Hour.} The gemini lane and the formalize lane run \texttt{gemini-3.8-flash} all day. The off-peak lane runs \texttt{deepseek-flash}, and only in DeepSeek's off-peak hours, when its price is half: outside 01:00--04:00 and 06:00--10:00 UTC on weekdays.
\begin{itemize}[leftmargin=*, topsep=2pt, partopsep=2pt, parsep=0pt, itemsep=2pt]
\item The calendar of Chinese public holidays, which are also off-peak, is not known to the code, so a holiday counts as peak. This is the safe side for a lane that may run only off-peak.
\item It takes nothing new within 20 minutes of a peak.
\item Its spending is counted at the price it actually pays.
\item It only proves; the gemini lane also triages.
\end{itemize}
Another provider, or another lane, is one more entry in the same mechanism.

\paragraph{Keeping Processes Apart.} No process schedules the others. The lanes and the frontier agents share one database and one Lean tree, and the rules above keep them apart: atomic claims, a file lock around builds (the modules waiting for it built together), an atomic root module, a Lean slot per lane and per frontier session, and a mark on a list entry a lane is stating. Nothing is committed during the day; the release catches up with the remote, then pushes.

\paragraph{A Good Neighbour on a Shared Machine.} The server has 384 cores and other users. Everything runs at the lowest priority on the 16 least busy cores, measured from \texttt{/proc/stat} at each start. The REPLs and builds inherit this, and the frontier agent is pinned to the same cores. Each lane's REPL takes 3.5--6\,GB of memory. A \texttt{cron} entry restarts a dead lane within five minutes; \texttt{aftd daemon stop} keeps all lanes off until they are started again. Every six hours the knowledge base, which also holds the memory, the threads and the open-problem list, is copied to a separate disk with sqlite's online backup and an integrity check. The untracked state is mirrored next to it without propagating deletions, so a file deleted by mistake survives.

\section{The Faithfulness Gate}\label{sec:faith}

Lean can only certify that a proof matches a signature. A separate gate checks, before a statement enters the DAG, that the signature matches its English. Both directions are needed. Back-translation (Lean to English) catches Lean that says something other than its caption, but it cannot catch a caption so vague that every reading agrees with it. Forward formalization (English to Lean) catches that case, because a vague caption gives a different formalization.

\paragraph{Lean to English.} A model that does not see the English reads only the Lean statement and the bodies of the library definitions it uses, unfolded two levels deep. It writes down what the statement asserts. Unfolding matters: \texttt{IsRegular L} is just a name until its body is shown, and a version of \texttt{IsRegular} that happens to equal \texttt{True} is exactly what this check is for. A second call compares the reading with the proposer's English on quantifier order, implication direction, hypotheses, domain, strength of bounds and vacuity. The verdict is \emph{faithful}, \emph{imprecise} or \emph{mismatch}.

\paragraph{English to Lean.} A model that does not see the proposer's Lean writes its own signature from the English and the available definitions, and lists every point the English left open. Lean then tries to derive each signature from the other. Only if Lean cannot decide does a model compare the two, with the verdict \emph{equivalent}, \emph{weaker}, \emph{stronger} or \emph{different}.

\paragraph{The Lean Probe and Its Control.} The probe has two tiers (Table~\ref{tab:probe}).
\begin{itemize}[leftmargin=*, topsep=2pt, partopsep=2pt, parsep=0pt, itemsep=2pt]
\item \emph{Definitional tier.} It uses \texttt{exact h}, \texttt{intros; exact h} and \texttt{apply h}. These succeed only when the goal matches the hypothesis up to definitional equality, so they cannot ignore the hypothesis, and no control is needed. This tier covers the common case of one proposition written two ways.
\item \emph{Search tier.} It uses \texttt{solve\_by\_elim}, \texttt{tauto}, \texttt{simp\_all} and \texttt{aesop}. These can prove a goal outright, and then a ``derivation'' shows nothing. Each search is therefore paired with a control run without the hypothesis, and a result is discarded if the control also succeeds.
\end{itemize}
The control is not hypothetical. During development, \texttt{aesop} proved both $\exists m\in\mathbb N,\ n\le m$ and $\exists m\in\mathbb N,\ n<m$ outright, so a probe without the control judged them equivalent. Each probe elaboration is capped at 30 seconds. The same probe, exposed as \texttt{LeanEnv.implies}, now also serves the baseline check of \S\ref{sec:questions}.

\begin{table}[t]
\begin{center}
\small
\begin{tabular}{lll}
\toprule
\textbf{Two signatures} & \textbf{Probe} & \textbf{Final verdict} \\
\midrule
$(n:\mathbb N) : n+0=n$ \;vs.\; $(m:\mathbb N) : m+0=m$ & equivalent (defeq) & equivalent \\
$(n:\mathbb N) : n+0=n$ \;vs.\; $\forall n:\mathbb N,\ n+0=n$ & equivalent (defeq) & equivalent \\
$\exists m,\ n\le m$ \;vs.\; $\exists m,\ n<m$ & unknown (control fires) & weaker (model) \\
$\forall w\,\exists p,\ \ldots$ \;vs.\; $\exists p\,\forall w,\ \ldots$ & unknown & model decides \\
\bottomrule
\end{tabular}
\end{center}
\caption{Behaviour of the Lean equivalence probe. When the probe proves equivalence, the comparison model is not called.}\label{tab:probe}
\end{table}

\paragraph{Outcomes.} A statement is inserted only if both directions pass. An \emph{imprecise} English reading is accepted, but the stored English is replaced by the verified reading; the original is kept in metadata. A \emph{mismatch}, a vacuous statement, or a \emph{weaker}, \emph{stronger} or \emph{different} forward verdict sends the statement back to the proposer with the blind texts attached, for at most three rounds. Often it is the English that has to change: a caption that admits two formalizations cannot be verified against either. An \emph{unknown} or an error does not count as failure; the statement is inserted with a flag for triage, since absence of evidence is not evidence of a mismatch. A batch is checked in dependency order, and a statement built on one refused in the same batch is refused without a round trip. The command \texttt{aftd audit} re-runs the round trip on nodes already in the library.

\paragraph{Mechanical Checks Before Any Model Call.} Two common errors are rejected for free, before any model is called.
\begin{itemize}[leftmargin=*, topsep=2pt, partopsep=2pt, parsep=0pt, itemsep=2pt]
\item \emph{Names must not lie.} Researchers browse the library by name, so a name is a claim about content. A theorem named \texttt{p\_subset\_np\_inter\_conp} whose binders are \texttt{(P NP : Language $\alpha$ $\to$ Prop)} holds for any two predicates: \texttt{NP} has been quantified away. A word in a name that is a bound variable of the statement is rejected mechanically. The round trip cannot see this error, because the Lean and the English agree with each other and only the name disagrees with both. A name that borrows a named theorem it is not (\texttt{konig\_\ldots} for a statement that is not K\"onig's) is left to the Manager.
\item \emph{Search before you define.} An \emph{original} definition is rejected unless the same call ran a Mathlib search and a library search. A \emph{literature} definition must cite a real source.
\end{itemize}

\section{Research-Grade Questions}\label{sec:questions}

The faithfulness gate makes sure a statement says what it claims. It says nothing about whether the claim is worth making. In the first version, the Proposer's standard for an interesting statement was ``a theorem someone would teach, cite, or need''; a textbook theorem meets it. It was asked for four statements per call that were provable in the near term, and it graded its own interest and difficulty. The result was a library of sound but unambitious statements. Four changes, added on 7 October, address this.

\paragraph{A Question Names What It Varies.} Every original theorem must give a \emph{baseline} (a library node, a Mathlib name or a theorem in the literature), an \emph{axis} along which it departs from the baseline (a new modelling assumption, a new setting, a stronger result, a converse or characterization, a quantitative version, tightness, a bridge between topics, or a boundary case), and a \emph{delta} saying what changed. When the baseline is in Lean, \texttt{LeanEnv.implies} probes the relation. A ``new'' statement that the baseline implies is refused as a corollary; a statement labelled \emph{stronger} that the baseline implies is refused as not stronger; a statement that implies the baseline is marked as a verified strengthening; anything undecided passes with a flag for triage.

\paragraph{Pitch, Then Referee, Then Formalize.} The Proposer first pitches a few original questions (four by default) in words, with \texttt{pitch\_questions}: the question, its baseline, axis and delta, a rationale, the pattern it follows, the computations it rests on (or why it has none), and optionally a proof idea. After free checks (the fields are present, the baseline exists, the name is free, the cited computations were run in this call, a question close to a past failure says how it differs), a separate Referee scores all candidates side by side on significance, novelty, depth and tractability, from 1 to 5. The Referee does not see the Proposer's self-ratings; it does see the topic's existing results, the memory's failures, earlier reviews, and the code and output of every computation a pitch cites. A Referee that cannot run approves nothing: when every review of a batch fails, the Proposer is told to pitch again (until 14 October such a batch was approved unscored; \S\ref{sec:lessons}). Scores are combined by a weighted geometric mean (weights $0.35, 0.25, 0.2, 0.2$), so one weak dimension pulls a candidate down, and a 1 on any dimension is a veto. A mislabelled axis and a second question on the same baseline each cost a factor of $0.85$. If the Referee recognizes the question as a known theorem, it is never approved as original; the Proposer is told to submit it as \emph{literature}, with its source. Only the best two candidates scoring at least $2.8$ are approved, and only approved questions may be formalized: \texttt{submit\_statements} refuses an unapproved original theorem, and one whose wording drifts too far from the approved question. Every outcome---not approved, kept, refused once formalized, approved but unfinished---goes into memory, where the next Proposer call and the next Referee see it.

\paragraph{A Triviality Probe.} Before an original or literature theorem enters the DAG, the gate tries to close it with a fixed automation combinator and with \texttt{exact?}, under a small heartbeat limit. If \texttt{exact?} finds an existing lemma that is the statement, the verdict is \emph{duplicate of} that lemma; if automation closes it otherwise, \emph{trivial}. An original theorem with either verdict is refused, and a literature theorem is inserted already proved. A proof is only believed when \texttt{\#print axioms} vouches for it. Imported Lean (\S\ref{sec:provenance}) is not probed, and memory does not refuse it: it comes with its own proof, compiled here. Before this rule, three of 24 EconCSLib declarations in a trial import were refused because \texttt{exact?} closed them with a Mathlib lemma.

\paragraph{Compute Before Conjecture.} The questions in the library that turned out well started from a computation: an exact value for small $n$ that showed a published bound was not tight, or a small instance that refuted a conjecture. Two tools serve this. \texttt{experiment} evaluates small cases in Lean, on computable versions of the library's own definitions, and records the code and output in memory. When a small case refutes a conjecture, \texttt{record\_counterexample} builds the negation from the statement's signature, proves it in Lean, and records the original as \emph{disproved}. Lean's \texttt{\#eval} is too slow for real searches, however, so since 15 October \texttt{compute} runs a Python script in a separate environment with SymPy, NumPy and SciPy, NetworkX, PySAT, Z3, OR-Tools CP-SAT, PARI (through cypari2) and nauty's \texttt{geng}, which lists every graph on $n$ vertices up to isomorphism. Each run is recorded like an experiment, with an id that a pitch cites as evidence. What Python finds is evidence, never a result: a counterexample or a value is written down in Lean and checked there before anything is claimed.

\paragraph{A Sandbox for Model-Written Code.} At first we kept to Lean on purpose: the Proposer reads arXiv text, and executing model-written Python would turn a prompt injection in a paper into code execution. The sandbox answers this by isolation. Each run is started under bubblewrap in fresh mount, network, process and IPC namespaces: no network, the system libraries and the compute environment read-only, a private working directory, and none of the user's files, keys, configuration or environment. Memory, tasks and CPU share are capped by a systemd user scope (a cgroup), or by \texttt{RLIMIT\_DATA} where no scope can be made; CPU time and file size by rlimits; the wall clock by a timeout (120 seconds by default); and the whole process tree dies with the run. We do not cap the address space: on our 384-core server a solver that starts a thread per core (HiGHS) reserves gigabytes it never touches, and it aborted under an 8\,GB cap. Without bubblewrap or a configured environment the tool does not exist, and no prompt mentions it.

\paragraph{Compute Only When the Answer Matters.} A tool the prompts never mention is a tool the agents do not reach for, so the Proposer's and the Prover's prompts say what each library is for (\texttt{geng} for every graph on $n$ vertices, SAT and CP-SAT for existence and extremal values, SymPy for exact formulas, PARI for number theory) and when to compute. The first wording asked for too much. On 15 October the Prover spent 18 of one attempt's 54 tool calls hunting for counterexamples to a proposition that its paper proves. The prompts now say to compute only when the answer changes what comes next---a new conjecture, a concrete doubt about a statement nobody has checked, a witness a proof needs---and never to doubt a published theorem, to search for a counterexample to a statement whose proof is in sight, or to rerun a search in small variations. A cap per call backs this: four runs for the Prover, twelve for the Proposer.

\paragraph{From Numbers to Lean.} Many computations end in an inequality between explicit real numbers, for example $2<\sqrt5$ or $\log 2<7/10$. Statements like these are tedious in Lean: each needs its own bounds on square roots, powers, $\exp$, $\log$ and $\pi$, assembled by hand. Since 16 October two tactics close them in one call. \texttt{num\_ineq} proves such an inequality from exact rational interval bounds, at a precision that can be raised (\texttt{num\_ineq 200}) when the gap is small. \texttt{num\_bounds} adds the bounds as hypotheses and leaves the goal to the rest of the proof. Both live in one module of the library. It is part of the REPL's prelude, and a knowledge-base module that uses the tactics imports it automatically. For computations Python alone does poorly, the sandbox also runs SageMath, as a second engine under the same isolation.

\paragraph{First Trials.} Five trial runs on the real knowledge base, about one dollar each with \texttt{gemini-3.8-flash}, show both the mechanism working and its limits. The Referee recorded 50 verdicts on pitched questions: 35 vetoed, 9 below the bar and 6 approved. In social choice, its highest score, $3.48$, went to Droop-PJR+ for the Droop Monroe rule without the divisibility hypothesis $(k+1)\mid n$, which the Proposer took for an open case in the table of arXiv:2508.00811, and Lean confirmed it is stronger than its baseline. It is false. The source's Proposition~4 shows that without the hypothesis Droop Monroe can violate even Droop-PJR, which Droop-PJR+ implies; the open case in the table is PJR+ \emph{with} the hypothesis, which we had already proved. The Proposer misread the table's note, the Referee did not check the claim against the source, and being stronger than a true baseline is easy for a false statement. The Prover later found the counterexample (\S\ref{sec:daily}). It also recognized the median voter theorem as Black's 1948 result, which then went in as literature. In algebraic complexity, across three review rounds, eight of twelve candidates were known theorems (Minc, Valiant, Alon 1999, DeMillo--Lipton, and others) and the rest scored at most $1.76$. The system now says plainly that a cheap model could not find a new question in that topic, and spends the call formalizing the known results instead. Three faults remain that no probe sees: a ``bridge'' that is the baseline plus one Mathlib lemma (the probe gives \texttt{implies} only the baseline as a premise), an axis labelled \emph{stronger} for a result incomparable with its baseline, and an original statement whose source is ``folklore''.

\paragraph{A Controlled Comparison.} On 9 October we ran the earlier agents and the revised ones side by side, each on its own copy of the knowledge base and of the Lean project, with the same model and the same calls (Table~\ref{tab:ab}). Each Proposer was sent once to each of six topics, and we classified the 35 theorems they stated with the source of each hidden. Each Prover was then given the same 16 ready nodes, with at most two attempts each.
\begin{itemize}[leftmargin=*, topsep=2pt, partopsep=2pt, parsep=0pt, itemsep=2pt]
\item \emph{Questions.} The revised Proposer stated four questions of its own, each with a baseline, an axis and a delta; the earlier one stated none. We checked two by exhaustive search up to $n=7$: the cyclic Hollow-Shell market has exactly $n$ stable matchings, where its source proves at least $n$, and the blocking pairs summed over all $n!$ matchings have a closed form. A third extends our own answer to Open Problem~3 of \citet{garg2025exploring}, MXS $\Rightarrow$ PROP1 for submodular valuations, to subadditive ones; no counterexample appeared among 3{,}000 small random instances.
\item \emph{What it cost.} The revised Proposer also stated more textbook theorems (seven against two), since the Referee reviews only original questions, and it cost 45\% more. The earlier Proposer spent its calls on open problems from the list and on the main theorems of recent papers instead.
\item \emph{Proofs.} Both Provers proved all 15 true nodes at the first attempt and caught the false one, the Droop Monroe statement above. They differed in what came next: the revised Prover proved the negation in Lean, so memory records the statement as \emph{disproved}, while the earlier Prover retired it on its own report.
\end{itemize}
Since no node needed a second attempt, the comparison says nothing about whether memory helps the Prover; that needs nodes the agents fail on the first time. One run per topic is a small sample. The daily cycle runs the revised agents from 10 October.

\begin{table}[t]
\begin{center}
\small
\begin{tabular}{lrr}
\toprule
 & \textbf{Earlier agents} & \textbf{Revised agents} \\
\midrule
Proposer: cost, time (6 topics) & \$2.99, 120 min & \$4.34, 158 min \\
\quad theorems stated & 17 & 18 \\
\quad\quad textbook results & 2 & 7 \\
\quad\quad trivial or scaffolding & 7 & 3 \\
\quad\quad results of recent papers & 5 & 4 \\
\quad\quad open problems from the list & 3 & 0 \\
\quad\quad new questions & 0 & 4 \\
Prover: true nodes proved (16 nodes) & 15 of 15 & 15 of 15 \\
\quad the false node & retired on its report & negation proved in Lean \\
\quad cost, time & \$1.37, 89 min & \$1.63, 108 min \\
\bottomrule
\end{tabular}
\end{center}
\caption{The earlier and the revised agents on the same calls, 9 October, both with \texttt{gemini-3.8-flash}. Theorems were classified with their source hidden; definitions are left out of the counts.}\label{tab:ab}
\end{table}

\paragraph{Questions from the Frontier.} From 9 to 14 October the Proposer pitched 69 questions and the Referee approved none on its score: 54 were vetoed, most with novelty~1, as a textbook theorem or an API lemma. The cause was where the questions came from. The scheduler sent the Proposer to the topic furthest below its target, and the Proposer varied that topic's nodes, which are mostly textbook material; a variation of a textbook theorem is a textbook question. The questions worth having in the same week came from papers' open problems and from computing small cases. Three changes followed on 14 October.
\begin{itemize}[leftmargin=*, topsep=2pt, partopsep=2pt, parsep=0pt, itemsep=2pt]
\item \emph{The topic.} A batch meant for new questions goes to the topic with the most research material (\S\ref{sec:scheduling}), and its prompt lists the results that recent papers prove there; baselines come from these and from the open problems.
\item \emph{A guide.} A skill file, which the Proposer's prompt embeds and the frontier agent reads, says where to look (the open-problem list, the results of recent papers, a paper's own remarks such as ``we do not know whether'') and names nine patterns, each with an example from this library: a question the paper poses, a parameter range its theorem leaves out, exact values for small cases against a published bound, a test of a conjecture on small cases, whether a hypothesis is needed, equality cases, a transfer to a setting where the proof breaks, a bridge between two recent results, and explicit constants. It also lists the Referee's own reasons for its vetoes.
\item \emph{Evidence.} A pitch names its pattern and cites the computations of the same call that it rests on, or says why it has none; otherwise it is refused before the Referee. Pattern and evidence go into memory with the outcome.
\end{itemize}

\paragraph{Who Poses.} The guide does not make a cheap model a source of research questions. The questions worth having had come from the frontier coding agent of the daily cycle, working from papers' open problems with computations: for the average size of dominating sets containing a vertex, an exhaustive search up to $n=6$ found its maximum to be $(2n+1)/3$ for every $n$ from 3, where the paper bounds it by $(5n-1)/6$, which became a sharper conjecture, and the fact that the published bound is never attained for $n\ge4$ was proved in Lean; a conjectured curvature inequality failed on a 7-vertex graph, and the refutation was proved in Lean. From 16 to 26 October the frontier agent posed the day's questions in a step of its own (\S\ref{sec:daily}), and the agents' Proposer pitched only candidates for its review (\S\ref{sec:asking}). The frontier agent writes down five to eight candidates, computes for each with \texttt{aftd compute}, which runs in the agents' sandbox and records the run in memory as an experiment, keeps the two to four that the data supports, and states each with its pattern, its evidence and the ladder of lemmas a proof would need. \texttt{aftd add} requires the pattern of an original question and checks that the experiments it cites exist. The agents' model keeps the work that is long rather than hard: reading, proving lemmas, round trips and explanations. A day with no good question says so; one real question is worth more than four textbook ones.

\paragraph{A Lane for Asking.} Ten days of the frontier agent posing showed where its questions came from. From 16 to 26 October it posed 24 questions of its own, about two a day, and 11 were proved; the five of its results still on the blog are all rated low (\S\ref{sec:res}). Every one of them started from a paper read that day: an unproved case of the paper's conjecture, a smaller parameter, one more instance. Only one also built on the library. Asking from the library had been left to the cheap Proposer when the stating queue ran dry, and the queue was never dry: from 14 to 26 October two of its questions reached review. Meanwhile the Referee, which scored the scout's own questions too, vetoed the most ambitious of them for tractability~1---``a central open problem in fair division'', an equivalence between two conjectures---since a question had to be provable within days. Posing was squeezed between the frontier agent's other tasks, and filtered for what could be finished soon. From 26 October asking is a lane of its own.
\begin{itemize}[leftmargin=*, topsep=2pt, partopsep=2pt, parsep=0pt, itemsep=2pt]
\item \emph{Who.} A few times a day the proposing lane starts a session of Codex, a frontier coding agent, whose only task is to raise questions; it does not state, prove or edit code. No frontier agent reviews its questions: the Referee alone decides.
\item \emph{From where.} Anywhere, but said: a pitch names its source---the library (with the nodes it rests on), memory (a refutation, an experiment's pattern, a question reviewed and left), a paper (beyond the paper's own open problems, which are listed already), the web (Codex has live search), or none. Like every original question it names its pattern, and cites the experiments it rests on or says why none bears on it. The session's rules ask for three to five questions and for families, exact values for all $n$, characterizations and bridges rather than one more small case.
\item \emph{The decision.} \texttt{aftd candidates pitch} checks the fields, the name and the cited experiments, and the Referee scores each pitch with the library's nodes it rests on, the topic's failures and its earlier reviews in view. A 1 on significance, novelty or depth, or a known theorem, still drops a question; a 1 on tractability does not, and the score that decides leaves tractability out. What passes is adopted at once, rated by the Referee's own scores, with no review by Claude: the review held a question for half a day (the first one passed at 20:44, after Claude's hours) and added little to a Referee that had already judged it, while the gates still decide what enters the library. A hard question, once stated, goes to the provers; parked, it is a candidate for Codex's long sessions on open problems. At most 30 pitches are scored and 10 adopted a day. Every pitch, adopted or not, goes into memory with its review.
\item \emph{First session.} The first session, on 26 October, read the library, memory and the research threads, ran seven computations, set aside four directions (one refuted by its own computation) and pitched one question: must a connected planar graph whose powers are all well-covered have diameter at most three? The source paper's Question~3.9, without planarity, had been answered in the negative by AFTD's own search, with two 21-vertex nonplanar graphs of diameter four (a refutation not yet proved in Lean), and no planar counterexample appeared up to order ten. The Referee scored it 3, 3, 5 and 1 for significance, novelty, depth and tractability, and it became open problem OP-537. The session ended after 23 of its 90 minutes, having read its rules' ``better one real question than five weak ones'' literally; the rules now ask for three to five and for the session's time.
\end{itemize}
Whether the lane raises better questions than the frontier agent's daily posing---more from the library, fewer one-instance cases, and more that reach the medium and top tiers---has not been measured; by 16 December the questions AFTD posed itself had settled 48 entries of the list, none rated above medium (\S\ref{sec:limitsmain}).

\section{Long-Term Memory}\label{sec:memory}

Before this version, the record of a failure was one field, \texttt{last\_error}, overwritten on every attempt and truncated to a few thousand characters. Library search filtered out rejected nodes, the name check ignored them, and deduplication was by name only. A retired statement could come back under its old name, and certainly under a new one.

\paragraph{What Is Stored.} Two tables hold the memory. \texttt{attempts} records every attempt by every writer, successful or not: proofs, decompositions, triage verdicts, formalizations, round trips that refused a statement, pitched questions with their pattern and evidence, and experiments in Lean or Python, the frontier agent's included; and every task handed up to the frontier agent, open when handed up, resolved when done or settled elsewhere, and open again, with the frontier agent's note, when returned. Each record has the agent and model, the outcome and a failure class, the approach, the point where it stuck, the routes ruled out, the lemmas it wanted, the last candidate proof, the cost, and the range of events in the raw tool-call log. \texttt{statement\_memory} holds one verdict per statement: \emph{disproved}, \emph{out of reach}, \emph{unformalizable}, \emph{trivial}, \emph{duplicate}, \emph{vacuous}, \emph{ill-formed}, or \emph{false claimed} (reported false, but the negation is not yet proved), each with evidence and every name the statement has had. The frontier agent gives a verdict the same way, with \texttt{aftd retire} and a reason, so its judgement that a statement is vacuous or false is kept against the statement rather than in its summary. A backfill command recovers what the old event log allows. On 7 October the memory held 294 attempt records and 7 verdicts.

\paragraph{The Same Statement Under Another Name.} A statement is recognized by two fingerprints. The first is textual: the declaration name and docstring are dropped, whitespace normalized, and bound variables renamed in order of appearance. The second is semantic: the declaration's elaborated type, printed with \texttt{pp.all} and normalized the same way, which identifies \texttt{a $\mid$ b} with \texttt{Dvd.dvd a b} and different ways of writing implicit arguments. Both are exact hashes; recognizing statements that are equivalent but not identical is left to future work.

\paragraph{Blocking, and When to Try Again.} The check sits in \texttt{add\_declaration}, the knowledge base's only write path, before any model call. A statement whose fingerprint has a terminal verdict (disproved, vacuous, ill-formed, trivial, duplicate) is refused with the evidence. A statement that is out of reach or unformalizable is refused unless a retry condition holds: a lemma it wanted, or a node sharing its constants, has since been proved; a stronger prover is trying; a maintainer has unblocked it; or 30 days have passed and the library has grown by 20\%. Two failed retries double the cooldown. The frontier coding agent counts as a stronger prover, so what the cheap agents gave up on is open to it, but overriding a terminal verdict requires an explicit reason, stored on the node.

\paragraph{How Memory Reaches the Agents.} The Prover sees every earlier attempt on its node, the most recent in full and older ones in a line, and a list of routes already ruled out. The Proposer sees the topic's failures, its recently refused round trips and its recent experiments; a proposal close to a past failure must name it in an \texttt{avoids} field and say what is different, which code checks. The Manager sees a node's split history when decomposing and the failures near each candidate when triaging. When a statement or an entry comes back to the agents---returned by the frontier agent, or retried after two weeks---its record includes the hand-up and the frontier agent's reasons, so a retry starts from what was learned. The daily report for the frontier coding agent has a memory section, \texttt{aftd memory search} gives it the same view, and \texttt{aftd memory open} lists everything handed up and not resolved.

\paragraph{Recall by Code.} The fixed slices above---the last eight attempts, the eight most similar failures by word overlap, a substring search---will lose records as the memory grows, and no agent could read the raw tool-call trails at all. Following Recursive Language Models \citep{zhang2025recursive}, a Recaller agent answers a question about memory by writing Python against it rather than reading it: it has a read-only SQL connection, a function that fetches an attempt's raw trail, and model sub-calls, and it must return an answer whose every cited record exists. Model-written code runs in-process under an import allow-list and an AST filter, which guards against memory text that came from a paper; it is not an operating-system sandbox. On an evaluation of 18 questions over 239 attempt records, recall found 28 of 29 target records, against 18 of 29 for the word matching the agents used before, and correctly answered ``nothing recorded'' on both questions with no answer. Its wins came where the wording differed: a question about ``non-Clifford gates'' for records about T-counts, or ``REPL replay failed'' for infrastructure errors. Each answer cost \$0.03--0.14 and took one to four minutes, too slow to run before every proof attempt, so agents call it as a tool (\texttt{memory\_ask}, at most three times per run) and the prompt slices stay as they are.

\paragraph{Memory Before the Retry.} The Recaller answers a question by reading the whole memory with code, which takes one to four minutes. A Prover could ask it, but rarely does. So when the agents' proving begins, a background thread puts one question to the Recaller for each statement the Prover is about to retry: what was tried on this statement and on statements like it, what failed and why, and what is still untried. It asks for up to six statements, three at a time. The answer is recorded as an event and shown to the Prover alongside the attempt history. Once the Prover has made a new attempt, the answer is stale and is no longer shown. A failed recall costs the answer, never the run. In a test on a copy of the knowledge base, an answer took 241 seconds and cited the earlier attempts correctly. Until 22 October it rarely fired, because the statements waiting for a retry were held by the frontier agent; the periodic retry of \S\ref{sec:retry} now sends some back each day.

\section{Provenance and Imported Lean}\label{sec:provenance}

\paragraph{Four Labels.} Every result says what kind of result it is. A \emph{literature} result formalizes a published statement and credits its source; the statement is usually a theorem or a definition, but it can be a conjecture that is first proved here. An \emph{original} result is stated here---mostly an answer to an open question---and cites its related work. An \emph{erratum} refutes a published claim and names the claim. A \emph{lemma} is a step toward another node. The insertion path refuses a new item without a valid label, and without a source for literature and errata. Each module carries a \texttt{Provenance:} line in its header, and the site shows the label as a badge with the citation row named for what it is: \emph{Formalizes}, \emph{Related work} or \emph{Corrects}. A news entry that announces only formalizations must say so.

An audit against the source papers labelled every proved node. It corrected some of our own claims. The Catch-Up draws for $N\le11$ and the theorem that an odd total admits no draw, which the first version of this report listed as a partial answer, were already in the 2015 paper \citep{isaksen2015catchup}; they are formalizations, and the two news entries that announced them now carry a dated correction. Conversely, the Shield-Core upper bound is ours. The special cases of published lemmas that our proofs needed are labelled as formalizations, and their helper steps as lemmas.

\paragraph{Lean Written Elsewhere.} \texttt{aftd import} brings in Lean proofs from other projects. The source is pinned to a full 40-hex commit, never a branch or tag. The Lean is compiled here, against our Lean and Mathlib, through the same gates as anything else; the other project is never built and its build is never trusted. What the importer claims about the source is checked by code: each declaration we compile is located by name in the cited file and compared with comments and whitespace ignored, so the record says which are \emph{verbatim}, which were \emph{adapted} (the diff is kept and published), and which were \emph{added here}. A declaration's file context (\texttt{open}, \texttt{variable}, local notation) is reproduced as a prefix that must occur in the original file and does not count as a change. Authors come from the file's header and the license from the repository's LICENSE at that commit; only permissive licenses are accepted without a written reason, since the modules are republished. The cited files are data: an import that defines or runs a metaprogram (\texttt{\#eval}, \texttt{run\_cmd}, \texttt{initialize}, \texttt{elab}, \texttt{macro}, \texttt{@[extern]}, \texttt{IO}, \texttt{unsafe}) is refused before Lean sees it, as is anything over a line or heartbeat budget. The one exception is a macro whose right side is a single syntax quotation splicing only its own arguments: it rewrites syntax and runs nothing, so it is notation by another name. An estimate mode reports the size and cost of an import without running Lean. Imported results keep their provenance label (never \emph{original}) and add a second layer, ``who wrote the Lean'', shown on the site as an \emph{imported Lean} badge with the authors, the file at that commit, the license, and for each declaration whether it is verbatim, adapted or ours. Imported statements do not go through the round trip by default. Their English is the library's own docstring, and whether a library's statement says what its authors meant is their claim, which we cite rather than certify; about 1{,}100 imported declarations have no docstring upstream, so for now their description is only the name.

\paragraph{Four Libraries.} On 7 and 8 October three libraries came in this way (Table~\ref{tab:imports}). From TCSlib \citep{tcslib} we asked for 44 results---in Boolean function analysis, communication complexity, coding theory, online learning, cryptography and reductions---each with everything it depends on. 33 of the 44 compiled here. Three are left unproved (\texttt{sorry}) upstream: KKL and both forms of the MRRW bound. The other eight, among them the Hamming bound, Newman's theorem and Johnson--Lindenstrauss, do not yet compile against our Mathlib. From EconCSLib \citep{econcslib}, a library of economics and computation, and CSLib \citep{cslib}, the Lean community's library of computer science, we asked for everything at the pinned commit. What compiled includes von Neumann's minimax theorem and the existence of mixed Nash equilibria, linear-programming duality, Gale--Shapley with the lattice of stable matchings, the revelation principle, Shannon's bound for perfect secrecy, Shamir's secret sharing and the basics of PAC learning. These are the libraries' formalizations, not new results: each is labelled \emph{literature}, or \emph{lemma} for the 476 TCSlib helper steps toward the 44 results we asked for, and carries the imported-Lean badge. On 10 October PhysLib \citep{physlib}, the Lean community's physics library, followed in a single pass, stopped at nine tenths of its 10{,}282 declarations. It is written for a newer Lean than ours, and 2{,}634 declarations compiled here, among them von Neumann's theorem that the double adjoint of a densely defined closable operator is its closure, the anomaly-cancellation conditions of the Standard Model with right-handed neutrinos and of the MSSM, and the Lorentz vectors, tensors and Weyl fermions they rest on. Most of the rest do not compile against our Mathlib, or depend on a declaration that does not; we did not run further passes. PhysLib brought four new physics topics: quantum field theory, condensed matter, fluid dynamics and cosmology.

\begin{table}[t]
\begin{center}
\small
\begin{tabular}{llrrrrr}
\toprule
\textbf{Library} & \textbf{Their Lean} & \textbf{Asked} & \textbf{Compiled} & \textbf{Theorems} & \textbf{Verbatim} & \textbf{Adapted} \\
\midrule
TCSlib & \texttt{v4.25.0} & 912 & 853 & 509 & 808 & 51 \\
EconCSLib & \texttt{v4.30.0} & 2{,}169 & 1{,}822 & 999 & 1{,}729 & 101 \\
CSLib & \texttt{v4.33.0} & 2{,}993 & 1{,}112 & 566 & 964 & 151 \\
PhysLib & \texttt{v4.34.1} & 10{,}282 & 2{,}634 & 1{,}604 & 2{,}581 & 57 \\
\midrule
Total & & 16{,}356 & 6{,}421 & 3{,}678 & 6{,}082 & 360 \\
\bottomrule
\end{tabular}
\end{center}
\caption{Lean imported on 7--10 October, each library pinned to one commit and compiled against our Lean \texttt{v4.33.1} and Mathlib. ``Asked'' and ``Compiled'' count knowledge-base nodes; ``Verbatim'' and ``Adapted'' count the declarations in them, compared with the cited file (two TCSlib helpers were added here). PhysLib had one pass, stopped after about nine tenths of what was asked; five of its declarations are left out because their module would replace one we had. All four libraries are Apache-2.0.}\label{tab:imports}
\end{table}

\paragraph{Since 10 October.} Two more pieces came in on 16--17 October.
\begin{itemize}[leftmargin=*, topsep=2pt, partopsep=2pt, parsep=0pt, itemsep=2pt]
\item \emph{TCSlib's last roots.} The seven TCSlib roots left out on 8 October now compile, adapted in their proofs only. They brought the 59 declarations they had held back, among them the Hamming and quantum Hamming bounds, the quantum Singleton bound, list-decoding capacity, BLR soundness, Newman's theorem and the Johnson--Lindenstrauss lemma, so TCSlib now stands at 912.
\item \emph{QuantumInfo.} From QuantumInfo, PhysLib's quantum-information part, a pilot of 200 declarations gave 183 after six passes, each fixing a cascade:
  \begin{itemize}[leftmargin=*, topsep=2pt, partopsep=2pt, parsep=0pt, itemsep=2pt]
  \item an \texttt{aesop} rule set that a metaprogram declares;
  \item notation scoped to a namespace from outside it;
  \item an instance search that timed out on an untyped binder;
  \item definitions that must be \texttt{noncomputable} on our Mathlib;
  \item a positivity extension (\texttt{meta def}) that was being carried as context in front of every later declaration of its file.
  \end{itemize}
  Two of these fixes write a bare binder \texttt{\{$\alpha$\}} as \texttt{\{$\alpha$ : Type*\}}. This changes a statement's text but not its elaborated type. We then started the full run, but other users held most of the machine's cores and it gave only 398 more in eight hours, so we stopped it. That makes 581 from QuantumInfo, and 7{,}061 imported declarations in all. Imports now come second to the agents' own work.
\end{itemize}

\paragraph{What Library Scale Needed.} Importing a declaration with its closure needs its dependencies, and guessing them from the text was not good enough. A Lean metaprogram now dumps, for every constant of the compiled library, the constants its type and value use; the import specification is derived from this exact graph, with constants Lean generates (auxiliary definitions, instances, equation lemmas) folded into the declaration that owns them, and mutual blocks kept together. A \texttt{simp} lemma used by \texttt{rfl} leaves no trace in a proof term, so the visible \texttt{simp} lemmas in the namespace of a type the item uses count as dependencies too. Notation is not a declaration, so each item carries, made local, the notation commands in force where it stood whose tokens it uses. A library compiled file by file now shares one environment with the knowledge base: a name we already had moves under the library's namespace (EconCSLib's \texttt{StrategicGame}, for one, met ours), and an implicit variable that a namespace now in scope would capture is renamed. Scoped attributes, which need their namespace block, become global (all 527 of CSLib's are \texttt{grind}) or local. Adaptations to our Mathlib are listed per library as small, reviewed rewrites, each checked with \texttt{lake env lean} on the text as compiled, and the diff of every adapted declaration is published. Builds go in batches of up to 200 modules; when a batch fails, the modules \texttt{lake} names are set aside and the rest is built again until no new failure appears. Five passes over EconCSLib and CSLib, each fixing what the one before had found, took the two libraries from 1{,}921 to 2{,}934 compiled declarations; the last CSLib pass added none.

\paragraph{What Did Not Come In.} Of the 6{,}074 declarations we asked for, 2{,}287 are not in the library, most because something they depend on is not. Many of the rest pass the interactive check and fail the offline build. The REPL holds the whole knowledge base, with every instance and \texttt{grind} lemma, but a module imports only the modules its edges name, so a proof that relied on an instance or lemma it never mentions fails the build. This is the gap between the REPL and the offline build of \S\ref{sec:agent} again, and the rule holds: what fails offline leaves no trace. Mirroring each library's own file imports in the generated modules is the fix we expect to recover most of them.

\section{Reading}\label{sec:reading}

\paragraph{Literature Corpus.} Each topic lists the textbooks and papers that researchers in the area actually read. The Proposer sees this list, and it can read a local corpus of papers: an index, regular-expression search, reading in context and fetching from arXiv (HTML, or PDF when there is no HTML).

\paragraph{Interpreter.} The round trip states \emph{what} a theorem says. The interpreter explains \emph{why} it holds: a proof idea, then steps, each placed next to the lines of Lean it covers. It is the one output of the system that is not machine-checked, and it is always labelled as a reading aid. Three measures keep it grounded.
\begin{itemize}[leftmargin=*, topsep=2pt, partopsep=2pt, parsep=0pt, itemsep=2pt]
\item It sees what Lean sees. The proof is re-elaborated with the REPL's \texttt{allTactics} option to recover the hypotheses and goal before every tactic, and every library lemma the proof cites is passed through \texttt{\#check}, so the model reads real types rather than guessing from names.
\item Its output is checked mechanically. Cited line ranges must exist and appear in order, every tactic must be covered by some step, and every lemma the explanation mentions must occur in the source. A lemma that is not in the proof is the usual sign of an invented argument. Failing explanations go back to the model, and after the last round they are stored with a visible flag.
\item It is tied to the source. An explanation stores a hash of the Lean source and is withdrawn when the node is renamed or re-proved.
\end{itemize}
Replaying a thousand declarations into a fresh REPL before the first explanation took about ten minutes, and on 6 October forty explanations ran past two hours. The explain step now builds the library with \texttt{lake build} (usually seconds, since every module was built on acceptance), starts three REPLs with \texttt{import AFTD}, and lets them share a queue. The compiled environment serves only the explanations; nothing is verified in it.

\paragraph{Scout and the Open-Problem List.} A daily job reads new papers in four steps.
\begin{enumerate}[leftmargin=*, topsep=2pt, partopsep=2pt, parsep=0pt, itemsep=2pt]
\item \emph{Harvest.} It fetches recent arXiv papers in configured categories (\texttt{cs.GT}, \texttt{econ.TH}, \texttt{cs.DS}, \texttt{cs.CC}, \texttt{cs.DM}, \texttt{cs.IT}, \texttt{cs.LO}, \texttt{cs.FL} and \texttt{math.CO}; since 30 October also \texttt{math-ph}, \texttt{quant-ph} and \texttt{cond-mat.stat-mech}). It finds conference papers through the arXiv comment field (``to appear in SODA'', ``full version of the EC paper''), which is the only daily source of proceedings that proved reliable. Papers already read are skipped, and so are sources on a configurable avoid list. The list comes from arXiv's OAI-PMH interface: the records announced in the window, in the archive groups of those categories, with their comments, so venue papers come from the same records. A paper counts as new when its arXiv number is from the window's month or later. arXiv numbers a paper when it announces it, so this keeps papers held in moderation for weeks and leaves out old papers revised since. When OAI-PMH fails, the search API stands in, and after it the announcement RSS feed. The full text never comes from these interfaces: each paper the scout reads is fetched from arxiv.org itself (HTML, ar5iv, then PDF).
\item \emph{Screen.} A model reads the abstracts in batches and keeps papers that have formalizable content and leave something open, each assigned to a curriculum topic.
\item \emph{Read.} The full text joins the corpus. Passages where a paper says what it left open (sections titled Open problems, Conclusion or Future work, and windows around words such as ``conjecture'' or ``remains open'') are extracted mechanically, and a model writes list entries. It also records up to three results the paper proves that are worth formalizing, its main theorem first when it is within reach, each with a verbatim quote checked against the text, the theorem's number, a self-contained statement and a sketch of the proof. These go to a list of their own, the paper results, and a sketch becomes the prover's plan when the result is stated.
\item \emph{Export.} The list is written to a Markdown file and to the site.
\end{enumerate}
Entries are of two kinds.
\begin{itemize}[leftmargin=*, topsep=2pt, partopsep=2pt, parsep=0pt, itemsep=2pt]
\item A \emph{stated} entry is a problem the paper poses. Its quotation must appear verbatim in the full text, after normalizing case, punctuation and whitespace, with at least six words. A paraphrase is rejected.
\item A \emph{proposed} entry is the scout's own question suggested by the paper. It must carry a rationale, and each paper may yield at most two. Since 10 October each is scored by the Referee like a pitch, told to score down a guess that small cases would settle and a question quantified more widely than the paper's interest; one vetoed or below the bar is dropped, with the review as the reason. On that day both of the scout's own entries had been refuted within hours by small counterexamples, one of them only in the degenerate case $n=3$.
\end{itemize}
The list is kept apart from the DAG, because a sentence like ``we do not know whether \ldots'' is not yet a Lean statement. Statuses other than \emph{open}, \emph{reported solved} and \emph{dropped} are derived from the library. An entry with a linked node is \emph{formalized}. It is \emph{settled in Lean} only when a node linked as the statement or its negation is proved. A node that answers a special case, one half or the small cases is linked as \emph{partial} and settles nothing, and only a theorem settles an entry, never a definition. When a negation is proved, the entry's statement is parked as disproved. When the scheduler sends the Proposer to a topic, the topic's open entries go into its prompt, ranked by tractability and interest. A statement that answers an entry links to it automatically. The state of the list on 16 December is in Table~\ref{tab:openlist}.

\section{The AFTD Platform}\label{sec:platform}

The platform is the public half of the programme. Its design follows from three constraints. First, the agent's implementation stays private, but everything it verifies is public. Second, the public record must be checkable without trusting us. Third, community input has to be moderated, because every attempt costs tokens and nothing unreviewed should appear endorsed.

\subsection{Two Repositories and One-Way Release}

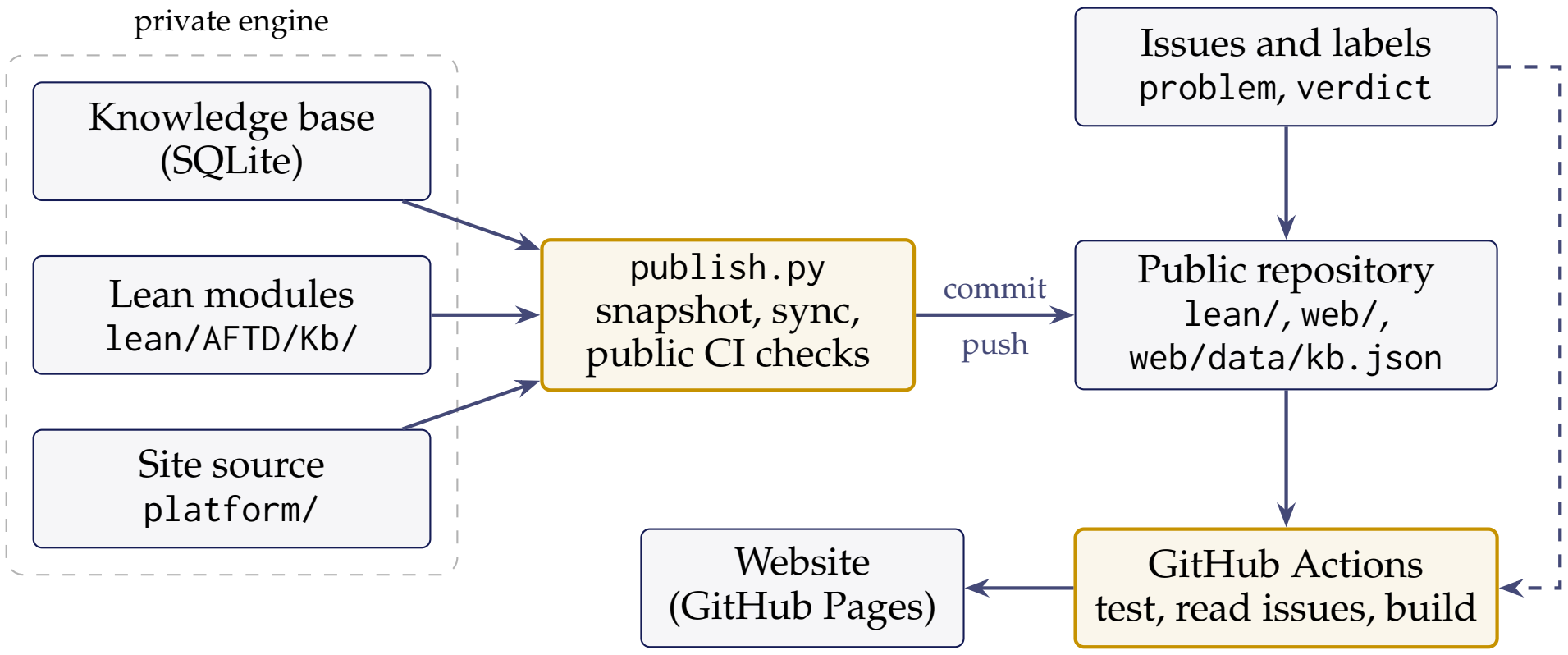
\begin{figure}[t]
\begin{center}
\begin{tikzpicture}[
  font=\small,
  box/.style={draw=SMUBlue, rounded corners=2pt, align=center, minimum height=0.95cm, inner sep=3pt, fill=SMUBlue!4},
  gate/.style={draw=SMUGold, thick, rounded corners=2pt, align=center, minimum height=0.95cm, inner sep=3pt, fill=SMUGold!8},
  arr/.style={-{Stealth[length=2mm]}, thick, SMUBlue!80},
  lab/.style={font=\scriptsize, fill=white, inner sep=1pt},
  grp/.style={draw=black!30, dashed, rounded corners=4pt, inner sep=6pt}
]
\node[box, minimum width=3.2cm] (db) at (-4.6,0) {Knowledge base\\ (SQLite)};
\node[box, minimum width=3.2cm] (mods) at (-4.6,-1.4) {Lean modules\\ \texttt{lean/AFTD/Kb/}};
\node[box, minimum width=3.2cm] (plat) at (-4.6,-2.8) {Site source\\ \texttt{platform/}};
\node[gate, minimum width=3.0cm] (pub) at (-0.6,-1.4) {\texttt{publish.py}\\ snapshot, sync,\\ public CI checks};
\node[box, minimum width=3.4cm] (pubrepo) at (3.9,-1.4) {Public repository\\ \texttt{lean/}, \texttt{web/},\\ \texttt{web/data/kb.json}};
\node[gate, minimum width=3.4cm] (ci) at (3.9,-3.6) {GitHub Actions\\ test, read issues, build};
\node[box, minimum width=2.6cm] (site) at (0.0,-3.6) {Website\\ (GitHub Pages)};
\node[box, minimum width=3.4cm] (iss) at (3.9,0.6) {Issues and labels\\ \texttt{problem}, \texttt{verdict}};
\node[grp, fit=(db)(mods)(plat), label={[font=\scriptsize]above:private engine}] {};
\draw[arr] (db) -- (pub);
\draw[arr] (mods) -- (pub);
\draw[arr] (plat) -- (pub);
\draw[arr] (pub) -- node[above, font=\scriptsize]{commit} node[below, font=\scriptsize]{push} (pubrepo);
\draw[arr] (pubrepo) -- (ci);
\draw[arr] (iss) -- (pubrepo);
\draw[arr] (ci) -- (site);
\draw[arr, dashed] (iss.east) -- ++(0.5,0) |- (ci.east);
\end{tikzpicture}
\end{center}
\caption{The release path. The public repository is generated from the private one and never edited by hand. Its CI builds the site from the committed snapshot and from the issues, which it reads afresh on every build.}\label{fig:publish}
\end{figure}

The agent, its database and its memory live in a private repository. Everything public lives in a separate repository, which is generated from the private one and never edited by hand (Figure~\ref{fig:publish}).
\begin{itemize}[leftmargin=*, topsep=2pt, partopsep=2pt, parsep=0pt, itemsep=2pt]
\item The site generator, the issue forms, the workflow, the README and the programme statement come from \texttt{platform/} in the private repository.
\item The Lean project (lakefile, toolchain, manifest, the root \texttt{AFTD.lean} and one module per declaration) is copied from the private repository.
\item A snapshot script writes the knowledge base as one JSON file, \texttt{web/data/kb.json}. Proved declarations are always included, with their provenance and, for imported Lean, its source record. Unproved ones are included without their failed attempts, so the site can say what is open. Rejected nodes and the memory are left out.
\end{itemize}
One command, \texttt{scripts/publish.py}, does the synchronization. Before it commits, it runs the public repository's own checks: every declaration has a Lean module, every module is imported by \texttt{AFTD.lean} (an unimported module would never be built), every import exists, and the site's tests and build pass. Modules deleted or renamed in the private repository are deleted in the public one, while hand-added files such as a license are left alone. The commit message is generated from the difference between the old and new snapshots and lists the new declarations by domain, so the public history is a record of what each run added. Publishing is refused if the public repository has uncommitted changes.

Anyone can check the public record without trusting the site. The README gives the commands: fetch the prebuilt Mathlib cache and run \texttt{lake build} on the Lean project.

\subsection{The Website}

The site is a static site generated by a Python program that uses only the standard library, so the public CI needs nothing beyond Python. It has six kinds of page.

\begin{figure}[t]
\begin{center}
\shot{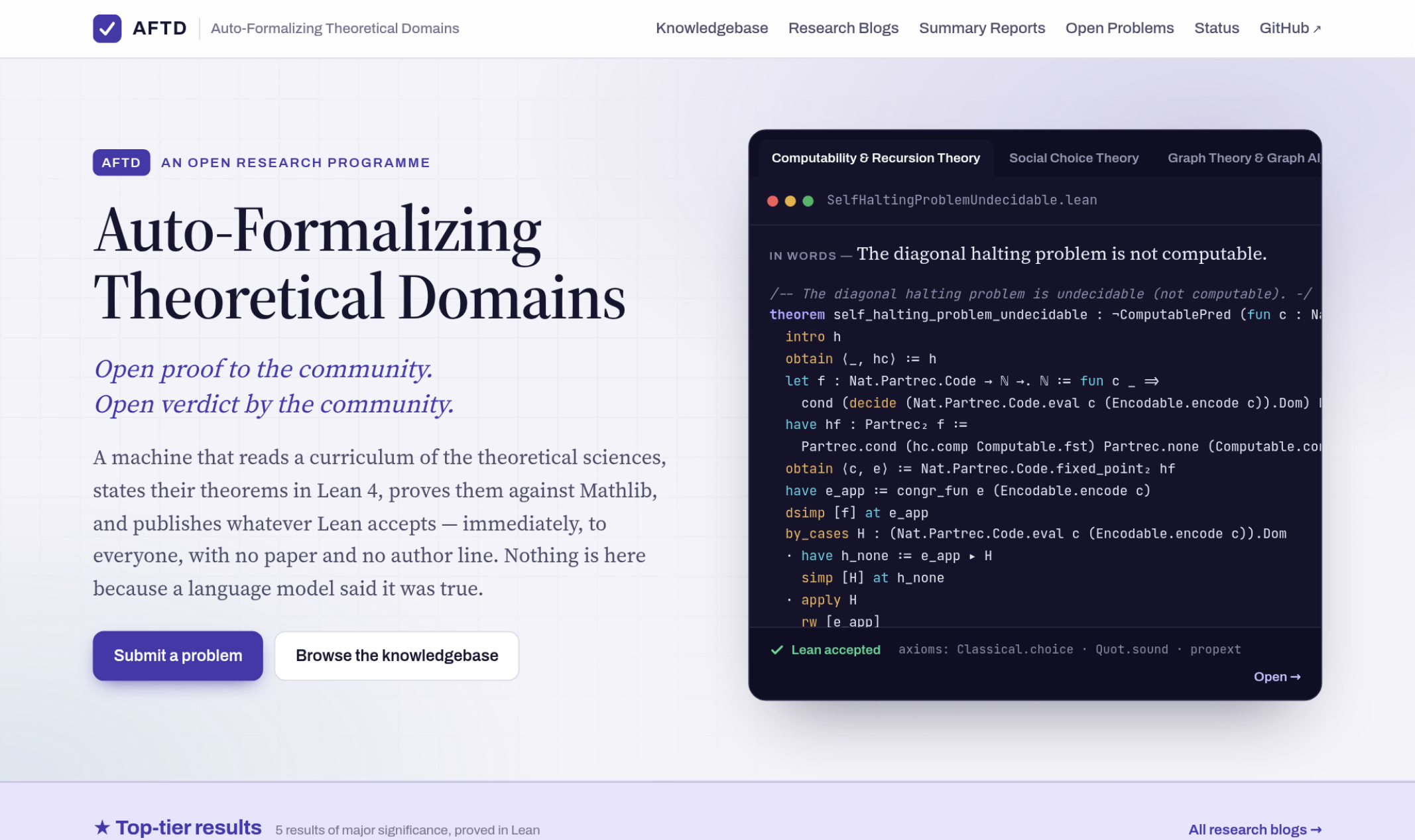}
\end{center}
\caption{The home page (screenshot of 16 December). The panel on the right shows featured results in tabs, each with its English statement, its Lean proof and its axiom report; the top results follow below.}\label{fig:home}
\end{figure}

\paragraph{Home Page.} The home page (Figure~\ref{fig:home}) states the programme and its motto, says what is formalized and what is new, and gives two entry points: submit a problem, or browse the knowledge base. Below it are the news feed; headline numbers (verified declarations, topics with results, curriculum size and API spend); a four-step summary of how the agent works; the curriculum, with how many declarations and topics each domain holds (the targets it showed until 8 October were passed many times over once libraries were imported, and the scheduler alone still uses them); recently verified results; the rules for ``proved''; and the funding section.

\paragraph{News.} The news feed announces launches and newly proved results. Entries are kept in a JSON file: the daily ones written by the release, the others by hand. A \emph{proof} entry must list the declarations it announces, and the site build fails unless every one of them is a theorem in the snapshot with clean axioms. A result that Lean has not checked therefore cannot be announced as proved: the build stops. Entries cite the papers they answer by arXiv number and link to the declarations. An entry that announces only formalizations must say so, and an entry later found to overclaim keeps its text with a dated correction.

\begin{figure}[t]
\begin{center}
\shot{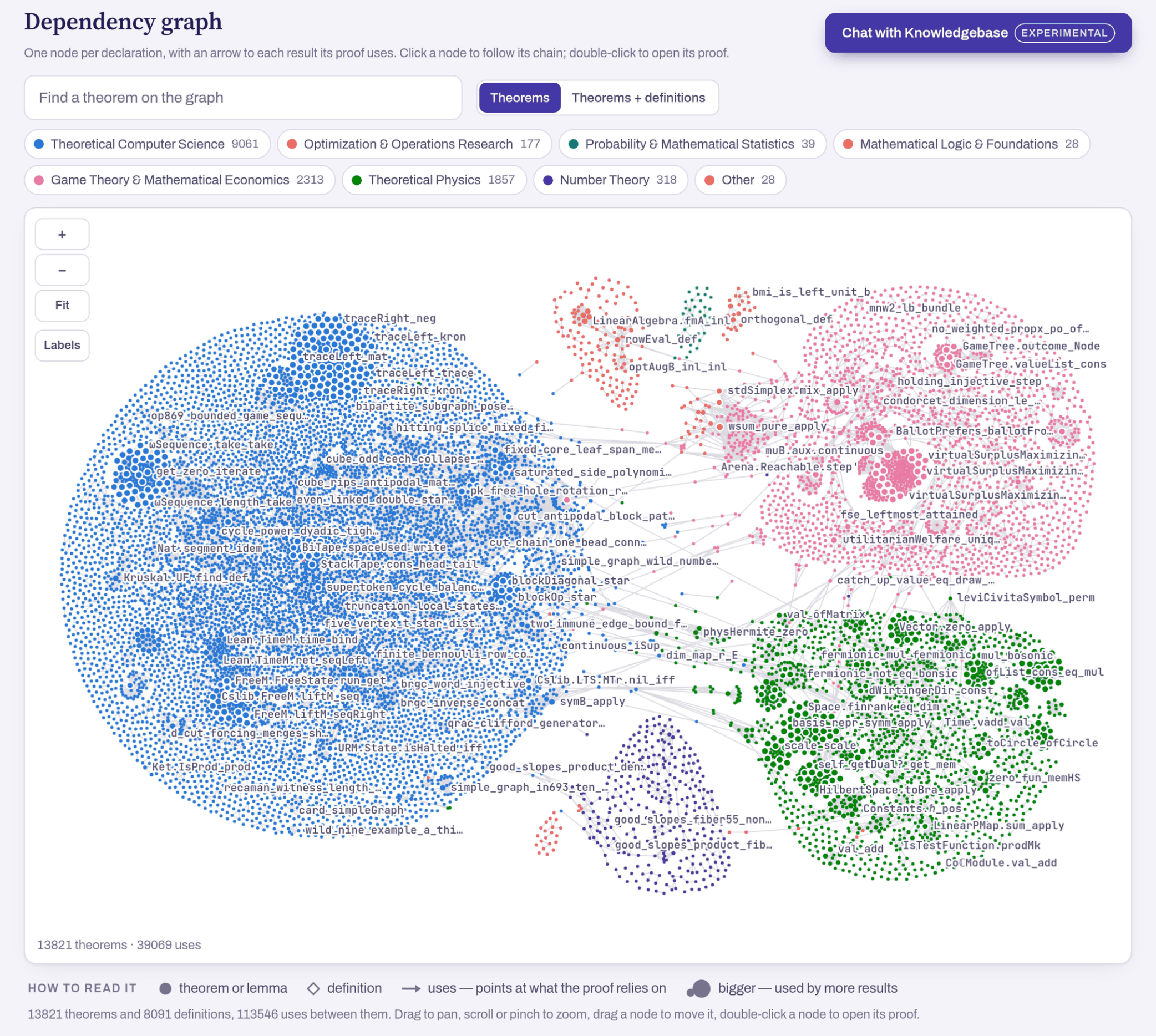}
\end{center}
\caption{The dependency graph on the knowledgebase page (screenshot of 8 December, from the release of 7 December: 21{,}912 declarations, of which the 13{,}821 theorems are shown). Each dot is a declaration, coloured by domain; arrows point to the results a proof uses. Theoretical computer science fills the left; game theory and economics are at the top right, physics, mostly the imported PhysLib, at the bottom right, and number theory below the centre.}\label{fig:kb}
\end{figure}

\paragraph{Knowledgebase and Dependency Graph.} The knowledgebase page (Figure~\ref{fig:kb}) opens with an interactive dependency graph of every declaration, drawn with a small force layout on a canvas and no external library. Nodes are coloured by domain and sized by how many results use them. Readers can search for a theorem, switch between theorems only and theorems with definitions, filter by domain, click a node to highlight the chain of results it builds on, and double-click to open its proof. Below the graph, every declaration is listed by domain and topic, with its English statement, its source, how many results use it and the date it was verified; unproved statements appear in their topic as dashed cards outside the verified counts. The figure shows the structure of the work at a glance: each domain forms a cluster of its own, held together by the results its proofs share, and few proofs cross from one domain to another.

\begin{figure}[t]
\begin{center}
\shot{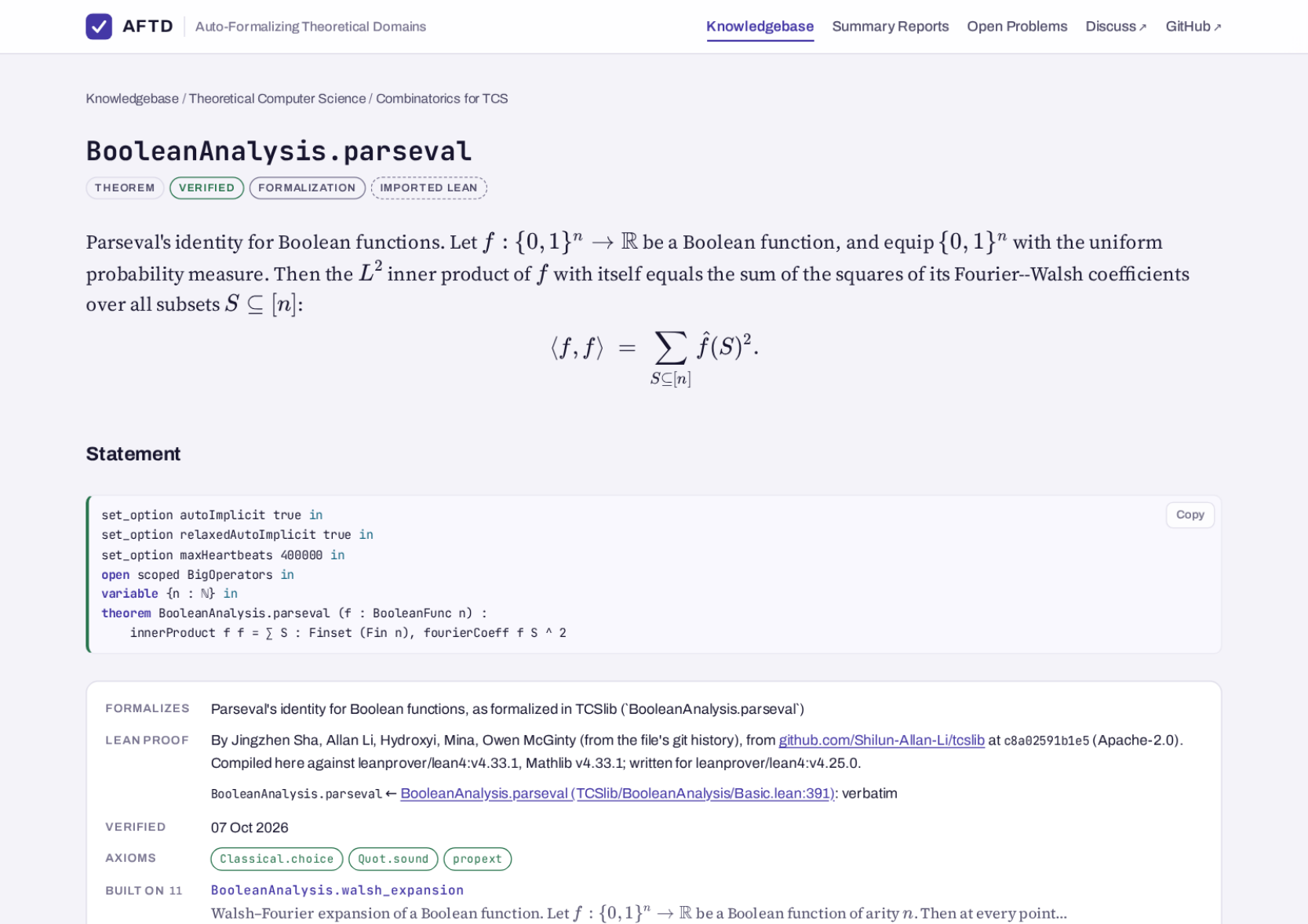}
\end{center}
\caption{The page of one imported declaration (8 October): Parseval's identity for Boolean functions, from TCSlib. Below the typeset statement, the record names the authors, the repository at its commit, the license, both Lean versions, and the file and line the declaration was compared with (here \emph{verbatim}).}\label{fig:decl}
\end{figure}

\paragraph{Declaration Pages.} Every declaration has a permanent page (Figure~\ref{fig:decl}). It shows a breadcrumb of domain and topic; badges for kind, status and provenance (\emph{formalization}, \emph{new}, \emph{erratum}, \emph{lemma}, and \emph{imported Lean} when the Lean was written elsewhere); the English statement; the Lean statement with a copy button; the source, in a row named \emph{Formalizes}, \emph{Related work} or \emph{Corrects}; for imported Lean, the authors, the file at its commit, the license and the verbatim or adapted status of each declaration, with the diff when adapted; the verification date; the axioms; the declarations it is built on and those built on it, each with its English statement; the explained proof, when one exists; the full Lean source with a link to the module in the public repository; and any open challenges against it. Pages are addressed by the Lean name, so they can be cited.

\paragraph{Proof Stepper.} A Lean proof is hard to read without the goal it acts on. When a proof is checked, the REPL also reports the goals before and after each tactic. These are kept with the proof, and the declaration page lets a reader step through the proof one tactic at a time, with Lean's own goal display and no model involved. The goals of the existing library were recovered by re-elaborating each proof once. Of the 4{,}646 proofs at the time, 3{,}527 got their steps; 1{,}096 are term-mode proofs, which have no tactic steps, and 23 did not re-elaborate the same way, so their pages were left unchanged.

\begin{figure}[t]
\begin{center}
\shot{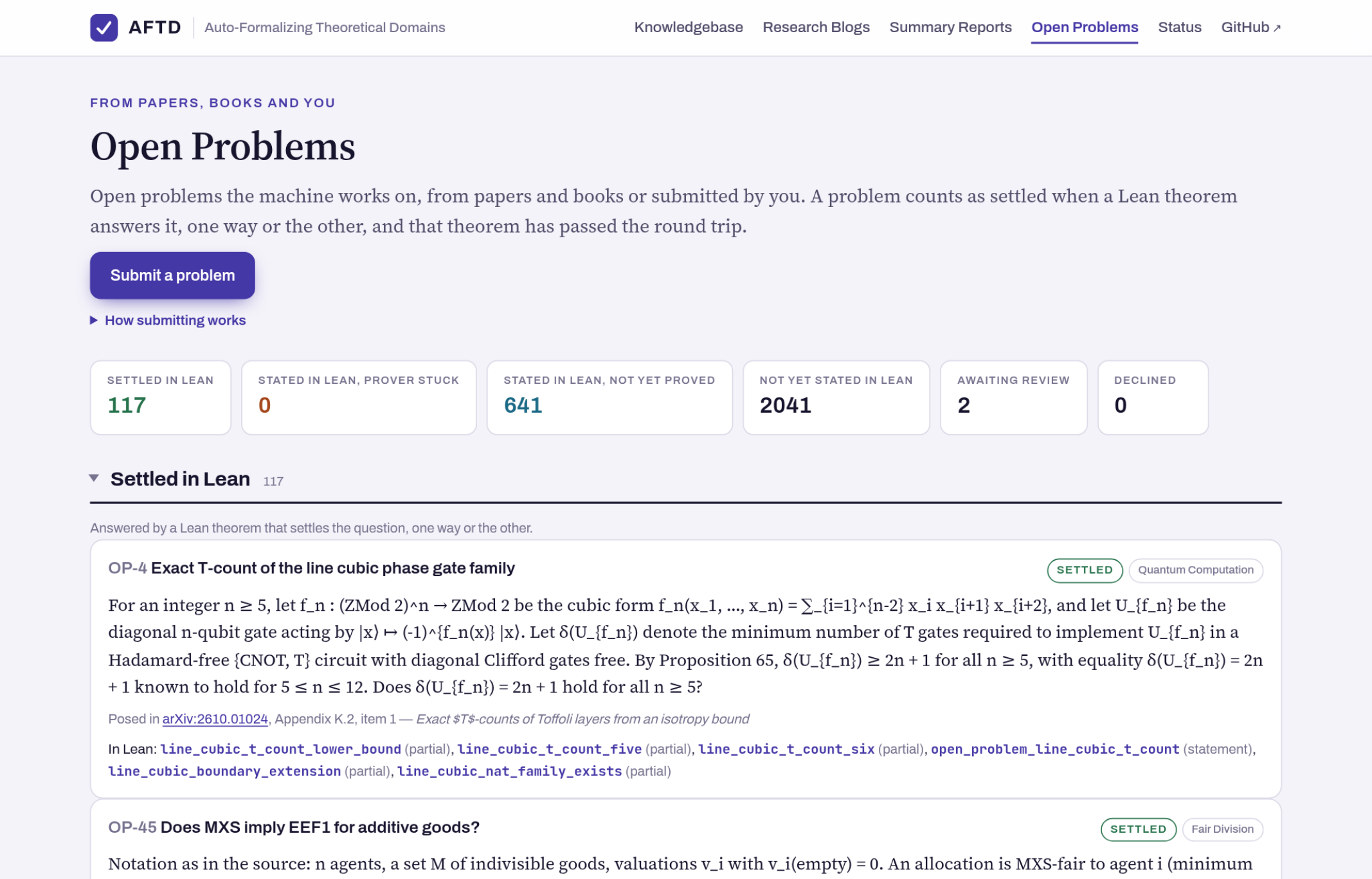}
\end{center}
\caption{The \emph{Open Problems} page (screenshot of 16 December): problems counted by where they stand in Lean, then grouped under the same headings, each with its source and the Lean theorems that bear on it.}\label{fig:problems}
\end{figure}

\paragraph{Open Problems.} The \emph{Open Problems} page shows the list of \S\ref{sec:reading} grouped by where each problem stands in Lean: settled, stated with the prover stuck, stated and not yet proved, and not yet stated. Each section folds, and community submissions appear under the same statuses (Figure~\ref{fig:problems}). The \emph{Submit} button and a one-paragraph submission guide sit at the top of the page.

\paragraph{Summary Reports.} Weekly and monthly reports are written by the interpreter's model from computed material: the theorems whose first acceptance falls in the period, grouped by source paper, with their provenance. Declarations imported from a Lean library are proved but are not the period's work, and are left out. A week's report is written in a step of its own after the week's last daily run, so that day's proofs and explanations are in it. A month's report is written the same way after the month's last day. The prose is checked before it is kept. It may name nothing Lean did not accept in the period. Every arXiv number, theorem reference and number in it, in digits or spelled out, must occur in the material. A formalization is reported as ``Formalized'', never as a highlight, and an erratum as ``Disproved''. Abbreviations need a definition from the material, and a guessed expansion is refused. Author names, hype and priority claims are refused. A second model call then reads every card against the material, and problems it backs with an exact quote go back to the writer. The report is laid out in layers so a reader can stop at any of them: a one-minute summary with a scoreboard by outcome, one result told as a story for an outsider, and one card per result with \emph{Before} and \emph{Now} side by side. A Chinese version of the short layers is translated from the checked English and checked again (every result in order, only the English numbers, no names); if it fails, the English report is published alone. All reports are listed on one searchable page. The first weekly report (week 40) covers 175 theorems accepted that week from 18 papers: 51 new, 3 errata, 30 formalizations and 91 helper lemmas. The second (week 41) covers 372 theorems from 34 papers: 47 new, 5 errata, 94 formalizations and 226 helper lemmas. The 3{,}678 theorems imported that week from the four libraries of Table~\ref{tab:imports} are left out.

\paragraph{Research-Level, Exactly.} A proved theorem is a candidate for the label (\S\ref{sec:researchlevel}) when
\begin{enumerate}[leftmargin=*, topsep=2pt, partopsep=2pt, parsep=0pt, itemsep=2pt]
\item it settles an entry of the open-problem list: it is linked as the entry's statement, or as its negation;
\item it shows a published claim false (an \emph{erratum}), or answers a question posed here that grows out of a recent paper: an original theorem whose source names an arXiv paper;
\item or whoever stated or proved it recorded, in one sentence, what it adds beyond the literature (an \emph{advance}): a case or bound the paper does not prove, or a milestone of a research thread.
\end{enumerate}
The first rule counts an entry AFTD posed itself as well as one a paper posed; Table~\ref{tab:blog} marks the former. The arXiv condition in the second rule is new. Until 20 October every original theorem with a delta counted, and of the first 49 blog drafts 13 were textbook or Mathlib facts moved to a neighbouring setting---the determinant's identities restated for the permanent, the Schwartz--Zippel bound shown sharp by the obvious polynomial, a definition unfolded. With the condition, the blog's 49 stories fell to 36, exactly the drafts a review had kept. The frontier agent's guidance for \emph{advance} now names what does not qualify. Since 21 October a candidate is research-level only once its blog post is approved.

\begin{figure}[t]
\begin{center}
\shot{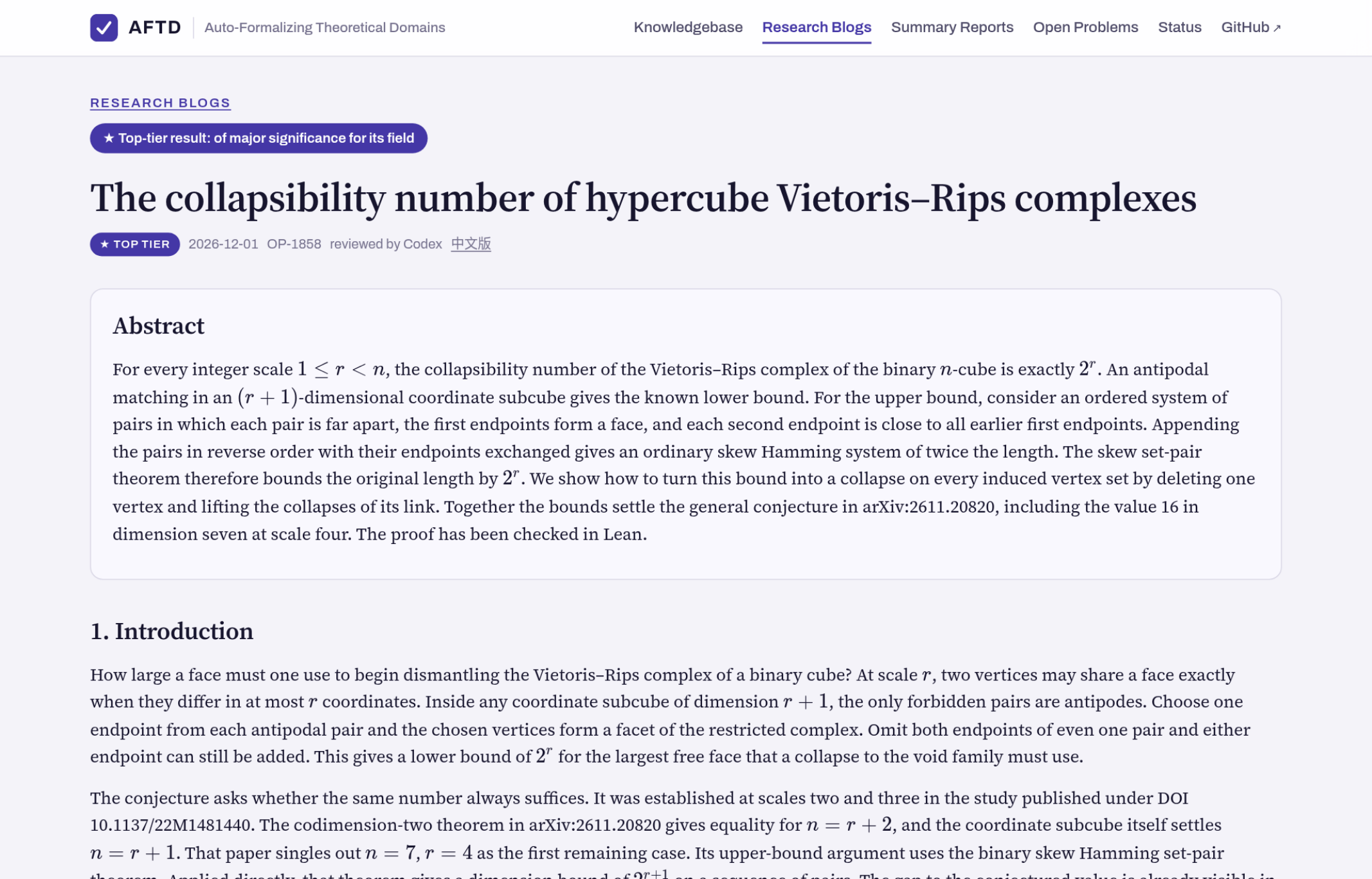}
\end{center}
\caption{The opening of a short paper on the blog (screenshot of 16 December): the first result rated top, with its tier, date, reviewing agent and a link to its Chinese version.}\label{fig:blog}
\end{figure}

\paragraph{Research Blogs.} The research-level results worth a paper are written up as posts in English and Chinese, drafted by the interpreter's model, checked mechanically and against the material, and selected and reviewed by the frontier agent (\S\ref{sec:publish}). The blog sits beside the knowledge base in the site's navigation; each post is a page of its own (Figure~\ref{fig:blog}), with its Chinese version under \texttt{zh/}. The news gives a research-level result one line. A reader who wants to know what was asked, what was known and how the proof goes needs a short paper, and the blog provides one for the results worth it. Every hour, at half past, a cheap model drafts a post for each new story---the research-level results that bear on one open-problem entry, or on one paper---from material assembled in code: the theorems with their Lean statements and proofs, the Lean definitions they use, the lemmas they rest on, the entry with the paper's words, and the interpreter's explanations. A post has an abstract, introduction, preliminaries with numbered definitions, the main result (the site inserts its Lean statement from the knowledge base), a proof following the Lean proof, and a discussion; it runs 2{,}500 to 4{,}000 words, and one under 1{,}800 is sent back. Mechanical checks refuse a name outside the material, an arXiv number the material lacks, a named researcher, a priority claim and an unclosed formula; a second model call then reads the post against the material, and problems it backs with an exact quote go back to the writer. The frontier agent reviews each draft as soon as it is written, not the next day. A result is research-level only if it deserves a post: when the frontier agent drops a post---the result is not one a researcher in the field would cite, as a published claim shown false, a conjecture or open question settled in general, or an exact value where there was a gap would be---its theorems lose the label. And the news and the reports call a result research-level only once its post is approved, which is meant to keep announcements from being taken back; a draft still under review at 20:00 is announced in a later release. On approval the post is translated into Chinese and checked against the English (every formula, Lean name, arXiv number and number kept; nobody named). By 27 October 67 posts had been drafted; 23 were approved and published in both languages, and 44 dropped.

\paragraph{Chat with Knowledgebase.} An experimental page, opened from a button beside the dependency graph, lets a reader ask questions about the library. It runs entirely in the reader's browser on the reader's own API key (Gemini, Claude, OpenAI, DeepSeek or OpenRouter). The model reads the library through two tools answered in the page, links every entry it uses and keeps statuses exact. AFTD runs no server behind it and does not collect the key, which goes only to the provider the reader picks. The conversation lives only in the open page; leaving or reloading it ends the chat, so a shared computer does not show one reader's questions to the next.

\subsection{Community: Problems and Challenges}\label{sec:community}

Community input goes through GitHub, so participation needs a GitHub account and nothing else, and every discussion is public. There are two issue forms.
\begin{itemize}[leftmargin=*, topsep=2pt, partopsep=2pt, parsep=0pt, itemsep=2pt]
\item \emph{Submit a problem.} It asks for the domain and topic, the statement, the kind of statement (a known result, an exercise or folklore fact, a conjecture of one's own, or other), references and, optionally, a Lean statement. The submitter confirms that they searched the knowledge base and agrees that the statement may be published, reformulated and built on by anyone.
\item \emph{Challenge a result.} It names a declaration and a reason: the name claims more than the statement proves; the English and the Lean disagree; the statement is trivial or vacuous; a definition is not the one the subject uses; it duplicates Mathlib; or something else. An explanation is required.
\end{itemize}
Open-ended conversation goes to GitHub Discussions.

\paragraph{Moderation by Labels.} A new submission carries only the \texttt{problem} label. The site counts it as awaiting review but does not show its text, because every attempt costs tokens and the site should not appear to endorse text nobody has reviewed. A maintainer labels it \texttt{accepted}, and it appears on the Open Problems page; \texttt{declined}, \texttt{duplicate} or closing it as not planned moves it to the declined list. From then on the knowledge base decides its status. A node whose metadata names the issue answers it. The problem is \emph{proved} when every answering declaration is proved, \emph{needs help} when one is stuck, and \emph{in progress} otherwise.

\paragraph{Security.} Everything in an issue is untrusted. The generator escapes all of it. The workflow reads issues through the API and never interpolates issue text into a shell command. Lean code suggested by a submitter is shown as text and never elaborated, because elaborating Lean can run code (\texttt{\#eval}, \texttt{run\_cmd}, \texttt{initialize}). The same rule applies to Lean imported from other projects (\S\ref{sec:provenance}).

\paragraph{Build and Deployment.} A GitHub Actions workflow rebuilds the site on every push to the site's files and on every issue event (opened, edited, labelled, closed and so on). It tests the generator, reads the problems and challenges from the issues, builds the site and deploys it to GitHub Pages. A problem therefore appears on the site as soon as it is accepted. Bursts of labelling collapse into one deployment.

\subsection{Funding and Acknowledgement}\label{sec:funding}

The only real cost is tokens, so funding is acknowledged by a mechanical rule rather than by hand. Every API call is charged, in time order, to the oldest grant that had arrived and still had money left. Calls before the first grant, or after all grants are spent, are unfunded. A declaration is credited to whoever paid for the work in the window that ended when Lean accepted it. The window includes the proposing, the failed attempts and the verification, not just the successful proof. Each funder's entry shows how much they gave, how much of it has been spent and how many verified results carry their name. Money buys attempts, not results: a grant that paid for a stretch in which everything got stuck still gets its entry. The acknowledgement section is hidden when no grants are recorded. Unit tests check the accounting.

\section{Operating Modes}\label{sec:modes}

AFTD runs in three modes that share the knowledge base, the gates and the memory.

\paragraph{Autonomous Mode.} The orchestrator runs the agents over the curriculum (\texttt{aftd run}, with optional hour and cost budgets). This mode built the theoretical computer science and physics parts of the library and the textbook layer of game theory: computability and many-one reductions, regular languages, complexity basics, NP-completeness, graphs, and solution concepts.

\paragraph{Lifelong Mode.} The agent of \S\ref{sec:daily}: the daemon's three lanes work all day and publish at 20:00, and the frontier agent works its inbox from 11:30 to 19:30. It replaced the daily mode on 17 October. The daily mode, a sequence of steps that \texttt{aftd daily} runs once a day, remains for when the daemon is down, and its steps for proving and publishing step aside while the daemon runs.

\paragraph{Operator Mode.} A frontier coding agent (Claude, run from Claude Code) acts as a research operator over the same library. For a target paper or problem, it works through these steps:
\begin{enumerate}[leftmargin=*, topsep=2pt, partopsep=2pt, parsep=0pt, itemsep=2pt]
\item survey the literature for explicitly stated open questions, and check that each is still open;
\item run numerical searches (exact linear programs, SAT, simulated annealing, brute force) for counterexamples or patterns, through \texttt{aftd compute} when a statement will rest on them, so that the run is sandboxed and kept in memory;
\item find a human-readable argument;
\item write the Lean development and insert it through the same \texttt{KnowledgeBase} API, so every node passes the REPL, the axiom check, the offline build, the provenance check and the memory like any agent's node;
\item write a technical note with a standalone Lean file and, if the result is Lean-checked, a news entry, and publish.
\end{enumerate}
Results found numerically but not in Lean are reported as numerical evidence only.

The modes also combine. On the Catch-Up conjecture, the autonomous agents did most of the proving, while the operator supplied the decomposition plan (recorded as \texttt{meta.plan} with its origin) and repaired two proofs; both contributions are recorded on the nodes.

\paragraph{Parallel Sessions.} Up to four operator sessions have shared one working tree and database at a time. This needs rules: at most two REPL-heavy insertions at once (memory, not CPU, is the limit), a lock directory around commits, staging by explicit path, and no broad \texttt{pkill}.

\section{Campaigns and Self-Improvement in Detail}\label{sec:campdetail}

\paragraph{The Screen.} Every hour the scheduler screens up to 16 open problems of interest at least 5, four at a time. A screening session is a cheap model with 24 turns and up to eight computations of ten minutes on eight threads; it reports a signal (a pattern, a counterexample, a near counterexample, a proof idea, a solution already in the literature, nothing, or not computable), a score and a summary. A report scoring at least 7 on a problem's central question earns two Codex sessions, a \emph{sprint}, ahead of the campaigns. By 8 December 410 problems had been screened: 182 showed nothing, 178 were not computable, 28 showed a pattern, 6 a counterexample, 4 a near counterexample and 7 a proof idea, and 5 were already solved; 24 sprint sessions followed.

\paragraph{The Pick.} When fewer than three campaigns are worked and no pick waits, a Codex session (150 minutes) chooses the next goals: it reads the screen, the campaign record and the post-mortems of the campaigns given up, the open-problem list and Google DeepMind's Formal Conjectures, and searches the web. It shortlists widely, computes the smallest open cases of each candidate it ranks, and writes a ranked file of candidates with, for each, the source, the evidence that it is open, the foothold, a Lean statement, the expected bottleneck and two estimates: the chance about ten sessions settle it, and the chance they at least prove a publishable partial result. It states its best goals through the write path and lists them with the seeds of their blueprints; the scheduler starts the best one not yet tried whenever a slot is free. The pick's rules say that the goal must be the general statement and must rate top if proved; the ranking is Codex's own judgement.

\paragraph{A Campaign.} Each campaign has a blueprint with five sections: the goal, the literature (with the date it was checked), the route (lemmas, by name), the bottleneck, whose first line names its Lean statement or statements, and the next step. A campaign's deep item waits for every Codex session, ahead of its other work; a session runs up to ten hours and gives the campaign up to six. When it takes the item, the status of each statement named on the bottleneck line is recorded; when the next session takes it, the item's mark is \emph{moved} if one of them, open at the start, was proved in between---by Codex or by the lanes it handed lemmas to---and \emph{unchanged} otherwise, a session with no named statement included. Past five sessions, two unchanged marks in a row end the campaign after one harvest session, which states and proves what partial results it has; fifteen sessions end it in any case. A campaign whose goal is proved or refuted ends at once. Each ended campaign gets a post-mortem: where it stuck, what it proved, what the next attempt should not repeat.

\paragraph{Follow-Ups.} Once an hour the scheduler asks whether a result needs a follow-up: a result rated top first, whatever its age, else the newest result rated medium in the last seven days, one session a day, each result tried at most twice. The session (Codex's strongest model, 150 minutes) writes the technique note and the follow-up goals, states them through the write path, and ranks them in a file in the format of the pick's. Until 8 December the campaigns took the follow-ups of a top result before the latest picks, and those of a medium result after them; since then a campaign starts only from a pick, and the follow-ups wait as ordinary items of Codex's deep queue, a top result's first, with the same limit of sessions as a parked open problem. An index of all technique notes is rewritten after each session, and every frontier prompt now opens by pointing to it and to the tool list.

\paragraph{Tools.} A tool is one Python module with a docstring whose first line says what it does, and a \texttt{\_selftest()}; it is added only when the self-test passes in the agents' sandbox, and a replaced version is archived. A script loads tools by name; they are put in front of it in the same sandbox, and each use is logged with the session that made it. The log shows which tools nobody has used, so that a tool added more than thirty days ago and unused in the last thirty can be retired; no tool is that old yet.

\paragraph{The Bench.} The benchmark holds 150 settled theorems in three strata---\emph{easy}, proved by the prover at its first try (40); \emph{hard}, where the prover failed and a frontier agent succeeded later (60); and \emph{op}, which only a frontier agent ever tried (50)---split by a hash of their identifiers into a development half (70) and a test half (80). An item is replayed as of the moment it was first tried: only declarations proved before then are in view, the prover has no memory tools and no history of the item, the run works on a copy of the database, and a proof that Lean accepts but that uses a declaration proved later is rejected. A leak check found every planted leak (9 exact copies of the original proof, 22 uses of the solver's own lemmas) and no false alarm. A development run of the production prover (\texttt{gemini-3.8-flash}, 60 turns) costs a few dollars and several hours of Lean.

\paragraph{The Improver.} The improver runs on Wednesdays. It runs the current policy on the development half if that run does not exist; a Codex session then writes one candidate, at most 40 changed lines from the current policy, naming no benchmark item, with a rationale whose first line is the change. The candidate runs on the development half; it passes when, on the items both runs finished, it proves at least three more than it loses and loses at most half as many as it gains. It then runs on the test half, against the current policy's test run, and must prove no fewer. A candidate that passes both becomes the policy the prover reads at its next start; the old one is archived with the runs and the reason, and every candidate, kept or not, is logged with its counts.

\clearpage
\section{The Top and Medium Results}\label{sec:toplist}

Table~\ref{tab:blog} lists the five top and the 129 medium results of \S\ref{sec:rl}, newest last.

{\scriptsize
\setlength{\LTcapwidth}{\textwidth}
\expandafter\def\csname fnum@table\endcsname{\normalsize\tablename~\thetable}
\begin{xltabular}{\textwidth}{@{}l l X@{}}
\caption{\normalsize The top and medium research-level results to 15 December 2026, each a Lean theorem with an approved post on the blog, by the post's date and title; the 81 low results are on the blog. Source: the paper whose question the result answers; $^\dagger$: a question AFTD asked about that paper, not one the paper poses; AFTD: a question of AFTD's own. The tier of each is the frontier agents'; the tiers of the results to 8 December and of every result rated top were audited by the maintainer, and three results first rated top are listed as medium after these audits (\S\ref{sec:top}); the other medium results since 8 December have not been audited.}\label{tab:blog}\\
\toprule
\textbf{Date} & \textbf{Source} & \textbf{Result} \\
\midrule
\endfirsthead
\toprule
\textbf{Date} & \textbf{Source} & \textbf{Result} \\
\midrule
\endhead
\bottomrule
\endfoot
\multicolumn{3}{@{}l}{\emph{Top: settles a well-known problem or the central question of a paper or line of work}} \\
12-01 & arXiv:2611.20820 & The collapsibility number of hypercube Vietoris--Rips complexes \\
12-13 & arXiv:2610.16562 & For Sufficiently Large Planar Integer Squares, the Davenport Constant Equals $4m^2 - q(m)$ and Maximizing Sequences Have at Most Three Sites \\
12-13 & arXiv:2612.01710 & A Quadratic Upper Bound for 2-Weakly Compatible Split Systems \\
12-14 & arXiv:2612.13287 & How fast the deterministic ratio approaches four in multislope ski rental \\
12-15 & arXiv:2612.17520 & Constant sums of powered distances on a circle force regular polygons at every order \\
\midrule
\multicolumn{3}{@{}l}{\emph{Medium: general results a specialist would cite}} \\
10-02 & arXiv:2607.07013 & Every Weighted Voting Game Is Uniquely Determined Among All Simple Games by Its Swing Table \\
10-03 & AAAI 2021 & Linear Shannon Entropy of Plackett--Luce Models with Geometric Weights for All Decay Ratios in the Open Unit Interval \\
10-03 & arXiv:2502.02815 & Every Minimum EFX Share Allocation Is PROP1 for Monotone Submodular Valuations and Equal Entitlements \\
10-03 & arXiv:2606.22226 & The Optimal Receiver-Utility Constant in Bit-String Bayesian Persuasion Is Three Halves \\
10-06 & arXiv:1905.04910 & The Exact Price and Strong Price of Maximum Nash Welfare for Two Agents Equal 27/23 \\
10-25 & arXiv:2610.01024 & Line Cubic Phase Gates Meet the Isotropy Bound $2n+1$ for Every $n \ge 5$ \\
10-26 & arXiv:2610.19193 & No Perfect Mondrian Partition Has a Common Tile Area Supported on Two Primes \\
10-26 & arXiv:2610.29291 & Four extensions for every double-three-tail Latin tableau \\
10-27 & arXiv:2610.19470 & For Odd Orders with $h \not\equiv 59 \pmod{60}$, the Negative Three-Stamp Number Equals $n_h(2)$ Minus One, Two, or Three \\
10-28 & arXiv:2610.04948 & Unweighted Max-$k$-Cut Games Do Not Always Admit Optimal Strong Equilibria: A 182-Vertex Counterexample for Three Colors \\
10-28 & arXiv:2610.22142 & Sharpness of the Wild Number Lower Bound for Minimum Proper Colorings of Complete Graphs of Order at Least 30000001 \\
10-28 & arXiv:2610.29291 & The Number of Latin Tableaux of Shape $(k, k-1, \dots, 4, 3, 3)$ is $9 \cdot 4^{k-3}$ for Every $k \ge 5$ \\
10-30 & arXiv:2610.15635$^\dagger$ & Equivalence Covering Number of the Seventh Power of Cycles of Order Not Divisible by Eight Is Five \\
10-30 & arXiv:2610.15635$^\dagger$ & The equivalence covering number of the fifteenth cycle power is six for all large even cycle lengths not divisible by sixteen \\
10-31 & AFTD & Mutual Power-Divergence Information Strictly Fails Subadditivity for Every Exponent Below the Golden Ratio \\
11-01 & arXiv:2610.37187 & Positive Trace-Preserving Maps Violate the Universal Spectral Bound $\operatorname{Tr}\Phi \le d\,m(\Phi) + d^2 - d$ in Every Dimension $d \ge 3$ \\
11-03 & arXiv:1810.09278 & An Unweighted 71-Vertex Graph Admits a 33-Step Cycle of Inclusion-Minimal Profitable Deviations in Three-Color Max-Cut \\
11-05 & arXiv:2610.23487 & Weighted Half-Coverage by Quasi-Kernels in Oriented Graphs Whose Non-Neighborhoods Have Kernels \\
11-10 & arXiv:2611.09685 & Subgame-Perfect Equilibria in Two-Agent Block-Snake Picking Games Satisfy Envy-Freeness Up to One Object and No Envy Toward Larger Bundles \\
11-13 & arXiv:2611.10136 & Winning Strategies Compress to Positional Strategies When Hidden Opponent Choices Eventually Cease \\
11-16 & arXiv:2610.06092 & Verification of Width-3 ReLU Networks on the Unit Interval Decides Nonnegative Integer Subset Sum \\
11-28 & arXiv:2611.19635 & The Minimum Number of Monochromatic Axis-Parallel Boxes in a Two-Coloring of the Eleven-Cube Grid Is Zero \\
11-28 & arXiv:2611.23624 & Deterministic Two-Batch Matroid Connectedness Requires $\Omega(n \log n)$ Independence Queries \\
11-29 & arXiv:2611.23624 & Deciding Coloop-Freeness of an Arbitrary Matroid with O(n log log n) Independence Queries \\
12-01 & arXiv:2607.17261 & A Conditional Close-Skew Bound from a Skew Hamming Inequality \\
12-01 & arXiv:2610.36290 & A local cycle-length criterion for $k-3$ cops on $P_k$-free graphs \\
12-01 & arXiv:2610.36290 & A sharp degree bound for surviving two cop moves on an induced cycle \\
12-01 & arXiv:2610.36290 & Two-vertex separators and the cop number of $P_k$-free graphs \\
12-01 & arXiv:2611.19632 & A Shorter-Tree Recurrence for Ramsey Numbers of Even-Linked Double Stars \\
12-01 & arXiv:2611.19632 & The Two-Color Ramsey Number of Every Even-Linked Double Star Equals $\max(2n + 2p - 1, n + 2m + 3p - 1)$ \\
12-01 & arXiv:2611.20820 & The sharp close-skew set-pair bound in binary Hamming space \\
12-01 & arXiv:2611.34295 & When Joining Two Pendant Paths Strictly Increases the Hitting Time Index \\
12-02 & arXiv:2212.05871$^\dagger$ & Collapsibility Lower Bound for Odd-Scale Hypercube Čech Complexes and the Refutation of Question 7.4 at Scale Parameters at Least Five \\
12-02 & arXiv:2611.06275 & Antipodal Distances in Supertoken Graphs on Odd Cycles Match Conjectured Bounds Near Saturation and at Capacity Two \\
12-02 & arXiv:2611.06275 & The Diameter of Labelled Capacity-$s$ Supertoken Graphs on Odd Cycles Equals $km+1$ for $2s \le k \le 3s-3$ \\
12-02 & arXiv:2611.26556 & Every finite 2-immune bipartite graph with a universal hub vertex satisfies the sharp edge bound $7|E| \ge 15(|V|-1)$ \\
12-02 & arXiv:2611.26556 & Minimum Edge Bound and Extremal Blocks for 2-Immune Graphs with a Dominating Noncubic Vertex \\
12-02 & arXiv:2611.26556 & Sharp Bounded-Cut Immunity and Density Bounds from Forcing Certificates in Simple Graphs \\
12-02 & arXiv:2611.26556 & The Sharp 15/7 Edge Bound for 2-Immune Bipartite Graphs with a Cubic Side and Related Degree Bounds \\
12-03 & arXiv:1810.11802 & The Least Collapsibility Parameter of Hamming Product Rips Complexes at Scale $r$ Is $2^r$ \\
12-03 & arXiv:2212.05871 & The collapsibility number of the hypercube Čech complex at every even scale $2k$ is $2^{k+1}-1$ \\
12-03 & arXiv:2212.05871$^\dagger$ & Two-Sided Bounds for Odd-Scale Hypercube Čech Collapsibility and the Asymptotic Collapsibility Ratio \\
12-03 & arXiv:2611.41121 & The Maximum Connected Single-Edge Repair Cost of Perfect Codes Equals $\lfloor(2n+1)/3\rfloor$ for Every Order $n \ge 8$ \\
12-04 & arXiv:2212.05871 & Every Successive Inclusion in the Čech Filtration of Finite Hypercubes Is Nullhomotopic \\
12-04 & arXiv:2612.00029 & Transferring an Internal Antipodal Cycle Bead into an End Gadget Strictly Decreases Connected Induced Subgraph Counts \\
12-04 & arXiv:2612.00099 & The Sharp Density Threshold for Pinwheel Covering with Any Number of Distinct Periods \\
12-04 & arXiv:2612.03786 & The Sufficient Condition for Minimum Subtraction Sets in Subtraction Games Is Not Necessary \\
12-05 & AFTD & Binary Series-Parallel Reduction Trees with Path Length and Cut Size at Least Two Have a Unique Interior Ratio-Negativity Transition \\
12-05 & AFTD & The First Plateau of Prior-Blind Contention Loss \\
12-05 & arXiv:2212.05871$^\dagger$ & Odd-Scale Graph Čech Complexes on Hamming Products Have Collapsibility Parameter Bounded Between $(k+1)2^k+1$ and $(k+3)2^k-1$ \\
12-05 & arXiv:2212.05871$^\dagger$ & Odd-Scale Hypercube Čech Complexes Have Homology Outside the Degrees of Question 7.2: Independent Boundary Retracts from Syndrome Codes \\
12-05 & arXiv:2611.34295 & A Lollipop Comes Within a Fourth-Order Error of the Maximum Hitting Time Index \\
12-05 & arXiv:2611.34295 & An Edge-Count Criterion for Increasing the Random-Walk Hitting Time Index by Joining Pendant Paths \\
12-05 & arXiv:2611.34295 & Hitting Time Index Maximizers of Order at Least 512 Have No Two Pendant Arms at a Common Root \\
12-05 & arXiv:2611.34295$^\dagger$ & A Sharp Core Density Threshold Characterizes When Splicing Rooted Pendant Paths Increases the Random Walk Hitting-Time Index \\
12-05 & arXiv:2612.02091 & Recovering leaf counts from subtree lengths when a terminal order determines an automorphism orbit \\
12-06 & AFTD & Decorated diamond series-parallel trees satisfy affine slope recurrences and exhibit unbounded derivative asymmetry at their shared interior fixed point \\
12-06 & AFTD & Strict Fixed-Point Sided Derivatives Exceeding One for Binary Series-Parallel Continuous-Variable Motifs \\
12-06 & AFTD & Unique Interior Crossing and Strict Drift for Bridge-Free Series-Parallel Concurrence Trees with Minimum Path Length at Least Two \\
12-06 & arXiv:2611.08546 & Lipschitz Extension from 1-Strongly Euclidean Subsets in Connected Unweighted Graphs and Cardinality Bounds in $\ell_1$ Products \\
12-06 & arXiv:2611.26224 & An Anonymous Condorcet-Consistent Rule Protecting Half of the Electorate \\
12-06 & arXiv:2611.34295$^\dagger$ & Unicyclic graphs maximizing hitting-time index for each order and girth are cycles with a single pendant path \\
12-06 & arXiv:2612.00371 & Bounded Poisson Core Reduction and Transversal-One Bounds for Minimal Hitting Set Weights of Uniform Hypergraphs \\
12-06 & arXiv:2612.00371 & Certified Rational Interval Computation for Extremal Minimal Transversal Weights of Uniform Hypergraphs at Fixed Deficit \\
12-06 & arXiv:2612.00371 & Infimum of Minimal Transversal Weights at Fixed Large Uniformity Converges to the Unrestricted Fixed-Deficit Extremal Weight \\
12-06 & arXiv:2612.00371 & Uniform Hypergraphs Satisfy an Exponential Row-Count Minimal Hitting Set Weight Bound and a Two-Sided Poisson Leaf Reduction \\
12-06 & arXiv:2612.01750$^\dagger$ & Continuous-variable series-parallel repeater motifs exhibit two-sided critical-window scaling with unbounded multiplier asymmetry at a fixed threshold \\
12-06 & arXiv:2612.01750$^\dagger$ & Every Finite Binary Series-Parallel Motif Satisfies a Four-Regime Phase Classification Under Hierarchical Concurrence Iteration \\
12-06 & arXiv:2612.02091 & Random Subtree Lengths Determine Leaf Attachment Multiplicities on Unit Caterpillars with Equal Terminal Groups up to Core Automorphism \\
12-06 & arXiv:2612.02091 & Random Subtree-Length Records Reconstruct Attachment Counts on Finite Trees with Regular Interior Degree \\
12-06 & arXiv:2612.02091 & Reconstruction of Vertex Attachment Counts on Reduced Trees with a Unique Lightest Peripheral Sibling Group from Subtree Length Distributions \\
12-07 & arXiv:2611.03956 & A Finite Test Through Each Dimension for Well-Covered Powers of Complete Graph Products \\
12-07 & arXiv:2611.03956 & Every Counterexample to the Well-Covered Powers Conjecture Has an Exponentially Bounded Prefix \\
12-07 & arXiv:2611.03956 & Repeated Minimum Alphabet Sizes Obstruct Well-Covered Cartesian Product Powers of Complete Graphs \\
12-07 & arXiv:2611.08546 & Every Metric Space in the Two-Layer Twisted Hypercube Family Covered by One-Strongly Euclidean Sets Embeds with Sub-Logarithmic Distortion \\
12-07 & arXiv:2611.27740 & Rational Rotations Transfer Kadison-Singer Discrepancy Gaps to Distinct Outer Products \\
12-07 & arXiv:2611.30731 & A Strict Upper Bound on the Water-Filling Scheduling Relaxation Gap \\
12-08 & arXiv:2610.16562 & The Maximal Length of Minimal Zero-Sum Sequences on Four Support Points in Two-Dimensional Integer Boxes Is $4m^2 - q(m) - 1$ \\
12-08 & arXiv:2612.03291 & Classification of Equality Cases in the Shallow Witness-Descent Inequality for Finite Sign Words \\
12-08 & AFTD & Every Balanced Modulo Six Flow on a Five-Edge-Connected Signed Multigraph Admits an Integer Lift Bounded by Five \\
12-08 & arXiv:2611.03956 & Failure of the Penultimate Recursive Alphabet-Size Bound Disproves Well-Covered Powers for Complete Graph Products with One Recursive Lift \\
12-09 & AFTD & Five-support minimal zero-sum sequences in the planar square $[-m, m]^2$ have maximum length $4m^2-q(m)-3$ \\
12-09 & arXiv:2610.16562 & The Conjectured Davenport Bound and Extremal Sequences Hold on a Corner and Opposite Edges for Every Square Radius \\
12-09 & arXiv:2610.16562 & The Exact Maximum Length of Minimal Zero-Sum Sequences with Five Distinct Vectors in Two-Dimensional Integer Boxes Is $4m^2 - q(m) - 3$ \\
12-09 & arXiv:2610.27956 & Two Straight Cuts Do Not Always Split a Planar Two-Color Necklace Among Three Agents \\
12-09 & arXiv:2611.03956 & Cartesian Products of Complete Graphs with Well-Covered Powers Satisfy the Recursive Alphabet-Size Bound \\
12-09 & arXiv:2612.03291 & Witnessed Up-Steps in Finite Integer Unit-Step Walks Are at Most Four-Thirds the Down-Steps \\
12-10 & arXiv:2612.13631$^\dagger$ & Strict Non-Attainment of the Weyl Interlacing Bound on Algebraic Connectivity for Cycle Graphs with Coprime Parameters \\
12-12 & arXiv:2612.14683 & A Quadratic Order Bound for the Intersection of a Longest Path and a Longest Cycle \\
12-12 & arXiv:2612.14683 & A Three-Fifths Power Lower Bound on the Intersection of a Longest Path and a Longest Cycle in $k$-Connected Graphs \\
12-12 & arXiv:2612.14683 & Two Fixed-Endpoint Longest Paths in a $k$-Connected Graph Share at Least $k/400$ Vertices \\
12-12 & arXiv:2612.14683 & When a Longest Path and a Longest Cycle Must Share $k$ Vertices at Order $k^{3/2}$ \\
12-12 & arXiv:2612.15984 & The girth of $D(k,q)$ in odd characteristic: large fields, divisors of $q+1$, mixed prime powers and dimensions 27 and 28 \\
12-13 & AFTD & A uniform count of cycles through an edge of $D(k,q)$ \\
12-13 & AFTD & Prior-Blind Contention Loss Equals the Finite Poisson Obstruction with Explicit Order-Three and Order-Four Lattice Splitting \\
12-13 & AFTD & Rigidity of qubit compression loss in a common zero-diagonal basis \\
12-13 & AFTD & The Lattice Correction to the Prior-Blind Contention Loss at Independence Orders Three to Six \\
12-13 & arXiv:2610.16562 & A sharp two-site threshold and a three-site expansion for long zero-sum atoms in integer squares \\
12-13 & arXiv:2610.16562 & Every Minimal Zero-Sum Sequence in the Two-Dimensional Integer Box of Radius $m$ Has Length Below $(4+\varepsilon)m^2$ \\
12-13 & arXiv:2612.01710 & An $O(n^2 \log n)$ Bound for 2-Weakly Compatible Split Systems via Extension Cuts and Deletion Counting \\
12-13 & arXiv:2612.01750$^\dagger$ & Bridge-Free Series-Parallel Concurrence Maps Under Arbitrary Generation Schedules Exhibit Well-Defined Thresholds, Exponential Prefix Continuity, and Cantor Coding \\
12-13 & arXiv:2612.15984 & Girth of Lazebnik--Ustimenko Graphs Under a Linear Field Bound and Prime-Power Lifting in Odd Characteristics \\
12-13 & arXiv:2612.15984 & Multiplying cycle lengths to determine the girth of $D(k,q)$ in odd characteristic \\
12-14 & AFTD & Mass and spring contrast in symmetric free chains with a square-root frequency gap budget \\
12-14 & AFTD & Perfect Spring Cradles Attain Contrast Exponent One for Frequency Gap Budgets Linear in Chain Length \\
12-14 & arXiv:2611.30731$^\dagger$ & Two batches make the WSEPT bound sharp for the stochastic water-filling LP \\
12-14 & arXiv:2612.13851 & Jeffreys--R\'enyi SDPI Coefficients for q-Ary Symmetric Channels Equal $(v-u)^2/(v+u)$ Precisely When the Divergence Order Does Not Exceed $\rho_c(W)$ \\
12-14 & arXiv:2612.14683 & Endpoint scores outside a longest cycle and the intersection with a longest path \\
12-14 & arXiv:2612.14683 & Longest paths meet a longest cycle in at least $k$ vertices when its exterior is a forest \\
12-14 & arXiv:2612.15984 & How often modular roots pass the first $r$ split tests over a fixed finite field \\
12-15 & AFTD & A Sharp-Constant Lower Bound for the Gap to 4 in Multislope Ski Rental and Online Bidding \\
12-15 & AFTD & A low-frequency window for nearly uniform spring chains with odd gaps \\
12-15 & AFTD & Balancing every linear response still leaves quadratic drift on a uniform chain's spectral grid \\
12-15 & AFTD & Matching the leading deficits in multislope ski rental and online bidding \\
12-15 & AFTD & Near-uniform spring chains with odd frequency gaps and a quadratic bound in the precision parameter \\
12-15 & AFTD & Nearly uniform perfect spring chains at exponential lengths \\
12-15 & AFTD & Odd-Gap Symmetric Spring Chains Achieve Prescribed Contrast with Gap Budgets Logarithmic in Chain Length \\
12-15 & AFTD & Odd-mode weight changes force logarithmic growth of an orthogonal polynomial norm \\
12-15 & AFTD & Sharp Order of Total Dispersion in Long Symmetric Spring Chains with Bounded Odd Frequency Gaps \\
12-15 & arXiv:2611.30731$^\dagger$ & A sharp integral bound for high-variance WSEPT and matching reverse lists \\
12-15 & arXiv:2612.06685$^\dagger$ & Sharp bounds for lifting prescribed modular flows at every edge connectivity \\
12-15 & arXiv:2612.14683 & Counting common vertices when a longest cycle meets one component outside a longest path \\
12-15 & arXiv:2612.14683 & Counting common vertices when a longest path meets one component outside a longest cycle \\
12-15 & arXiv:2612.15984 & A logarithmic split law for quadratic roots over finite fields \\
12-15 & arXiv:2612.15984 & When integer counts cannot approximate quadratic root weights \\
12-15 & arXiv:2612.17520 & A finite angular test for the sign of paired distance terms \\
12-15 & arXiv:2612.17520 & A sharp 240-point bound for constant fourteenth-power distance sums in eight dimensions \\
12-15 & arXiv:2612.17520 & Constant eighth-power distance sums force the spherical design bound \\
12-15 & arXiv:2612.17520 & Twelfth-power distance sums and the spherical 6-designs forced by equality \\
\end{xltabular}
}

\section{Answers to Questions from the Literature}\label{sec:answers}\label{sec:results}

Tables~\ref{tab:research} and~\ref{tab:research2} list the 34 questions the system answered or partly answered in operator mode (Appendix~\ref{sec:modes}) between 1 and 6 October 2026, before the daily cycle; Table~\ref{tab:blog} has the later ones. Each was posed explicitly in its source as an open problem, a conjecture or a theorem. Each answer is a Lean theorem in the library, and each is written up in a separate technical note. Nine are new since the first version of this report. The second half of the Droop Monroe row, which the agents found on 8 October, turned out to follow from the source's Proposition~4 and is credited to it (\S\ref{sec:daily}); the Catch-Up row of that version is withdrawn (\S\ref{sec:provenance}), and the Hollow-Shell row is now marked partial, because the source asks about the shield number of every profile and we bound one profile. The audit for this version, which checked every row against its Lean statement and its source, made four more corrections and sharpened the wording of several rows. Two rows are withdrawn because their sources do not pose the question: the incompatibility of weighted PROPX and PO for two agents at three new share vectors, where \citet{aziz2026weighted} already prove it at the shares $(3/10,7/10)$, and the non-existence of PMMS allocations of chores for three agents, where \citet{bei2026pmms} obtain non-existence for chores only through EFX, from an instance with five agents. Both theorems stay in the library as AFTD's own results, not as answers to a posed question. The procurement row is now partial, since its mechanism is ex-post safe only for costs up to a known bound; and the RAT-degree row is partial, since it settles only the $3\times3$ market. The rows on minimal elements now say that the bound is the deterministic one, and the anonymous-games row states its lower bounds as the single games they are.

\begin{table}[t]
\begin{center}
\footnotesize
\begin{tabularx}{\textwidth}{@{}>{\raggedright\arraybackslash}p{3.4cm} Y l@{}}
\toprule
\textbf{Source} & \textbf{Question and answer} & \textbf{Outcome} \\
\midrule
\multicolumn{3}{@{}l}{\emph{Matching markets}} \\
\citet{ishida2026shield} & Shield-Core conjecture. For the cyclic Hollow-Shell profile, every matching has at most $\lfloor(n-1)^2/4\rfloor$ blocking pairs, so with the source's Thm.~5.3 its blocking number is exactly that. & partial \\
\citet{hartman2025rat}, \S8.1 & Conjecture that RAT-degree 5 of deferred acceptance without truncation is tight. False in the $3\times3$ market, where three known agents suffice (checked by the kernel); open for larger markets. & partial \\
\midrule
\multicolumn{3}{@{}l}{\emph{Cooperative and voting games}} \\
\citet{fried2026semivalues}, Conj.~10.2 & A weighted voting game is determined by its swing table among all simple games. & proof \\
\citet{deraaij2026banzhaf}, \S5 & Veto distortion of the Banzhaf index at strict simple majority: lower bound raised from $6/5$ to $5/3$. & bound \\
\midrule
\multicolumn{3}{@{}l}{\emph{Fair division}} \\
\citet{garg2025exploring}, \S6 & MXS $\Rightarrow$ EEF1 (additive). False: 3 agents, 12 goods. & counterexample \\
 & APS $\Rightarrow$ PROP1 (unequal). False: 2 agents, 3 goods. & counterexample \\
 & Submodular MXS $\Rightarrow$ PROP1 (equal entitlements). True for every $n$. & proof \\
 & Pairwise MMS $\Rightarrow$ MMS (binary submodular). False: 3 agents, 6 goods. & counterexample \\
\citet{li2025subsidy} & Subsidy for envy-free orientations of multigraphs exceeds $n-2$: $\ge3/2$ for $n=3$, $\ge13/5$ for $n=4$. & bound \\
\citet{sun2026connected} & Connected EF1 and PO for chores on a path can be incompatible (3 agents, 5 chores). & counterexample \\
\citet{sun2026orientations}, \S6 & PROPm orientations of goods (slack taken over relevant items) exist when the underlying simple graph has an orientation with out-degree $\le2$; this covers every $n\le5$. & partial \\
\citet{li2024fair}, Thm.~7 & The cost of EF1 is at least $1-1/n$. False at $n=2$: it lies in $[1/6,\,3-2\sqrt2]$. & erratum \\
\citet{caragiannis2019mnw}, App.~B & The leximin allocation among EF1 allocations need not be PO (4 agents, 6 goods). & counterexample \\
\citet{bei2021price}, Thm.~5.4 & The price of MNW for two agents, known to lie in $[27/23,\,5/4]$, is exactly $27/23$. & proof \\
\citet{bei2022connectivity}, Conj.~3.10 & A $(2,k-1)$- but not $(2,k)$-linked graph has two-agent price of connectivity $2k/(2k-1)$. False: an 8-vertex graph with $k=4$ has price above $8/7$ (the instance gives $15/13$). & counterexample \\
\citet{choi2026structured}, \S7 & Best ratio for temporal EFX on identical days: no $\alpha$-TEFX allocation exists for $\alpha>1/\sqrt2$ (two agents, three rounds). & bound \\
\bottomrule
\end{tabularx}
\end{center}
\caption{Questions from the literature answered in Lean (part 1). \emph{Proof}: the question is answered in full by a general theorem. \emph{Counterexample}: it is answered in full by an explicit finite instance. \emph{Erratum}: a claim printed as a theorem or used inside a published proof is false. \emph{Bound}: an explicit instance improves a bound without closing the gap. \emph{Partial}: small cases or a special class. Rows that share a source are separate questions.}\label{tab:research}
\end{table}

\begin{table}[t]
\begin{center}
\footnotesize
\begin{tabularx}{\textwidth}{@{}>{\raggedright\arraybackslash}p{3.4cm} Y l@{}}
\toprule
\textbf{Source} & \textbf{Question and answer} & \textbf{Outcome} \\
\midrule
\multicolumn{3}{@{}l}{\emph{Social choice}} \\
\citet{peters2021sorting} & Geometric Plackett--Luce has entropy $O(m)$ for every $\varphi\in(0,1)$. & proof \\
\citet{golz2022apportionment}; \citet{varshney2026apportionment} & Quota and population monotonicity are incompatible for four states at one common house size ($h=8$). & proof \\
\citet{casey2025droop} & Hare Monroe satisfies Droop-JR for all $n,k$. & proof \\
 & Droop Monroe satisfies Droop-PJR+ when $(k+1)\mid n$. (Without the condition it need not, which follows from the source's Prop.~4.) & proof \\
 & With ties, Droop Monroe can violate Droop-EJR+ and Droop-FJR. & partial \\
\citet{phillips2025temporal}, App.~A.3 & Droop-FJR does not imply BFJR in temporal voting (4 voters, 6 rounds). & counterexample \\
\midrule
\multicolumn{3}{@{}l}{\emph{Mechanism design and information}} \\
\citet{garimidi2026procurement}, \S6 & With costs bounded by a known $L$: a Sybil-proof mechanism, ex-post safe for every cost up to $L$, whose equilibria are never winner-take-all (stake-share). Ex-post safety for all costs rules out pure equilibria in its proportional-share class. & partial \\
\citet{neyman2021qa}, \S7 & QA-pool score concavity fails without convex exposure (Tsallis, $\gamma=3$; gap $23/1024$). & counterexample \\
\citet{yachbes2026persuasion}, \S5 & The optimal receiver-utility constant in bit-string persuasion is exactly $3/2$. & proof \\
\citet{wang2025publication}, Thm.~4.1 & Uniqueness of equilibrium for binary types. False: three equilibria. & erratum \\
\citet{wang2025publication}, Conj.~4.2 & Uniqueness for many types. False with three. & counterexample \\
\citet{tang2024prophet}, \S6 & No static threshold is $1/2$-robust under strategic signalling (best ratio $\approx0.4844$). & counterexample \\
\citet{gan2024generalized}, Eq.~(5.4) & An identity in an APX-hardness proof. False whenever the independence number $\alpha$ satisfies $2\le\alpha<k$ (path $P_3$: $5/6$ vs.\ $2/3$). & erratum \\
\citet{he2024scaling}, \S8 & Strategyproof surjective mechanisms under scaling effects are dictatorships. True for mechanisms that do not depend on the scaling $q$ and are strategyproof for every $q$; false for the fixed scaling $q(y)=1-9y/10$. & counterexample \\
\midrule
\multicolumn{3}{@{}l}{\emph{Algorithms, games and number theory}} \\
\citet{daskalakis2011sorting},~\S4 & The deterministic lower bound for minimal elements is tight. False: for width 2 the deterministic query complexity is exactly $2n-3$, not $3n/2+O(1)$. & counterexample \\
\citet{daskalakis2007anonymous} & $s\lambda$ is a lower bound for pure approximate equilibria of $\lambda$-Lipschitz anonymous games. For $s=2$, $2\lambda$ always suffices (rational payoffs) and matching pennies at $\lambda=1/2$ needs it; for $s=3$ and $s=4$ a five-player game with $\lambda=1/8$ needs $4\lambda$. & partial \\
\citet{aziz2024team}, Thm.~4(2) & Bound on the gain of an optimal line-up over a maximum-weight matching. False for every $o(1)$ term: gain $\ge1/40$ where the bound is $0$. & erratum \\
arXiv:2401.09497, Conj.~5.2 & Weakly consecutive sequences begin or end with $1$: proved when the length is a prime power. & partial \\
\bottomrule
\end{tabularx}
\end{center}
\caption{Questions from the literature answered in Lean (part 2). Outcomes as in Table~\ref{tab:research}.}\label{tab:research2}
\end{table}

Of the 34 answers, 8 are proofs, 12 counterexamples, 4 errata, 3 bounds and 7 partial. Three patterns stand out.
\begin{itemize}[leftmargin=*, topsep=2pt, partopsep=2pt, parsep=0pt, itemsep=2pt]
\item \emph{Counterexamples dominate.} Sixteen answers refute something and three more are bounds witnessed by explicit instances, almost all small and finite. Nine contradict something their source asserted. Four were printed as theorems or used inside published proofs: Theorem~7 of \citet{li2024fair}, Theorem~4.1 of \citet{wang2025publication}, Eq.~(5.4) of \citet{gan2024generalized} and Theorem~4(2) of \citet{aziz2024team}. Five were conjectures: those of \citet{hartman2025rat} (in its smallest market only), \citet{wang2025publication}, \citet{daskalakis2011sorting}, \citet{he2024scaling} and \citet{bei2022connectivity}. Machine checking matters most here. Such a claim is easy to doubt and tedious to check by hand, but Lean settles it outright.
\item \emph{Positive answers have short arguments.} The swing-rigidity proof reduces to Chow's theorem \citep{chow1961threshold}, which the source does not cite. The Hollow-Shell bound is an inversion count, and submodular MXS $\Rightarrow$ PROP1 is a short counting argument. The price of MNW for two agents merges goods into four groups by their owner under the optimum and under the MNW allocation, then closes with one real inequality from five Nash-welfare comparisons. These are the questions on which the system did best: the gap was a missing observation, not a missing method.
\item \emph{Exact finite certificates in the kernel.} Several proofs run kernel-checked computation: the theorem that PMMS allocations of chores need not exist for three agents (in the library, no longer a row here) checks all $3^9$ allocations against stored violation certificates, the linkedness counterexample checks linkedness and every connected split of an 8-vertex graph, and deferred acceptance runs as a computable function with fuel. This replaces the search that found each fact by a check that Lean trusts.
\end{itemize}

\paragraph{What Did Not Work.} Not every attempt succeeded, and the failures are informative.
\begin{itemize}[leftmargin=*, topsep=2pt, partopsep=2pt, parsep=0pt, itemsep=2pt]
\item The general Catch-Up conjecture \citep{isaksen2015catchup} remains open. Every invariant we tried (intervals, ``keep close'', shape conditions, bounds on the score difference) breaks on sparse sets, although numerics confirm the conjecture up to $N=28$.
\item The crystal uniqueness conjecture (arXiv:1601.03081) has a reduction but no proof.
\item EFX for three agents with chores produced no counterexample, and its natural generalization failed at $n=4$.
\item The anonymous-games conjecture is open for $s\ge5$, and the linkedness conjecture holds on every biconnected graph with at most seven vertices (computed, not in Lean), so we have no smaller counterexample.
\item An upper-bound search for three-agent MMS was stopped without a result.
\end{itemize}
We avoided sources that other AI efforts are actively sweeping (OEIS conjectures, the Erd\H{o}s problems, daily arXiv conjecture scanners), and we re-checked that each target was still open on the day we started.

\section{Failure Modes and the Rules They Produced}\label{sec:lessons}

Most of AFTD's rules were added after a specific failure. We list them because they apply to any system that lets models produce formal mathematics. The first nine are from the first version; the rest were added since.
\begin{itemize}[leftmargin=*, topsep=2pt, partopsep=2pt, parsep=0pt, itemsep=2pt]
\item \emph{The REPL accepted what \texttt{lake build} rejected.} Session-dependent proofs, such as rewriting with a restated \texttt{match}, passed in the long-lived REPL. Rule: \emph{proved} means the module builds offline, and the REPL and the build use one set of options, enforced by a test.
\item \emph{A probe tactic proved both sides on its own.} \texttt{aesop} closed $\exists m,\ n\le m$ and $\exists m,\ n<m$ without the hypothesis. Rule: every search-tier probe runs with a control.
\item \emph{Names that claimed more than the statement.} A theorem about two arbitrary predicates carried \texttt{np} in its name. Rule: mechanical rejection of names that mention bound variables, and a \texttt{rename} command that re-verifies the node.
\item \emph{Missing dependency edges.} A proof that used a library node only through dot notation produced a module without the import it needed. Rule: edges are read from the proof text, dot notation included, before the module is written (replaced further down this list by Lean's own report of what a proof uses).
\item \emph{Open problems were retired like ordinary stuck nodes.} Decomposition caps made sense for textbook results but not for a conjecture. Rule: an open problem is parked when its budget runs out, never retired. Pieces of an open problem may themselves stay open, and concrete lemmas are proved before the open targets.
\item \emph{Drift away from the operator's topic.} When the operator named a topic, the Manager's periodic redirection sometimes moved the Proposer elsewhere. Rule: an operator's topic choice overrides the Manager's direction.
\item \emph{An unimported module is never checked.} \texttt{lake build} only builds what the root file imports, so a module missing from \texttt{AFTD.lean} would look verified without ever being built. Rule: the publish step refuses to commit unless every module is imported and every import exists.
\item \emph{Names of researchers in public text.} Early news entries named the authors whose conjectures were refuted, which risks controversy. Rule: public pages cite papers by title or arXiv number, and the summary reports refuse author names mechanically.
\item \emph{Resource contention between sessions.} Five concurrent REPLs on the 16\,GB machine used before the server pushed swap to 18.5\,GB and slowed insertion to one node every seven minutes. Rule: a semaphore of two insertion slots, and memory measured from swap use, not process RSS.
\item \emph{An unchecked proof stood as proved.} The node was marked proved before its offline build and retracted on failure. On 6 October a rejected proof's cleanup crashed on a stray \texttt{.DS\_Store} file, and the retraction never happened. Rule: build first, write the status only on a pass, and treat a build that raises as a failure.
\item \emph{Statements came back after they failed.} A retired statement could be resubmitted under its old name, since the name check ignored rejected nodes, and under any new name. Rule: fingerprints and verdicts in memory, checked at the only write path, with explicit retry conditions.
\item \emph{Each attempt saw only the last error.} Rule: every attempt is recorded with its approach and ruled-out routes, never overwritten, and a forced debrief when the turns run out.
\item \emph{Round trips on refused foundations.} The first daily run spent about twenty minutes checking statements built on a definition refused minutes earlier, and its formalizing used the whole budget before the Prover started. Rules: check a batch in dependency order; reading and formalizing stop starting new work past 40\% of the day's time and cost.
\item \emph{A formalizing call stopped at its first success.} It ended on the first accepted declaration, so a main statement the round trip had sent back never got its next round. Rule: the call continues until the problem itself is stated, nothing was refused, or the turns run out.
\item \emph{The day's commit missed proofs.} A statement posed on 4 October and proved on 5 October was neither reported nor committed, since the day's selection took only statements tagged with that day: eight modules were left out. Rule: any daily tag counts, for proofs after the day's start.
\item \emph{A survey that never reached a question.} In the first trials the Proposer surveyed for 38 turns before pitching anything, and in the very first it formalized every candidate before the review, so it never revised one. Rules: questions are pitched before any Lean is written; past a third of the budget each survey result carries a reminder, and six calls later the survey tools close until a pitch is made.
\item \emph{Two declarations, one module.} Module names are derived from declaration names, and the derivation dropped letters outside ASCII, so CSLib's \texttt{IsPACLearnerFor.mono\_}$\delta$ and \texttt{mono\_}$\varepsilon$ were written to one file and the second overwrote the first. Rule: such letters are spelled out by their Unicode names (\texttt{MonoDelta}, \texttt{OmegaSequence}).
\item \emph{A batch removed a definition before its theorem.} When an imported definition and a theorem about it both failed in one batch, the definition was removed first, while the theorem still depended on it, and the run crashed. Rule: each node in a batch is settled before the next, dependents first.
\item \emph{Edges read from the text matched bound variables.} Once the libraries brought root-level names such as \texttt{F}, \texttt{g} and \texttt{support}, every bound variable \texttt{F} and every \texttt{p.support} in a proof became an edge, and so an import, and the declaration pages listed them as what a result is built on: 1{,}170 wrong edges in 795 modules. Rule: edges are what Lean reports a declaration uses, with the text only for what leaves no trace; the existing edges were repaired from Lean's own dump of every module, and the whole library rebuilt.
\item \emph{A statement was retired on a model's word.} The earlier agents retired a statement whenever the Prover reported a counterexample, so a mistaken report would have removed a true statement and left no proof of why. Rule: a statement is \emph{disproved} only when its negation, built by code from its signature, is proved in Lean; until then the verdict is \emph{false claimed}, which a stronger prover may revisit.
\item \emph{A gate for new statements refused imported ones.} The triviality probe refused an imported theorem whenever \texttt{exact?} closed it with a Mathlib lemma: three of 24 in a trial import. Rule: imported Lean is neither probed nor refused by memory; its own proof, compiled here, is the evidence.
\item \emph{The Referee approved a question its source had settled.} The highest-scored question of the first trials was false, and the paper it cited says so (\S\ref{sec:questions}). Rule: a pitch cites the computations on small cases it rests on, and the Referee reads them. Not yet in place: a claim that a case is open is checked against the quoted passage of its source.
\item \emph{A week's report counted imported declarations.} The material for week 41 held 4{,}050 theorems, 3{,}678 of them from four library imports, which would have buried the week's own results. Rule: a declaration imported from a library is left out of every summary, as it is left out of a topic's target.
\item \emph{A day read no paper.} On 12 October arXiv's search API answered every query with \texttt{Rate exceeded} for hours, while arxiv.org itself answered. The RSS fallback is rebuilt at midnight US Eastern, after the 11:30 run (UTC+8), so it still held the empty weekend feed. Rule: the list comes from OAI-PMH, arXiv's interface for harvesting, with the search API and RSS behind it.
\item \emph{The scout's own questions fell to small cases.} On 10 October both questions the scout raised from one paper were refuted the same day by small counterexamples, one only at the degenerate $n=3$, which was first recorded as settling the entry. Rules: the scout's own questions meet the Referee before they reach the list; a degenerate case does not settle an entry; only a theorem settles one.
\item \emph{A wrong statement of an open problem could not be retired.} On 11 October a statement of an open problem turned out vacuous (it held at $n=0$), but the rule that open problems are parked, never retired, kept it in the queue. Rule: a statement that is wrong as stated is retired with its verdict, whatever it belongs to; only being out of reach parks it.
\item \emph{Lean reused one declaration's auxiliary lemma in another.} In a REPL session Lean makes the \texttt{Eq} form of a \texttt{simp} lemma (\texttt{foo.\_simp\_1}) once and reuses it, so on 12 October two declarations were recorded as using a third they never name, and their modules imported it. An edge to a node later rejected would have broken the build. Rule: such constants give no edge unless the proof names them; the two modules were repaired.
\item \emph{Verdicts that never reached memory.} Until 14 October a statement the round trip refused was only in the event log, and the frontier agent had no way to retire a statement with a verdict, so its judgements (``vacuous'', ``very likely false'') stayed in its summary. Rules: a refused round trip is an attempt in memory, shown to the next Proposer in the topic, and \texttt{aftd retire} records a verdict with its reason.
\item \emph{A Referee that failed approved everything.} When every review of a batch failed, the first pitches were approved unscored and flagged for triage. On 12 and 13 October the Referee ran out of tokens---its model's reasoning could use up the whole 8{,}000-token output budget, as it did in 10 of 25 formalizing calls and 6 of 31 reviews we checked---and five textbook statements went in that way, one a re-pitch of a question vetoed the day before. Rules: a Referee that cannot run approves nothing, and the budget was raised to 32{,}000 tokens.
\item \emph{Questions varied from textbook nodes were textbook questions.} From 9 to 14 October the Proposer pitched 69 questions, and none was approved on its score; it had been sent to the thinnest topic and varied the nodes there. Rules: questions come from the topics with the most research material, a pitch names its pattern and cites its computations, and from 16 October the frontier agent poses them (\S\ref{sec:questions}).
\item \emph{An agent computed to doubt a published theorem.} On 15 October, the first day with the sandbox, the Prover ran 25 computations, 18 of them in one attempt of 54 tool calls, searching for counterexamples to a proposition its paper proves, because the prompt had said to search before proving any finite statement. Rules: compute only when the answer changes what comes next; a literature statement is proved, not doubted; at most four runs per Prover attempt and twelve per Proposer call.
\item \emph{Our own labels were wrong.} The audit of \S\ref{sec:provenance} found results we had announced as answers that the source had already shown, and on 9 October one more, a refutation the agents had found (\S\ref{sec:daily}). On 12 October the reviewer of the week-41 report passed a refutation at $n=3$ labelled Disproved, which the open-problem list records as a partial result, and the label was corrected by hand. Rule: every result carries a provenance label checked at insertion, and public texts are checked against it.
\item \emph{Work stopped without an error.} After the frontier agent took over stating, the agents' step that formalizes earlier list entries ran in no step for 13 days. Recall before a retry never fired. The frontier agent's queue grew to 55 statements while the agents had none. Each piece was correct, and nothing failed. Rules: every queue has a way out (at first a hand-back after seven days and a keep quota, since replaced by the inbox of \S\ref{sec:inbox}; formalizing at the start of each day), and a daily health section raises an alert for a queue that only grows and for a phase that has stopped running (\S\ref{sec:lifelong}).
\item \emph{A day hung on one quota.} On 17 October the frontier agent's session quota ran out mid-afternoon, and nothing else could publish the day. Rule: the agents' proving and the release belong to a lifelong process; the frontier agent works in windows.
\item \emph{Two lanes, two sets of cores.} Started together, the second lane read the main lane's record of its cores from the previous run and pinned itself elsewhere, so 32 cores were in use instead of 16. Rule: the second lane waits for a record written by a live main lane.
\item \emph{A backup that cron could not run.} The first scheduled backup failed because cron's \texttt{PATH} has no \texttt{sqlite3}. Rule: scheduled scripts use only what the system provides (here Python's own sqlite3), and they are tested under cron's environment.
\item \emph{The proving lane wrote statements for hours.} At the start of each day, and whenever its queue ran dry, the main lane formalized list entries, 40 to 90 minutes each; on 19 October it proved nothing until mid-afternoon while 61 statements waited. Rule: stating is a lane of its own, with its own cap, and the main lane only proves.
\item \emph{Two hands on one list.} The frontier agent and the cheap Proposer formalized the same open-problem list without knowing of each other. Rule: one queue; the frontier agent's window records its start, the lane waits and then takes only what was in the queue at that time, and a lane marks the entry it is stating. Since 21 October the formalize lane takes every entry first and hands up what it cannot state.
\item \emph{Questions from a cheap model went straight into the list.} Rule: what the Referee approves is a candidate until the frontier agent adopts it or drops it with a reason; only with the frontier agent switched off does approval adopt. Since 21 October the candidate is an item of the frontier agent's inbox; since 26 October the proposing lane's questions come from a frontier agent, and the Referee's pass adopts them.
\item \emph{Many routes up, each with its own clock.} The frontier agent picked first from the stating queue in a window, reviewed questions and posts in others, kept statements under a quota with a seven-day hand-back and read a daily failure report; its day was six fixed steps. Rule: the cheap models do every task first and hand up only what is too hard, to one inbox the frontier agent works by value, with memory keeping each item open until it is resolved.
\item \emph{Every original theorem was research-level.} The permanent's row expansion, the Schwartz--Zippel bound shown sharp and a superset of a Condorcet winning set were announced as research; 13 of the first 49 blog drafts were such. Rule: an answer to a question posed here counts only when its source names an arXiv paper; otherwise only an \emph{advance} the stater records makes it count.
\item \emph{The provers worked on everything a little.} 68 ready statements served 54 goals, taken in arrival order. Rule: the statement that brings the most valuable goal closest to done goes first (\S\ref{sec:priority}).
\item \emph{Two names, one module.} \texttt{spider\_tree} and \texttt{SpiderTree} map to the same module file. Rejecting the first deleted the file the second's module needed, and that day's release failed its check. Rule: a name whose module would be that of a live node is refused.
\item \emph{A writer that never submitted.} The first long blog post never reached its terminal tool: at a 16{,}000-token output budget the model's thinking used it all, three turns running. Rule: the blog's writer and translator get 48{,}000 tokens.
\item \emph{One unclosed formula.} A post left one \texttt{\$} open, which shifted every later formula, broke the page's mathematics and made every translation fail its formula check. Rule: a paragraph with an odd number of \texttt{\$} is refused.
\item \emph{Words the site reserves.} Five posts wrote ``All results are formalized'', a phrase the site's own test refuses as an old page name, and the release stopped. Rule: the writer's checks include the site's reserved words.
\item \emph{Progress that only the agent saw.} The first campaigns ran while their session notes said the bottleneck had moved; on one, four notes in a row said so while every lemma of its route stayed unproved, and campaigns on long-standing problems ran up to fifteen sessions with no result. Rule: the bottleneck is a Lean statement named in the blueprint, and a session counts as progress only if Lean proves it (\S\ref{sec:campaigns}).
\item \emph{Footholds became the goal.} Asked for problems whose small cases can be computed within ten sessions, the pick chose single instances, settled two quickly, and both were rated below top by our own rule. Rule: the goal is the general statement, and the pick asks how a proof of exactly that statement would be rated.
\item \emph{A rating that leaned on the source.} A campaign proved the main conjecture of a paper whose authors had proved most of its cases, and it was rated top because the rule named ``the central question of a paper''. Rule: a tier is judged by what changes once the result is known; a first attempt to fix this by the age of the question was rejected, since AFTD's own conjectures can matter as much as anyone's.
\item \emph{A hung step silenced the frontier agents.} A nightly explanation step, started before a fix it needed, hung for 49 hours; the inbox sessions wait while such a step runs, so for two days no frontier session started and the day's output fell from about 150 theorems to 37, with no error anywhere. Rule: the step has a time cap and a hard timeout, an inbox held off for over four hours says so in its log, and the status command shows each day's output by who stated it, so a missing column is seen at once.
\item \emph{The library outgrew the machine's memory maps.} From 3 November the root module failed to build every day; a measurement showed Lean reaching the kernel's limit of 65{,}530 memory maps, about 52{,}600 of them Mathlib's and one per module of the library. Rule: past that size the root is not built, each module is still built and checked on its own, and the nightly explanations replay proofs from preloaded bundles.
\item \emph{Follow-ups filled the campaign slots.} From 2 December the follow-up questions of AFTD's own results went to the campaigns before the picks. In five days they took nine slots; eight were proved in one to six hours each, all rated medium, while the campaigns had 88\% of Codex's long-session hours that week. Rule: a campaign slot takes only a goal picked as top; the follow-ups go to the deep queue.
\end{itemize}

\section{Limitations}\label{sec:limits}

\paragraph{Faithfulness Is Not a Theorem.} The round trip catches errors in quantifiers, implication direction, hypotheses, domains, bound strength and vacuity, and it catches captions that admit two formalizations. But the Lean probe decides only shallow statements. For deep statements both directions fall back to a model's judgement: of the 10{,}036 round trips recorded on nodes by 16 December, Lean settled the equivalence in 3{,}803, and a model decided nearly all the others. The frontier agents' early statements were not round-tripped when they entered, because until 27 October the command line ran the check only on request; of the 315 proved theorems they stated as published results, original results or errata, one had a round trip. An audit that day with the Lean probe passed all 28 theorems then behind research-level results, the eight errata included, 26 of them decided in Lean, and the command line has since run the check by default on every new literature, original or erratum statement. What is still unchecked is counted in \S\ref{sec:limitsmain}. Even a passed round trip shows only that the Lean and its English agree; that the English says what the source means rests on its definitions transcribing the paper, which the audit of this version checked by reading, and which a human in the field should check.

\paragraph{No Evaluation Yet.} The design choices of this report are argued from failures, not measured. A proper evaluation would compare the two tiers with a frontier agent working alone and with the cheap tier alone, run with and without memory and the proving priority, report the cost per research-level result including the frontier agents' sessions, and have two researchers in each field rate the research-level results and a random sample of the library blind, with their agreement. None of this has been done, apart from the frozen benchmark of the cheap prover alone (\S\ref{sec:rsi}). The numbers we do have are descriptive: of the proving attempts in memory, 10{,}575 ended in a proof, 1{,}758 in a split and 1{,}049 in failure (\S\ref{sec:run}), but most statements are lemmas the Manager split off, and the Manager's triage removes statements it judges too hard.

\paragraph{Where the Research Results Came From.} The answers in Tables~\ref{tab:research} and~\ref{tab:research2} were found in operator mode, with a frontier model doing the literature work, the numerical search and most of the Lean. The daily cycle now has the frontier agent take over where the cheap agents fall short, but the autonomous agents themselves still produce mainly textbook-level results. In the first version the agents had not answered an open question on their own: the Droop Monroe refutation of \S\ref{sec:daily}, which we first counted as one, is a consequence of the source's Proposition~4. Since 18 November Codex chooses and runs the campaigns without the maintainer, and its campaigns have since settled open conjectures and produced four of the five top results (\S\ref{sec:top}); the cheap agents alone have not. On cheap models most pitched questions are known theorems or score low, and the question the Referee scored highest in its first trials was that same false statement. The comparison of \S\ref{sec:questions} found the revised agents posing questions of their own, a few of them plausible, but none was proved at the time, and in the week after it none of their 69 pitches was approved on its score. From 16 October the frontier agent posed the day's questions, and from 26 October a frontier agent raises questions in a lane of its own; the cheap agents' part is now the long work under them. Whether this yields questions that researchers in the field would ask has not been measured. Closing this gap is the main open direction.

\paragraph{The Question Pipeline Is Young.} The Referee is the same cheap model as the Proposer, so their blind spots may coincide, and it is weaker than the frontier agent whose questions it now adopts without a second review. Novelty is judged from the library, the memory and the model's knowledge, without a theorem-level literature search. It now reads the computations a pitch rests on, but it does not check a question against its source, which is how it approved a false statement that its own source had settled, and it reviews only original questions and the scout's own, so a literature statement can still be a textbook exercise. The Python a question rests on is evidence, not proof: a search can have a bug, and only what is restated in Lean counts. Under \texttt{cron} the systemd scope may be unavailable, and the sandbox then caps memory with \texttt{RLIMIT\_DATA} alone. Fingerprints recognize identical statements, not equivalent ones. Whether memory makes the Prover succeed more often has not been measured: in the comparison every node was proved at the first attempt. The only trustworthy measure of research quality---blind scoring of new questions by researchers in the field---has not been run.

\paragraph{Coverage Is Uneven.} Of the 1{,}389 papers read in full, 44 come from the three physics categories screened since 30 October; the rest are in theoretical computer science, combinatorics, and game theory and economics. Logic, probability and physics hold mostly imported results (Table~\ref{tab:kbnow}). Mathlib's foundations also vary by area. Probability, measure theory and model theory are strong. Complexity classes are almost absent, so the library defines them itself. Game theory and physics have analysis to build on but none of their own concepts. Where foundations are thin, the review of definitions carries most of the weight. Importing Lean from projects that already built these foundations is one remedy, and the imports now supply 7{,}061 declarations, but they are limited by version drift: two libraries were written for older Lean and one for newer, and of the 16{,}356 nodes we asked for in the first passes, fewer than half compiled here (\S\ref{sec:provenance}).

\paragraph{The Platform Is Young.} By 16 December the public repository had received four issues from outside: a problem through the form (sent twice), a note on an entry of the open-problem list, and an offer of API credit. None has yet gone through the labels, so the moderation and status flow has been exercised only by tests. No challenge has been submitted. Linking a node to the issue it answers is still a manual step. The public CI builds the site but does not yet run \texttt{lake build}; independent rebuilding is available to anyone, but it is not automatic. The summary reports and the chat page rely on a model's prose, checked mechanically against the material but not by Lean.

\paragraph{Freshness and Priority.} We checked that each question was open when we attacked it, but the field is moving fast and independent solutions may appear at the same time. The technical notes record the date and state what we found in the literature. An erratum is published as soon as Lean accepts it, citing the paper but not its authors.

\paragraph{The Lifelong Agent Is New.} The daily cycle has run since 4 October and the daemon since 17 October, about ten weeks at this writing. The caps (\$50, \$45 and \$10 a day) were set by watching the first weeks' spending, and the proving priority's weights are guesses; how to spread a budget over a day and which statements to spend it on are open. The retry gives the agents back statements the frontier agent could not prove; most will end in decomposition, and the original ones may be retired as out of reach. That verdict can be revisited, and open problems are only parked, but whether good questions get retired too early has to be watched. The off-peak lane counts Chinese public holidays as peak, because it does not know them, and so loses those days.

\paragraph{Cost.} A prover attempt can use 60 tool turns, a fresh REPL needs three to seven minutes to load the compiled library (and most of an hour if it must replay it), a memory recall takes minutes, a computation may run for two, and a pass over a library of a few thousand declarations takes hours of CPU. The deterministic budget controls (\texttt{-{}-hours}, \texttt{-{}-cost}, \texttt{-n}, per-phase daily caps) exist because runs are expensive.

\end{document}